\documentclass[11pt,twoside]{article}

\usepackage[utf8]{inputenc}
\usepackage[T1]{fontenc}
\usepackage{epsfig,amsfonts,color}
\usepackage{soul, xcolor}
\usepackage{amsmath}
\usepackage{amssymb, palatino, geometry, url}
\usepackage{booktabs, tabularx, array}
\usepackage{colortbl}
\usepackage{tikz}
\usetikzlibrary{arrows.meta,positioning}
\usepackage{pgfplots}\pgfplotsset{compat=1.18}\usepgfplotslibrary{groupplots}
\definecolor{uwred}{HTML}{C5050C}
\definecolor{g2}{HTML}{B0B0B0}
\definecolor{g4}{HTML}{404040}
\definecolor{ink}{HTML}{262626}
\definecolor{soft}{HTML}{E3E3E3}
\definecolor{line}{HTML}{7A7A7A}
\usepackage{graphicx}
\usepackage[font=small,labelfont=bf]{caption}
\usepackage{subcaption}
\usepackage[numbers,sort&compress]{natbib}
\usepackage[colorlinks=true,linkcolor=blue,citecolor=blue,urlcolor=blue]{hyperref}
\makeatletter\renewcommand\paragraph{\@startsection{paragraph}{4}{\z@}{1.0ex \@plus .2ex}{-1em}{\normalfont\normalsize\bfseries}}\makeatother
\usepackage{fancyhdr}
\newcommand{\thd}[1]{\textbf{#1}}
\newcommand{\pkg}[1]{\mbox{\scalebox{0.88}{\ttfamily #1}}}
\renewcommand{\arraystretch}{1.25}
\newcommand{\redrule}{\specialrule{0.9pt}{0pt}{0pt}}
\newcolumntype{L}[1]{>{\raggedright\arraybackslash}p{#1}}

\usepackage{placeins}
\begin{document}

\title{\vspace*{0.05in}\LARGE Digital Twins for Chemical Engineering\\[6pt] Research, Education, and Outreach\vspace{0.2in}}

\author{Victor M. Zavala\thanks{Corresponding Author: victor.zavala@wisc.edu.}, Angan Mukherjee, and Joseph C. Flory\\[4pt]
 {\small Department of Chemical and Biological Engineering}\\
 {\small \;University of Wisconsin - Madison, 1415 Engineering Dr, Madison, WI 53706, USA}}
\date{}
\maketitle
\vspace{0.1in}

\begin{abstract}
We present a perspective on what digital twins are and how they can serve chemical engineering research, education, and outreach. We view a digital twin as a virtual replica of a physical system that provides an immersive experience of its behavior, as a flight simulator does for an aircraft, and that can be used off-line or connected to on-line data. We outline the key interconnected elements of a digital twin: data, physics, decisions, visualization, and inference. We argue that visualization is a central element of a digital twin that enables a realistic, interactive, 3D rendering of the system that is driven by a physical model and by data; inference is also a key element, as this extends visualization to variables that cannot be observed (e.g., internal states). Because a twin integrates these elements in a single object that can be examined at several scales (e.g., from molecular to equipment and to process scales), it also fosters systems thinking and multi-scale thinking. We emphasize that the creation of digital twins has been greatly facilitated by the emergence of large language models, which make it easier to generate, orchestrate, and validate visual renderings, physical models, algorithms, and interfaces that a twin requires. This allows practitioners and students to build twins, but we highlight that verification via engineering judgment and data is key to enable realism and consistency. We also highlight the synergy between digital twins and video games, in order to emphasize how twins are powerful tools that enable education and outreach. We describe the concept, philosophy, and workflow that we used to design a collection of twins with a state-of-the-art language model that connect different chemical engineering concepts and that target different uses and audiences.
\end{abstract}

\vspace{0.15in}

\vfill
\clearpage
\section{Introduction}\label{sec:intro}

\begin{figure}[!tp]
\centering
\resizebox{\textwidth}{!}{
\begin{tikzpicture}[x=1.4cm,y=1.4cm,font=\normalsize,
  box/.style={draw=ink,line width=0.9pt,rounded corners=8pt,fill=soft,inner sep=5pt,align=center,text width=3.7cm,minimum height=1.25cm,font=\LARGE},
  kbox/.style={box,draw=uwred,line width=1.3pt,text=uwred},
  chip/.style={draw=ink,line width=0.9pt,rounded corners=8pt,fill=white,inner sep=4pt,align=center,text width=5.0cm,minimum height=1.0cm,font=\Large},
  use/.style={draw=uwred,line width=1.1pt,rounded corners=8pt,fill=white,inner sep=5pt,align=center,text width=7.0cm,minimum height=1.0cm,font=\LARGE},
  bi/.style={{Latex[length=2.8mm,width=2.2mm]}-{Latex[length=2.8mm,width=2.2mm]},line width=1.3pt,draw=ink},
  big/.style={-{Latex[length=3.6mm,width=2.8mm]},line width=1.8pt,draw=ink}]
\node[font=\Large\bfseries,text=ink,anchor=south] at (1.55,10.15) {Physical system};
\node[inner sep=0pt] (photo) at (1.55,7.35) {\phantom{\includegraphics[width=4.2cm]{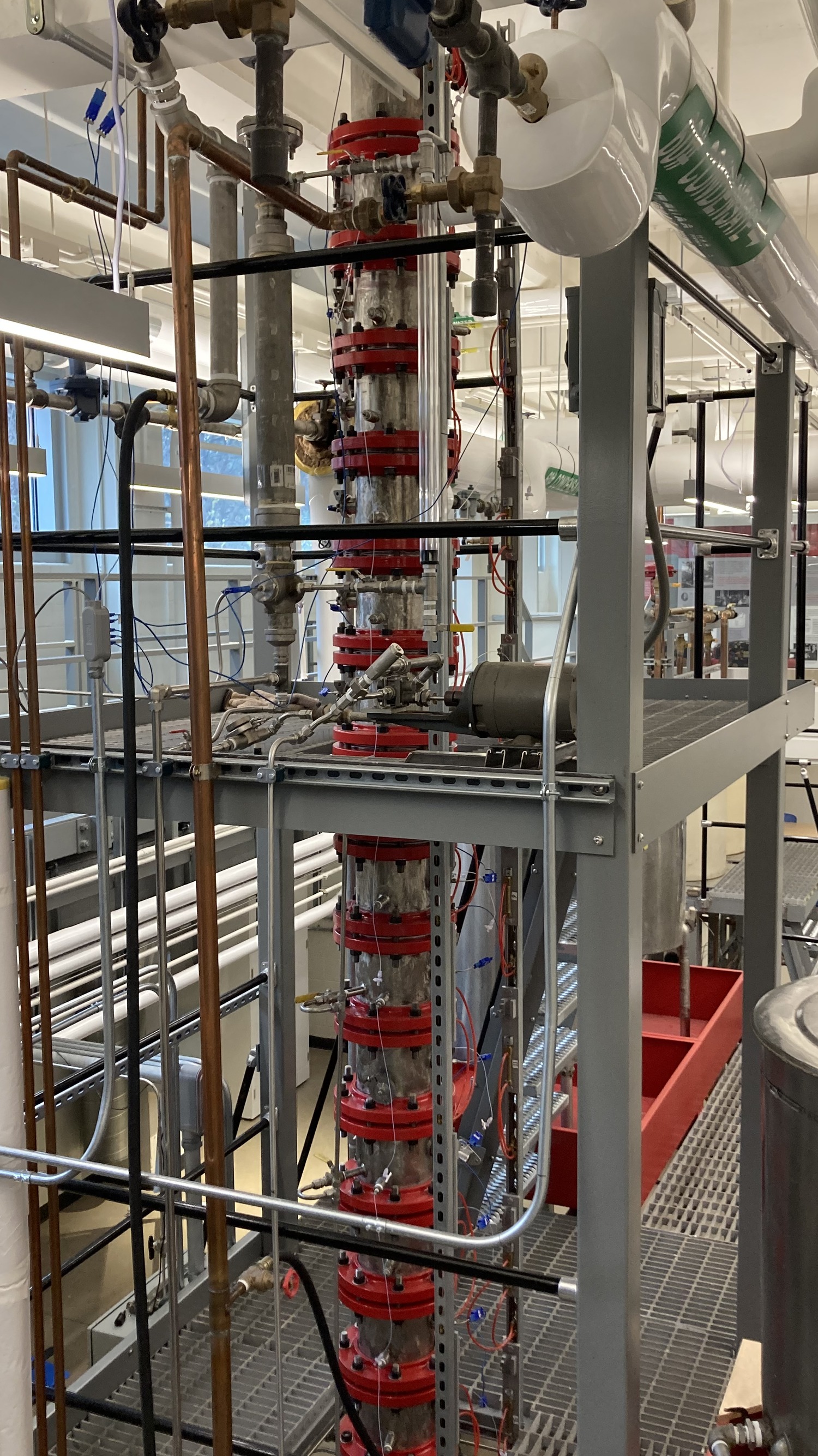}}};
\begin{scope}\clip[rounded corners=8pt] (photo.south west) rectangle (photo.north east);\node[inner sep=0pt] at (photo.center) {\includegraphics[width=4.2cm]{figures/lab_column.jpg}};\end{scope}
\draw[draw=ink,line width=0.9pt,rounded corners=8pt] (photo.south west) rectangle (photo.north east);
\draw[big] (3.12,7.8) to[bend left=38] node[above,font=\large\bfseries]{data} (4.42,7.8);
\draw[big] (4.42,6.9) to[bend left=38] node[below,font=\large\bfseries]{decisions} (3.12,6.9);
\draw[draw=ink,rounded corners=12pt,fill=white,line width=1.1pt] (4.45,4.0) rectangle (17,12.1);
\node[font=\Large\bfseries,text=ink,anchor=south] at (6.15,10.5) {Virtual system};
\node[inner sep=0pt] (visimg) at (6.15,7.6) {\phantom{\includegraphics[width=4.2cm]{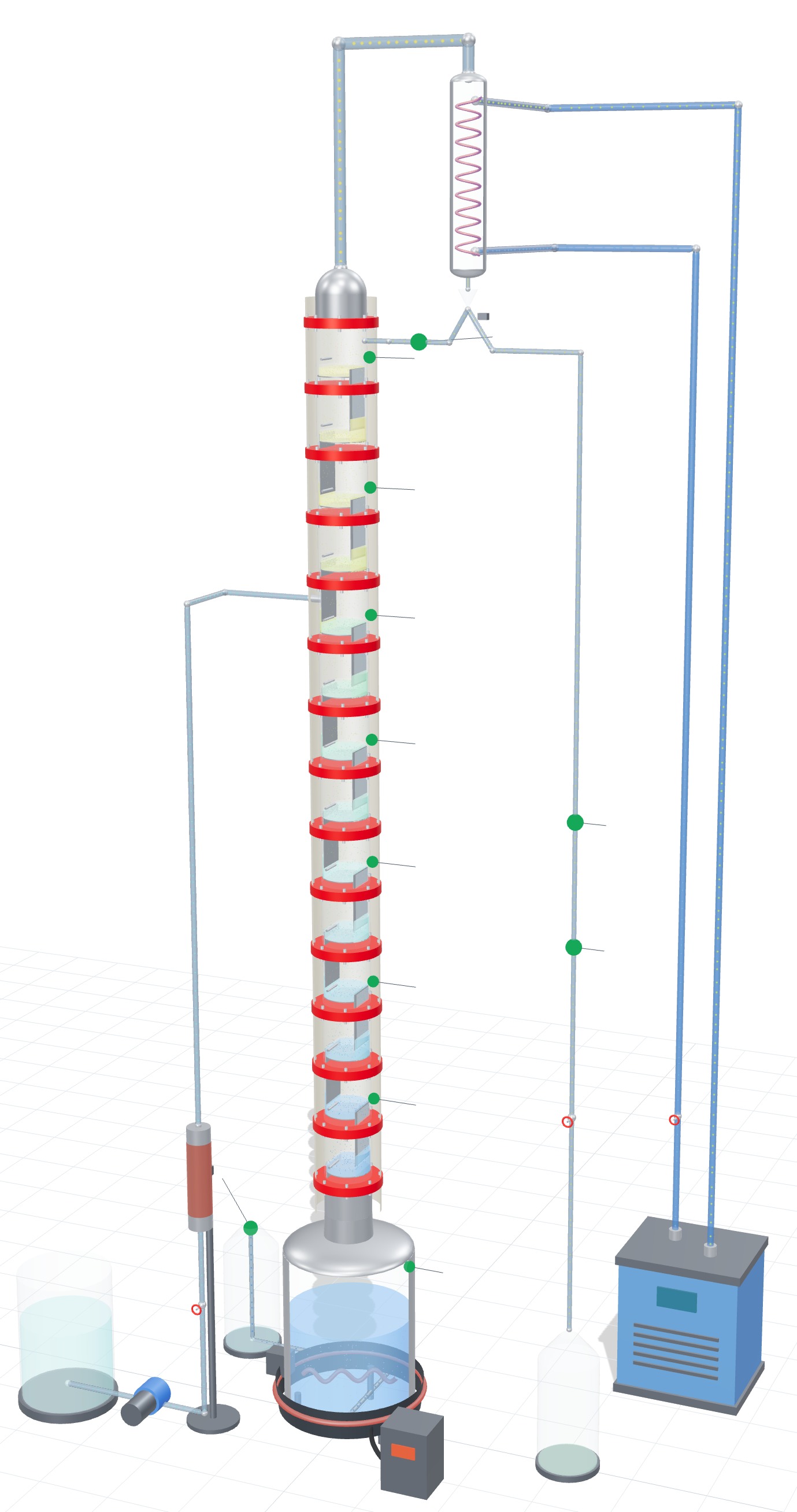}}};
\begin{scope}\clip[rounded corners=8pt] (visimg.south west) rectangle (visimg.north east);\node[inner sep=0pt] at (visimg.center) {\includegraphics[width=4.2cm]{figures/full_twin_clean.jpg}};\end{scope}
\draw[draw=ink,line width=0.9pt,rounded corners=8pt] (visimg.south west) rectangle (visimg.north east);
\def\ringc{12.6,7.95}
\foreach \n/\ang/\t in {vis/90/Visualization,inf/18/Inference,data/-54/Data,phys/-126/Physics,dec/162/Decisions}
  \path (\ringc) ++({2.95*cos(\ang)},{2.95*sin(\ang)}) node[box,font=\Large,text width=3.3cm] (\n) {\textbf{\t}};
\foreach \a/\b in {vis/inf,inf/data,data/phys,phys/dec,dec/vis} \draw[bi] (\a) to[bend left=24] (\b);
\foreach \a/\b in {vis/data,inf/phys,data/dec,phys/vis,dec/inf} \draw[bi] (\a) to[bend left=14] (\b);
\foreach \x/\t in {1.66/{Infer Physics},5.08/{Measure and Control},8.5/{Design and Layout},11.92/{Information Flow},15.34/{Scenarios and Risks}}
  \node[chip,text width=4.25cm,font=\large\bfseries] at (\x,3.2) {\t};
\node[use] at (2.7,2.1) {\textbf{\textcolor{uwred}{Research}}};
\node[use] at (8.5,2.1) {\textbf{\textcolor{uwred}{Education}}};
\node[use] at (14.3,2.1) {\textbf{\textcolor{uwred}{Outreach}}};
\draw[draw=ink,line width=0.9pt,rounded corners=8pt,fill=soft] (0,0.85) rectangle (17,1.5);
\node[text=black,font=\Large] at (8.5,1.175) {\textbf{Enabled by} visualization tools, computation tools, and large language models};
\end{tikzpicture}
}
\caption{A digital twin is a virtual system that replicates a physical system and that exchanges data and decisions with it, off-line or on-line. In our view, a digital twin has five fundamental interconnected elements: data, physics, decisions, visualization, and inference. The digital twin enables a broad range of tasks of relevance for research, education, and outreach.}
\label{fig:overview}
\end{figure}

Digital twins are a prominent concept in the chemical industry, where they are associated with real-time optimization and control, predictive maintenance, safety analysis, and operator training. The term is nevertheless used loosely, and most of the discussion concerns deployments that are connected to real data systems. In this paper we adopt a broader view; we describe what we consider a digital twin to be, we argue that the concept is valuable for research, education, and outreach as well as for operations, and we show that {\em twins of this kind can nowadays be developed by non-experts} using generative artificial intelligence (particularly large language models). Figure \ref{fig:overview} summarizes our view. 

We use a distillation column of the unit operations laboratory at the University of Wisconsin-Madison (UW-Madison) to motivate the discussion (see Figure \ref{fig:overview}). Students operate a multi-tray column that separates ethanol and water; for most of them, this is the largest and most complex piece of equipment that they operate as undergraduates. What they observe, however, is a steel shell, insulation, and a small number of instrument readings. The separation itself cannot be seen directly: nothing reveals the composition profile along the trays, the approach to flooding, or the slow movement of the temperature profile after a change in reflux. A single run can last hours (due to slow dynamics) and allows only a few operating scenarios and variables to be explored. Students have studied the physics and have used process simulators in their courses to understand and design this type of system, but an abstract flowsheet seen in class bears little resemblance to the actual equipment and its configuration. A digital twin of this column allows the user to look inside it, to observe the composition on every tray, including the trays on which nothing is measured, to follow a measurement from a sensor to an estimator and to a controller, to see an accelerated view of the system evolution, and to explore in seconds what-if scenarios that could not be staged on the equipment. The digital twin has been calibrated with data of the physical column, but it is not directly connected to it. We mention this to highlight that {\em the value of a digital twin does not depend on a real-time connection}; students can use the digital twin to understand the system (controls, sensors, timescales) and with this plan experiments or assess risks. 

The literature on digital twins is extensive, and we summarize only the aspects that bear on our perspective. The term is usually traced to product lifecycle management and to aerospace vehicles \cite{grieves2017,glaessgen2012}, and general reviews describe a rapidly growing body of work in manufacturing \cite{tao2019,jones2020,rasheed2020}. A widely used classification separates a digital model, a digital shadow, and a digital twin according to how tightly the digital object is integrated with the physical system \cite{kritzinger2018}, and a recent consensus study places bidirectional interaction between the virtual and the physical at the center of its definition \cite{nasem2024}; others have argued that a twin is, in essence, a model together with data \cite{wright2020how}, and a recent modeling hierarchy identifies physics-based, data-driven, and geometrical models as the fundamental elements in the construction of a twin \cite{liu2026}. In the chemical and process industries, reviews identify monitoring, failure prediction, what-if scenarios, optimization, and safety as the main uses \cite{mane2024digital,pal2025digital,bamberg2021,ors2020}, in continuity with the established practice of running first-principles physics models on-line \cite{pantelides2013}. Documented cases include petrochemical units \cite{min2019machine}, air separation units \cite{kender2021development}, and desalination plants \cite{vanrooij2021planning}. The longest-established related technology is the operator training simulator \cite{patle2014operator} (which is an off-line use of a digital twin). In education, interactive simulations and virtual laboratories have a long record \cite{wieman2008,dejong2013,potkonjak2016,koretsky2008,rasteiro2009,granjo2020,falconer2019}, and immersive tools have been proposed to expose students to processes that they cannot visit, with the caveat that they must be coupled to physical models \cite{kumar2021}; implementations have been reported for specific processes and pilot plants \cite{solmaz2021practical,carberry2022digital,galeazzi2024virtual}. A survey of heads of chemical engineering departments found that 3D and virtual or augmented reality models are considered well-suited to design, safety, and sustainability but are {\em held back by the cost of developing and maintaining them} \cite{udugama2023}. Large language models have recently been discussed for chemical engineering applications \cite{tsai2023,schweidtmann2024genai,venkatasubramanian2019}. 

From our perspective, a digital twin has {\em five fundamental interconnected elements}: data, physics, decisions, visualization, and inference. Among these, visualization is central. Models, data, estimators, and controllers have long been available to chemical engineers; what a digital twin truly enables is visualization: a realistic, interactive, 3D rendering of the system that is driven by a physical model and supporting data. Inference (statistical techniques for estimating unobserved states of a system from observable data) extends the visualization to what cannot be observed. Inference combined with visualization provides an augmented view of the system (an {\em augmented reality}) that changes what the user can see and understand. A couple of consequences follow. First, because a twin integrates the physical, information, and decision aspects of a process in a single object that can be examined at several scales, it fosters systems thinking and multi-scale thinking. Second, the usefulness of a twin extends well beyond process operations, to research (where a twin indicates which data are missing and thus informs the design of experiments), to education (where a twin connects concepts that are taught in separate courses), and to outreach (to communicate complex concepts in simple terms). We note that the twin elements are defined by the function/task that they perform and not by the technique used (which can vary), and not every twin requires all elements at the same depth.

Because visualization is central, visualization tools are the key enabler of digital twins, and the principal obstacle has been the cost (time and effort) of using them, since 3D graphics lie outside the training of most engineers. Along these lines, we emphasize throughout this paper that the creation of digital twins can be dramatically accelerated using {\em large language models} (LLMs). Used as coding assistants, LLMs generate realistic renderings, together with the physical models and interfaces that a twin requires. With these tools, each of the twins presented in this work was developed in approximately one to two days, most of which was spent on verification. What remains the task of the engineer is to verify and calibrate the twin, with data where they exist and with physics and engineering judgment where they do not, and to design it for its target audience. We also highlight the synergy between digital twins and educational video games: both are interactive, and the visualization tools on which twins rely originate in video games and computer animation. 

The {\em contributions of this paper} are: (i) a perspective on what a digital twin is, in terms of fundamental elements (data, physics, decisions, visualization, and inference), with visualization as the central one (Section \ref{sec:vision}); (ii) a discussion of its uses in research, education, and outreach, including the observation that non-experts (e.g., students) can develop and verify twins as well as use them (Section \ref{sec:uses}); (iii) the workflow that we have used to design twins with an LLM (Section \ref{sec:design}) and an account of the software tools that enable them (Section \ref{sec:tools}); and (iv) case studies, including a distillation column with estimation and control and the Tennessee Eastman process with optimization, control, and anomaly detection, which also shows how a twin can generate data for testing algorithms, together with a quantitative analysis of how the twins link the courses of a curriculum and an account of the literature data and models on which they rest (Section \ref{sec:cases}). Section \ref{sec:lessons} discusses lessons and limitations, particularly related to verification and calibration of a twin and the audience for which it is designed, and Section \ref{sec:conclusions} presents conclusions and future work. We have not assessed the effect of the twins on learning and make no claim about it.

To illustrate these developments, {\em we share the code, the documentation, and the data generated by two of our twins} (the distillation column and the Tennessee Eastman process), and all the twins discussed in this paper can be opened from a public page (Section \ref{sec:cases}). The {\em supplementary material} contains a couple of documents: the design protocol that we give to the LLM at the start of a new twin, illustrated with the distillation twin, and an audit of the data, models, and software of the twins.

\section{What Is a Digital Twin?}\label{sec:vision}

\subsection{A Virtual Replica}

We view a digital twin as a virtual, computer-generated replica of a physical system that reproduces the behavior of the system by combining data, physics, inference, and decisions, and that presents this behavior to the user through realistic visualization. The most familiar popular example is a flight simulator: a virtual replica of an aircraft that uses physical models and realistic displays to allow a pilot to experience how the aircraft responds in different scenarios, including equipment/sensor failures and weather conditions that would be too dangerous or too rare to rehearse in flight. In addition, a flight simulator can run faster than real time, which accelerates training and allows many scenarios and settings to be explored. The flight simulator also reveals that the common view of a digital twin as a replica that exchanges data with the physical system on-line and in both directions is somewhat misleading: {\em a flight simulator is a digital twin of an aircraft, and yet it has no on-line or bidirectional connection to any aircraft}. 

\begin{figure}[!tp]
\centering
\newcommand{\rp}[2]{\begin{minipage}[t]{0.325\textwidth}\centering\includegraphics[width=\textwidth]{figures/#1.jpg}\\[2pt]{\small\bfseries #2}\end{minipage}}
\rp{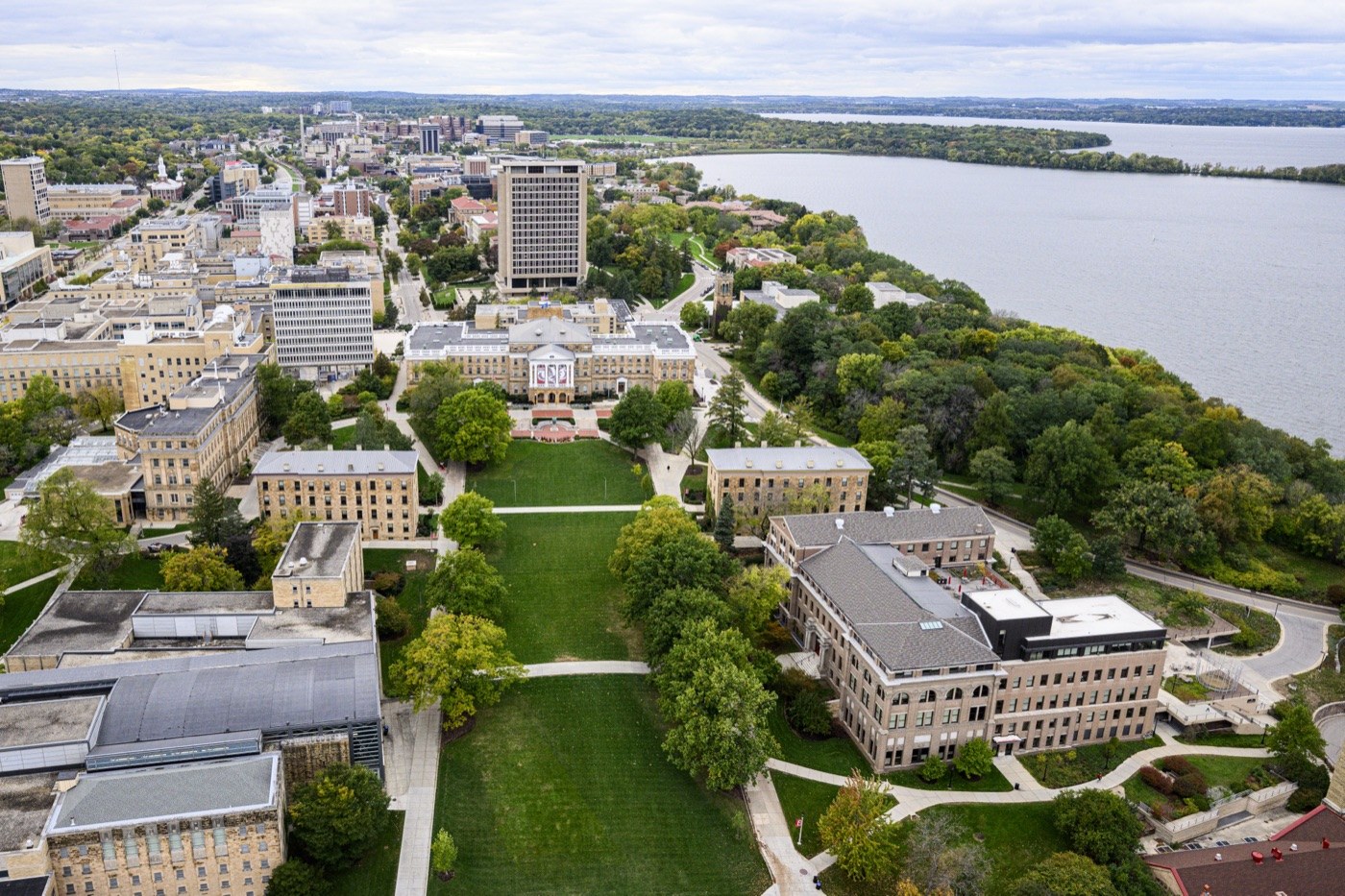}{Physical system}\hfill\rp{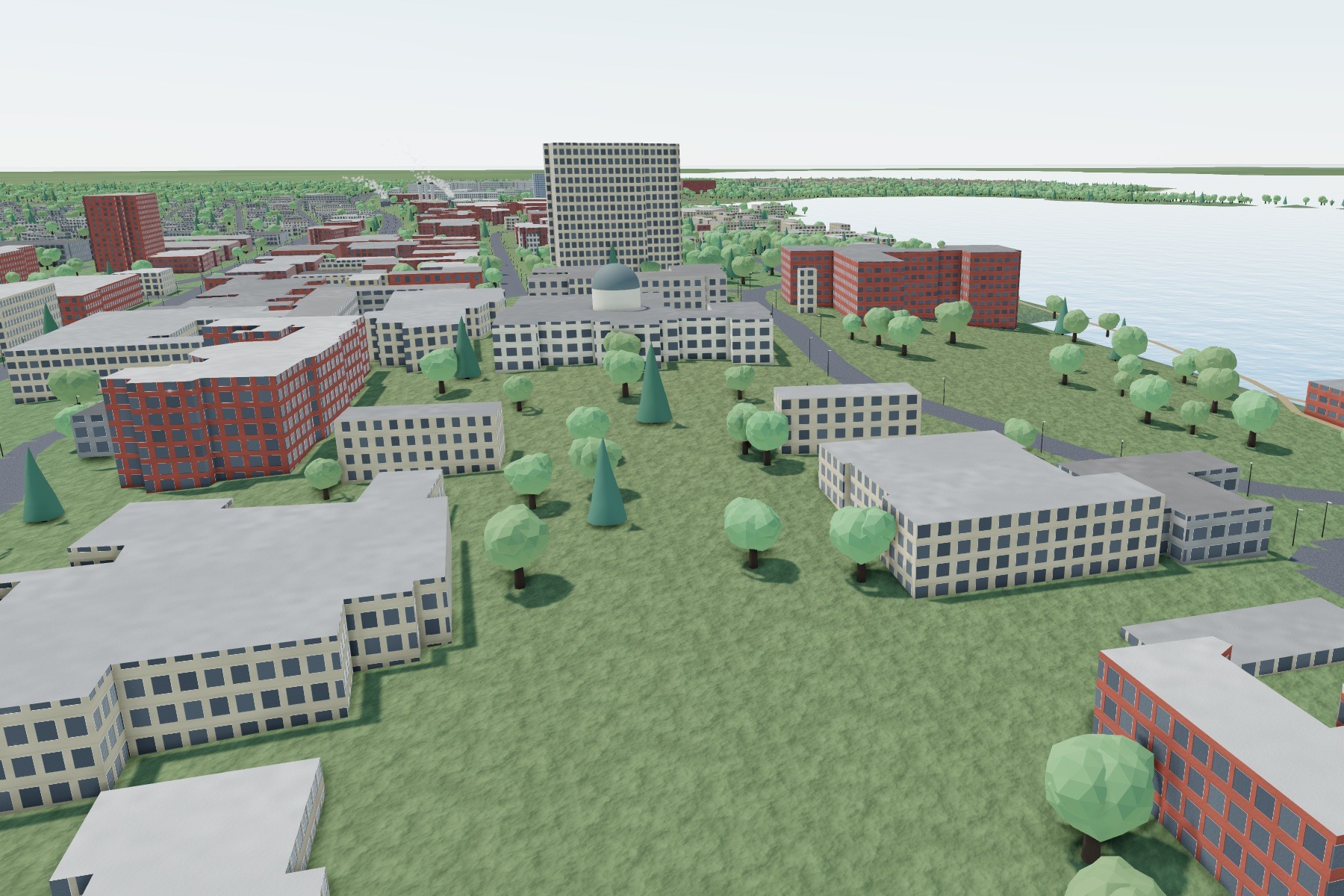}{Virtual replica}\hfill\rp{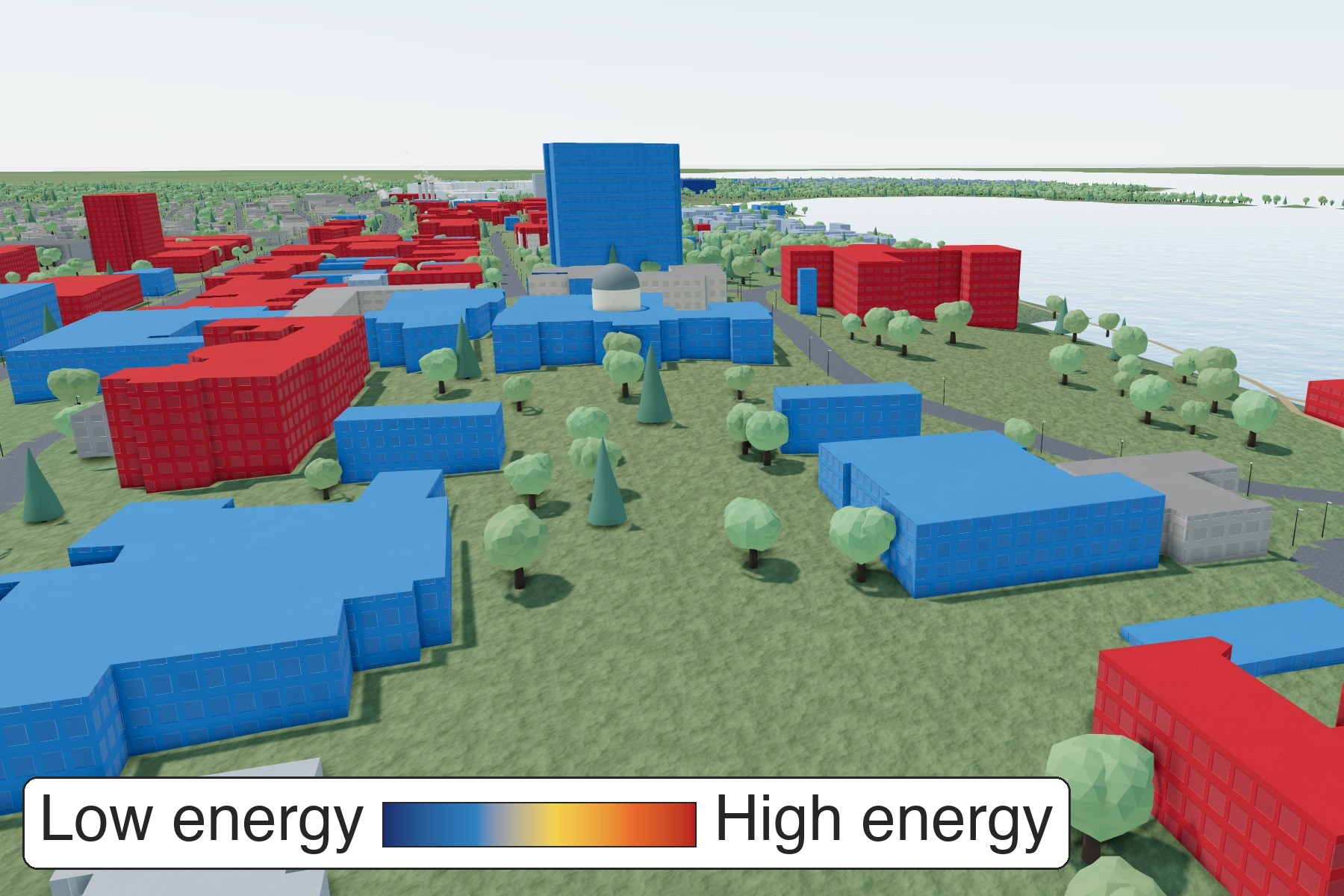}{Replica with data}\\[8pt]
\rp{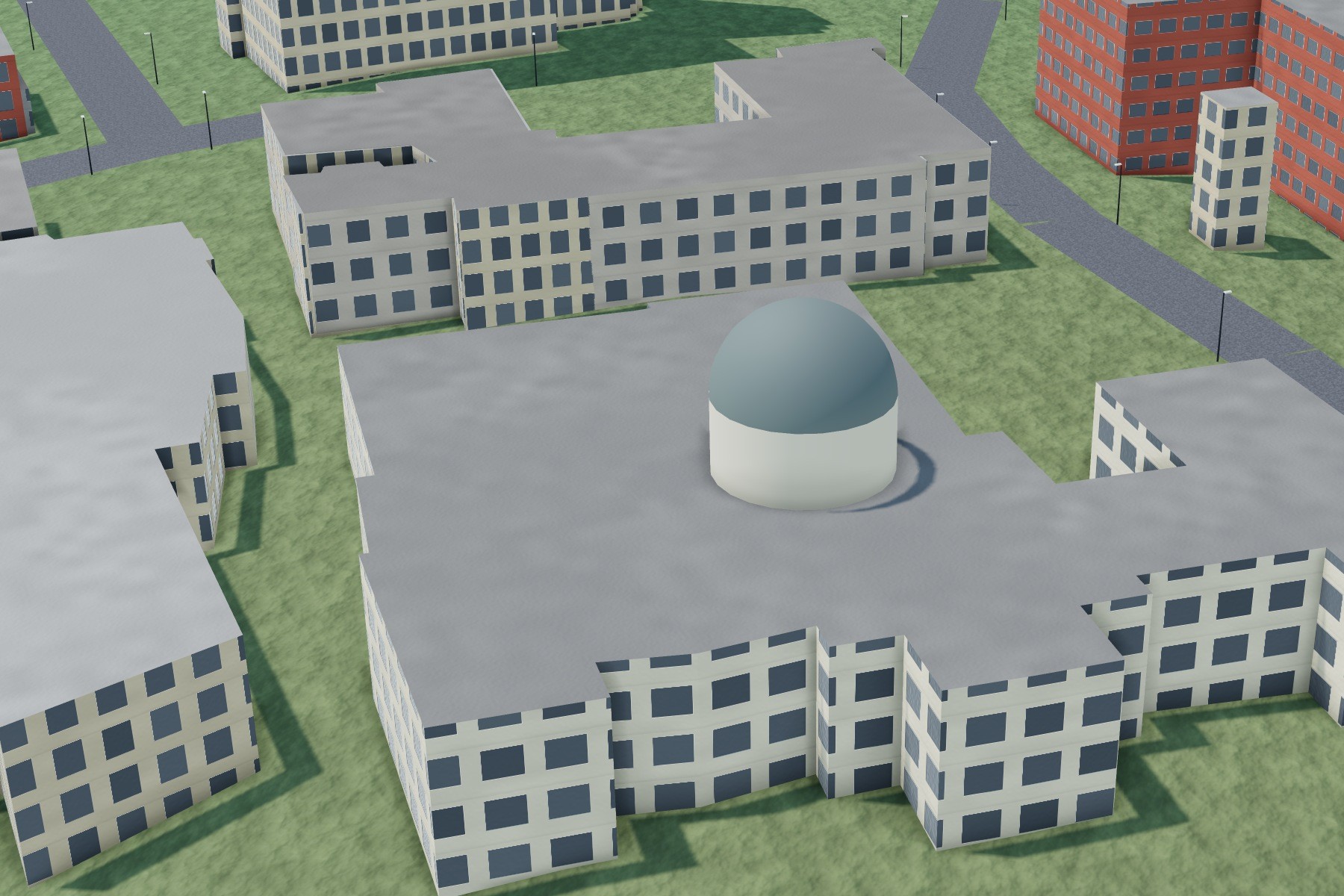}{One building}\hfill\rp{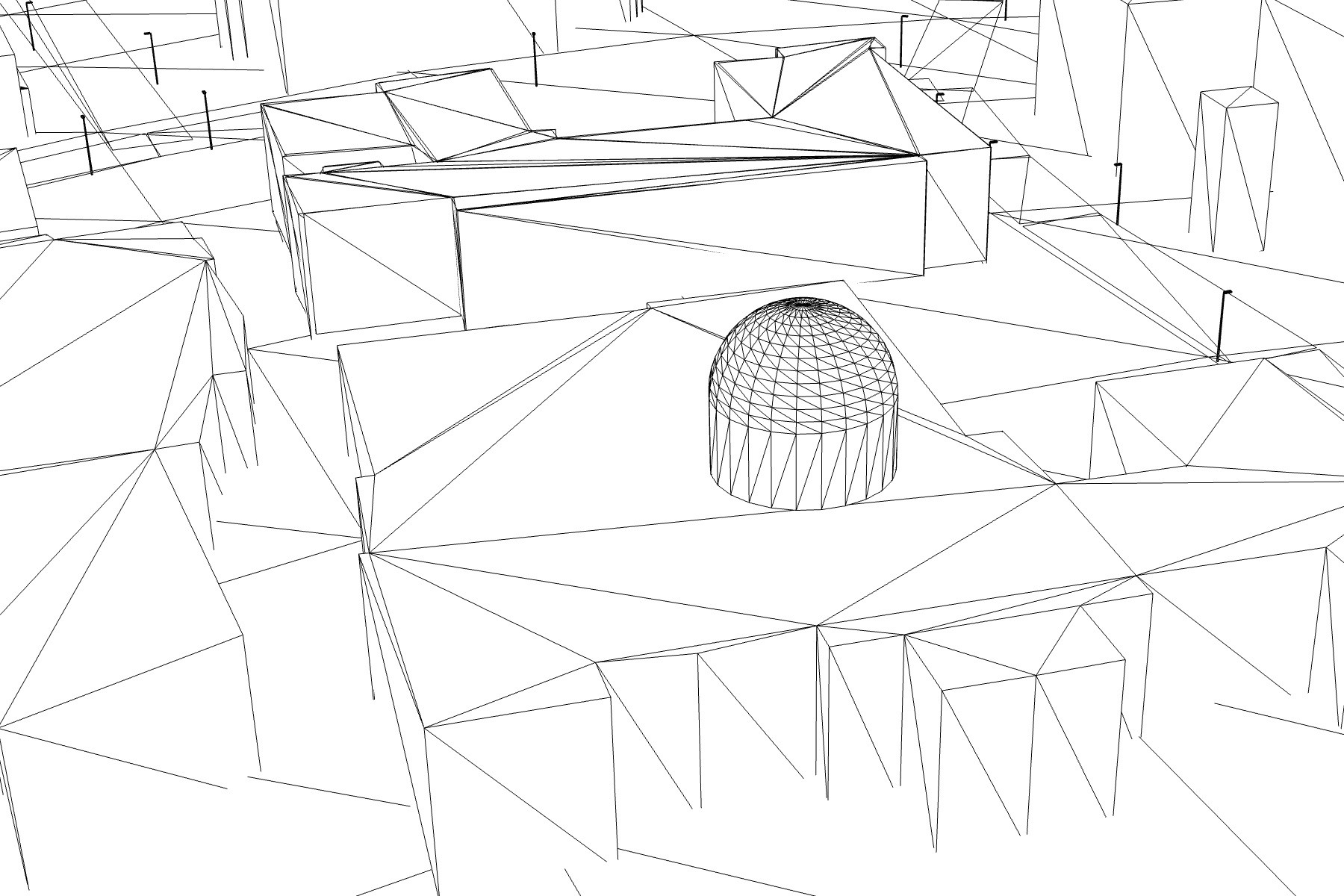}{Geometric mesh}\hfill\rp{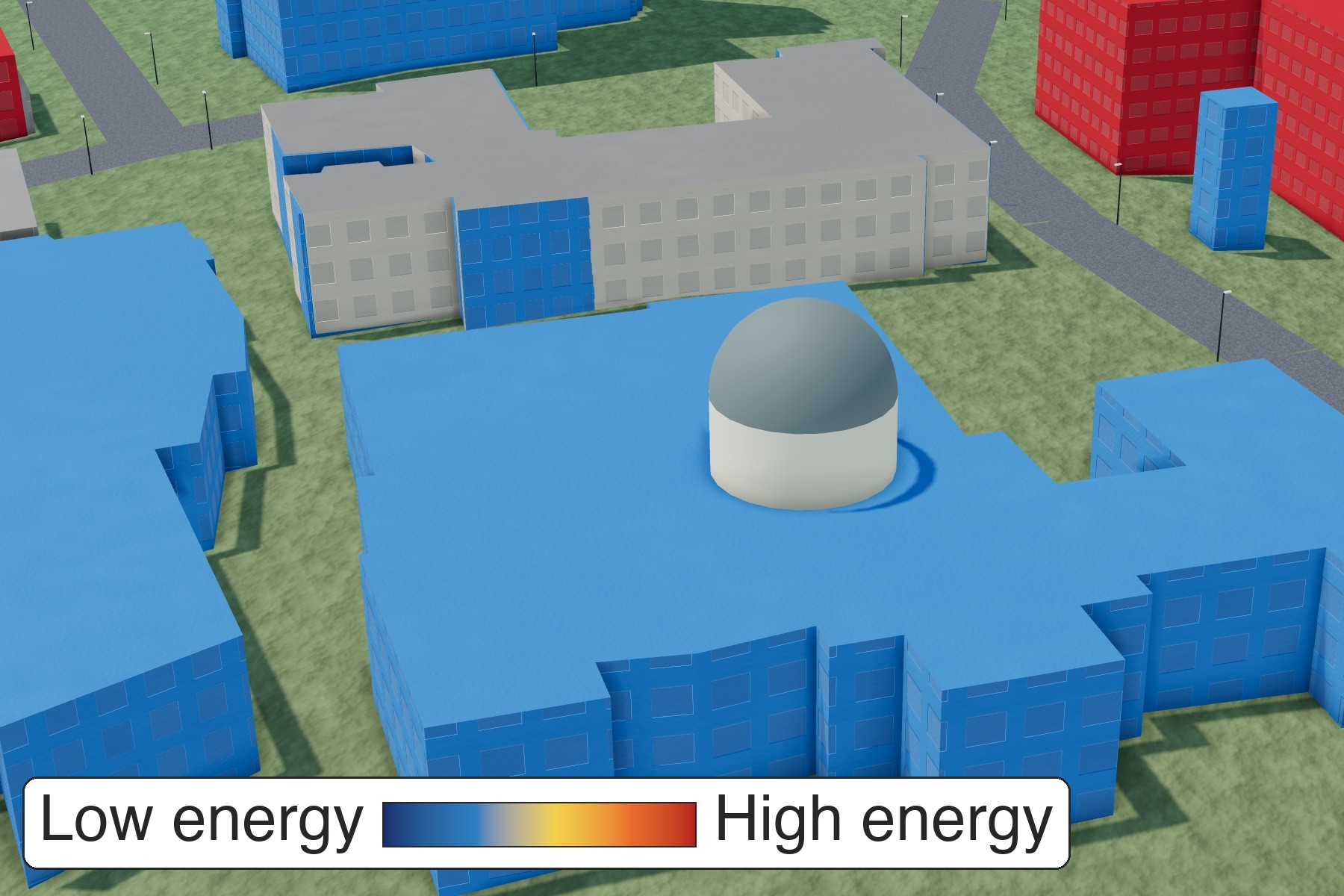}{Building with data}
\caption{A physical system and its virtual replica. Top: the UW-Madison campus, its rendering in the campus energy twin from the same viewpoint, and the same rendering with every campus building colored by its energy demand at that hour (blue is low, red is high; buildings outside the campus system are gray). Bottom: one building of the campus as rendered, as the geometric mesh behind the rendering, and with its energy data.}
\label{fig:replica}
\end{figure}

Figure \ref{fig:replica} shows an example of a physical system and its virtual replica: the campus of UW-Madison and its virtual replica. {\em The replica is not only a rendering}; behind the image there is a geometric mesh of every building (with implicit real physical dimensions), and attached to each building there are data, such as its energy demand at every hour of the year, which the twin can display on the same scene. This provides an augmented view of the real system. 

\begin{figure}[!tp]
\centering
\begin{tikzpicture}[x=1cm,y=1cm]
\node[inner sep=0pt,anchor=south west] (ext) at (0,0) {\includegraphics[width=7.0cm]{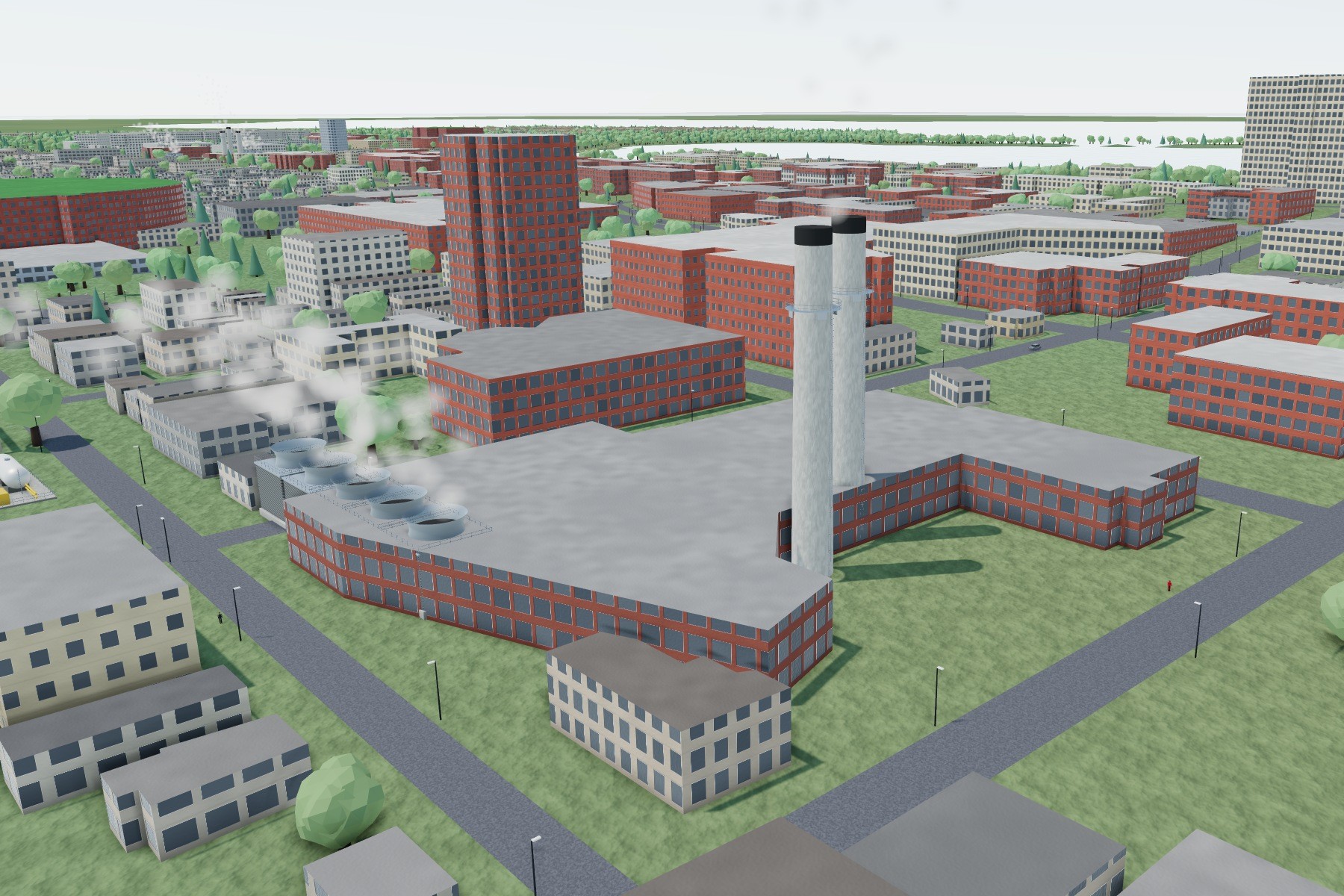}};
\node[inner sep=0pt,anchor=south west,draw=uwred,line width=1.2pt] (ins) at (7.9,0) {\includegraphics[height=6.6cm]{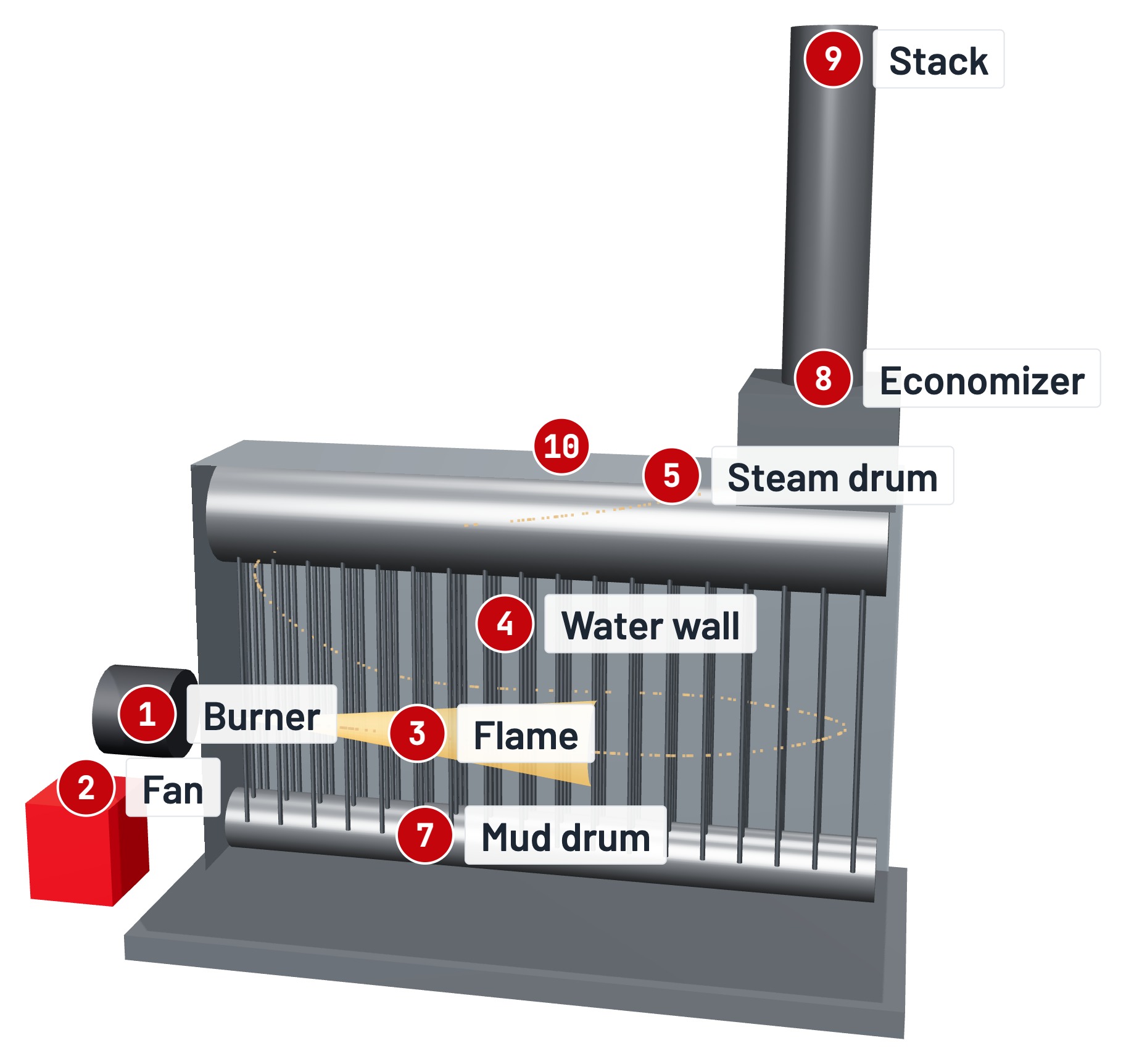}};
\draw[uwred,line width=1.2pt] (3.5,1.42) rectangle (5.04,2.71);
\draw[uwred,line width=0.8pt] (5.04,2.71) -- (ins.north west);
\draw[uwred,line width=0.8pt] (5.04,1.42) -- (ins.south west);
\node[font=\small\bfseries,anchor=north] at (3.5,-0.12) {Charter Street heating plant};
\node[font=\small\bfseries,anchor=north] at (ins.south) [yshift=-0.12cm] {Zoom in: gas-fired boiler};
\end{tikzpicture}

\vspace{10pt}
\begin{tikzpicture}[x=1cm,y=1cm]
\node[inner sep=0pt,anchor=south west] (ext) at (0,0) {\includegraphics[width=7.0cm]{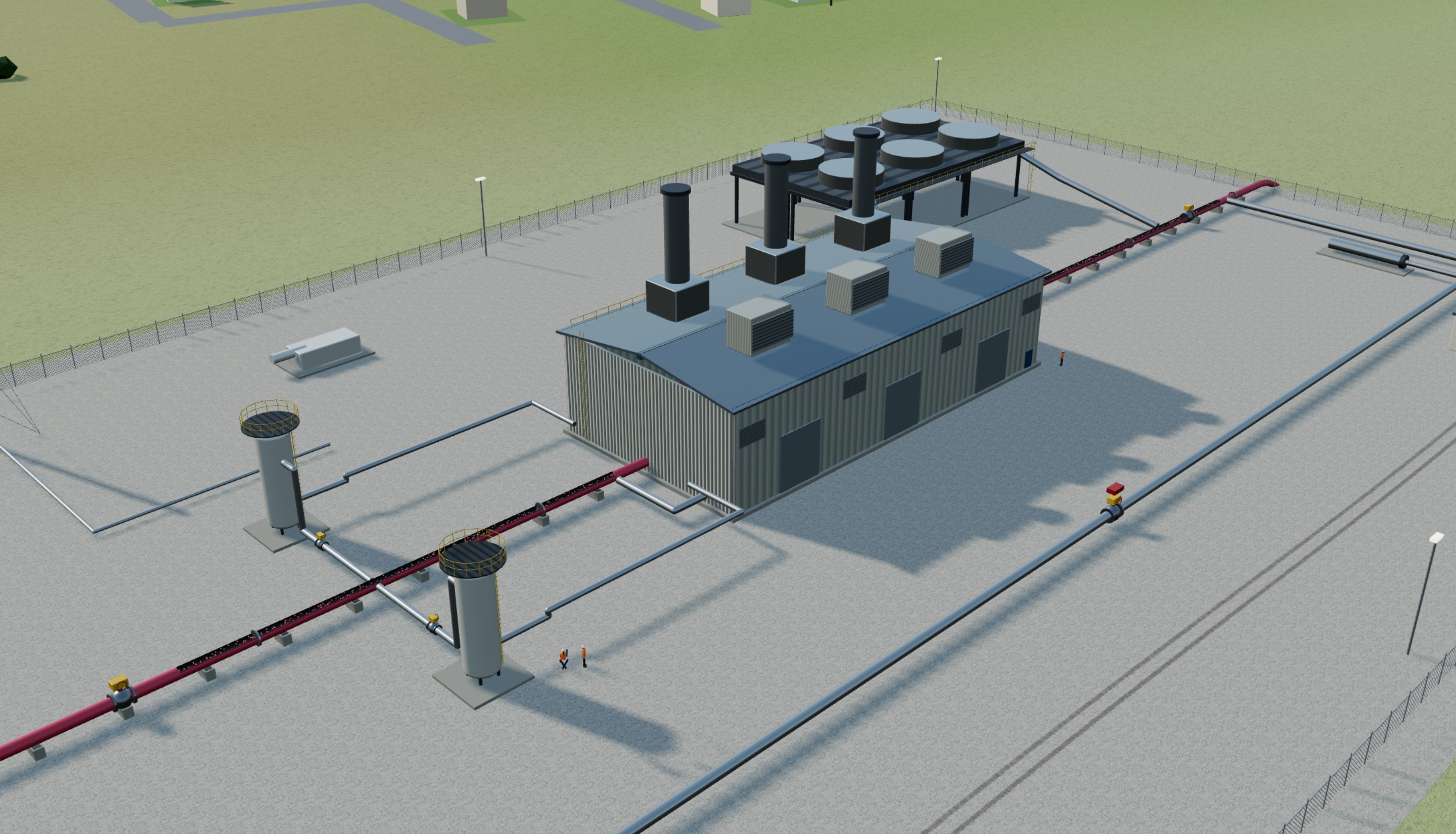}};
\node[inner sep=0pt,anchor=south west,draw=uwred,line width=1.2pt] (ins) at (7.9,0) {\includegraphics[height=6.2cm]{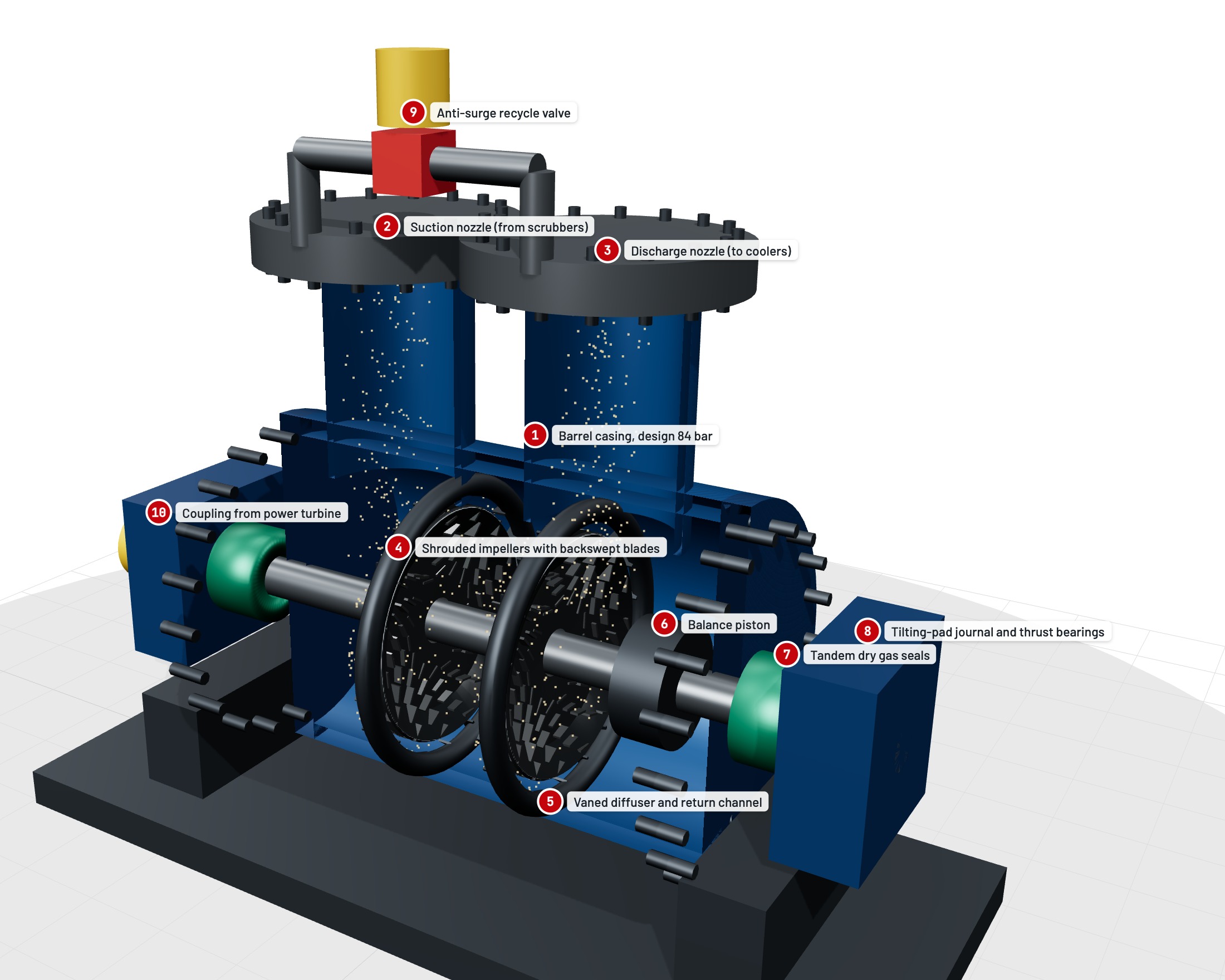}};
\draw[uwred,line width=1.2pt] (2.70,1.57) rectangle (5.03,2.92);
\draw[uwred,line width=0.8pt] (5.03,2.92) -- (ins.north west);
\draw[uwred,line width=0.8pt] (5.03,1.57) -- (ins.south west);
\node[font=\small\bfseries,anchor=north] at (3.5,-0.12) {Compressor station of a gas pipeline};
\node[font=\small\bfseries,anchor=north] at (ins.south) [yshift=-0.12cm] {Zoom in: centrifugal compressor};
\end{tikzpicture}
\caption{Seeing inside a system. Top: the Charter Street heating plant in the campus energy twin, and a zoom into the plant that shows a cutaway of one of its gas-fired boilers. Bottom: a compressor station in the natural gas pipeline twin, and a zoom into its building that shows a cutaway of one of the centrifugal compressors, with the gas moving through the impellers. The components are labeled in both cutaways.}
\label{fig:inside}
\end{figure}

The analogy carries over directly to a chemical process. A twin of a process allows a user, who may be an operator, an engineer, or a student, to experience how the real plant responds to decisions and to external events, to see the equipment in 3D, and to observe internal states that are not visible or measurable (the composition on a tray, the temperature inside a material, the internal flow of a pipeline). In other words, a virtual replica is particularly useful because {\em it allows us to see inside the system}. Figure \ref{fig:inside} shows a heating plant of the campus as it appears in the twin and a cutaway of one of its boilers, in which the burner, the flame, the water-wall tubes, and the steam drum can be inspected. We also show a compressor station of the natural gas pipeline twin and a cutaway of one of its centrifugal compressors, in which the impellers, the diffuser, the seals, and the bearings can be inspected. This feature allows the user to gain a multi-scale understanding of the system. 

\subsection{Digital Twins vs. Simulators}

\begin{figure}[!tp]
\centering
\newcommand{\vw}[2]{\begin{minipage}[t]{0.19\textwidth}\centering\fbox{\includegraphics[width=0.97\textwidth]{figures/view_#1.jpg}}\\[3pt]{\small\bfseries #2}\end{minipage}}
\setlength{\fboxsep}{0pt}\setlength{\fboxrule}{0.4pt}
\vw{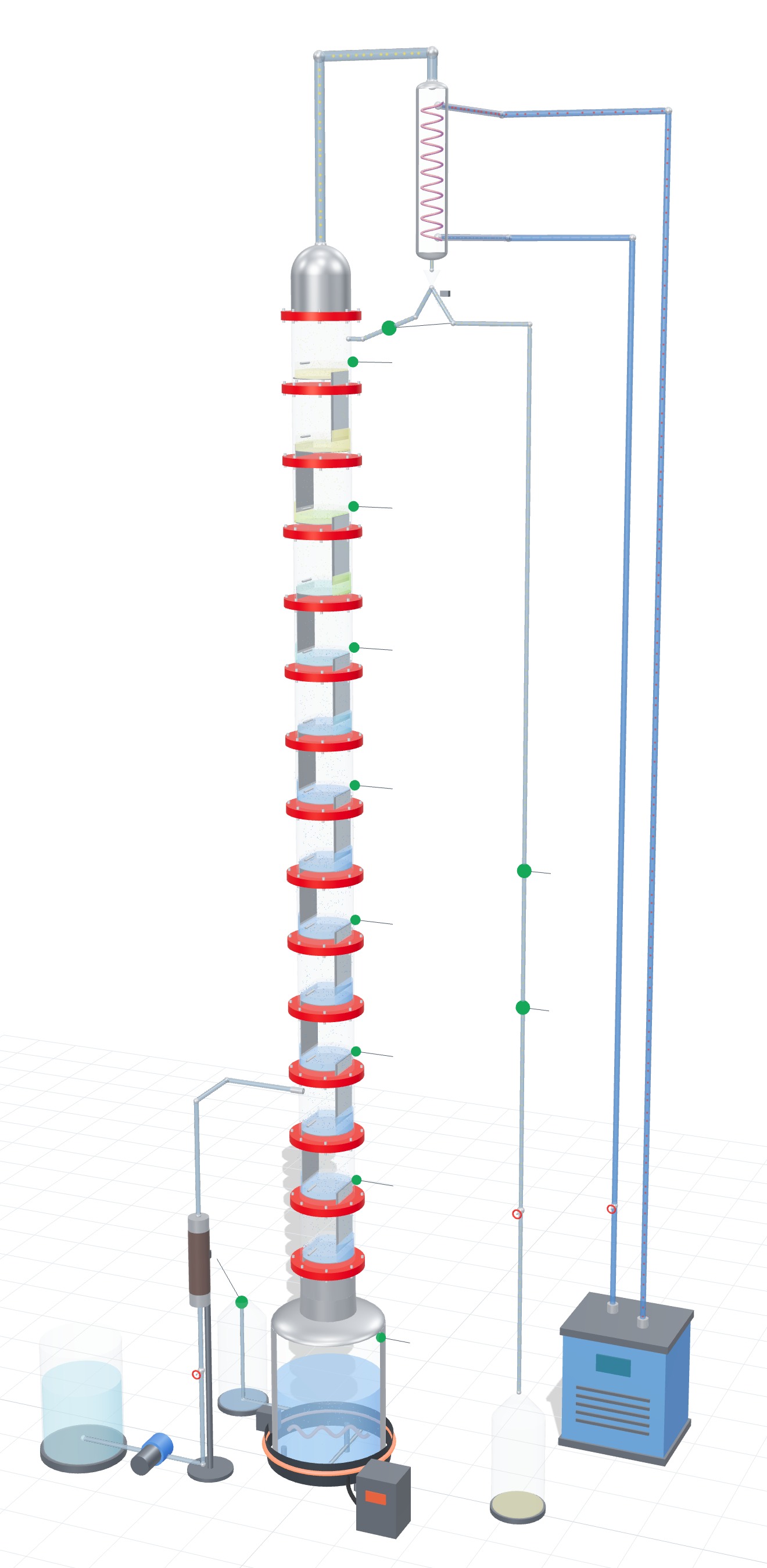}{Standard}\hfill\vw{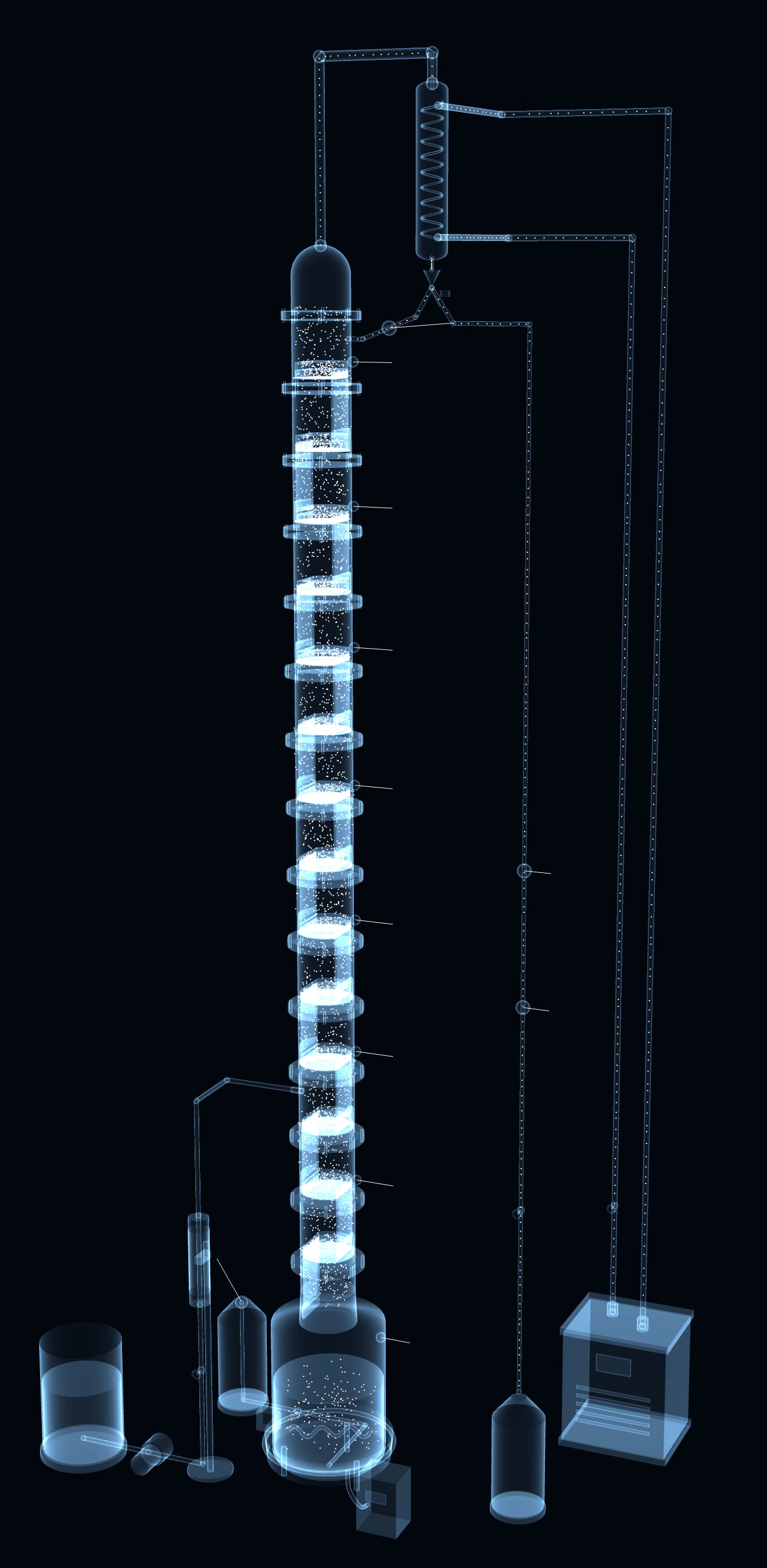}{X-ray}\hfill\vw{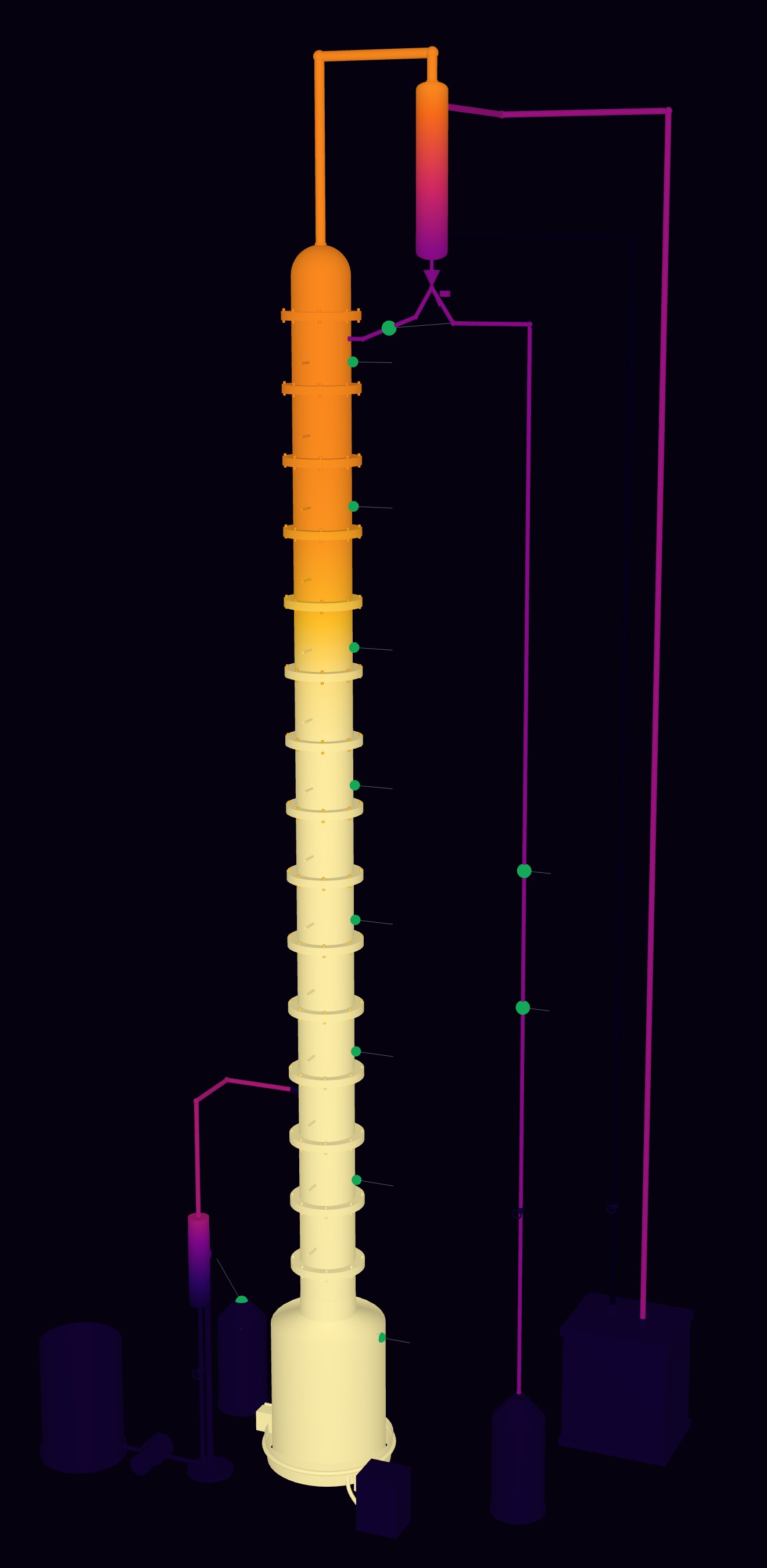}{Thermal}\hfill\vw{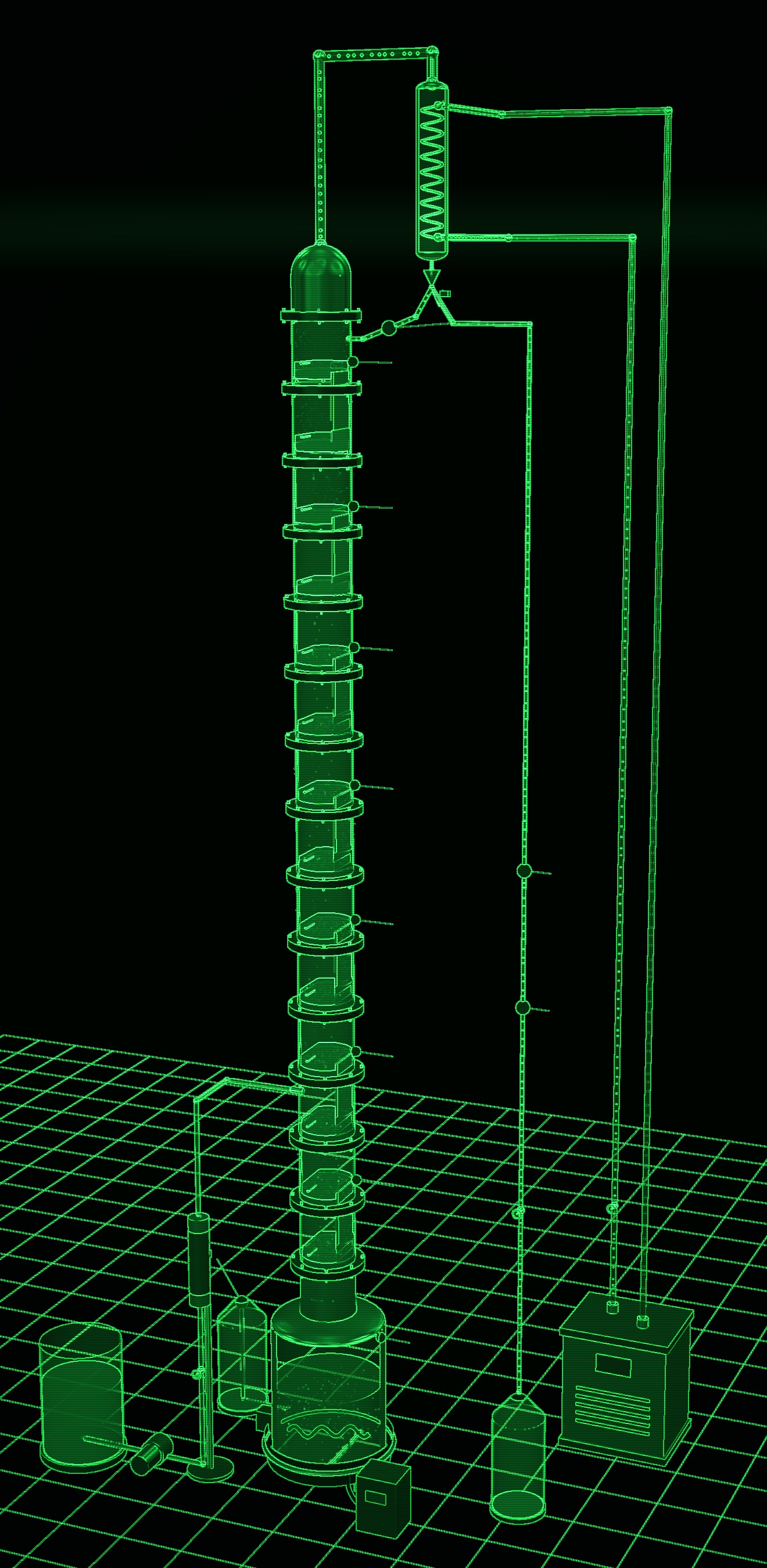}{Computer vision}\hfill\vw{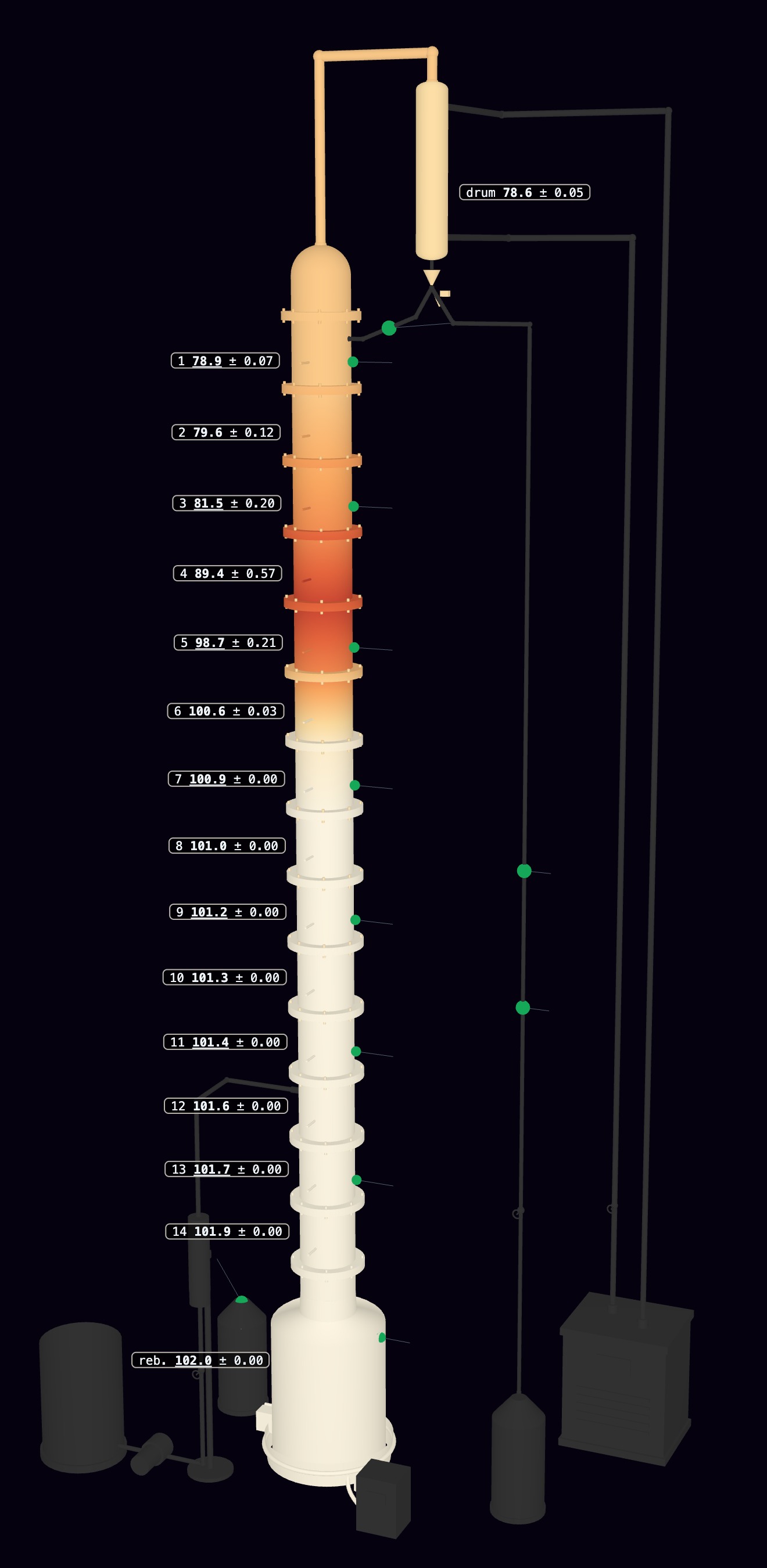}{Uncertainty}
\caption{Five views of the same distillation twin: the standard view of the equipment; an X-ray view of the trays and the liquid inside the column; a thermal view of the temperature field; a computer-vision view; and the inferred tray temperatures colored by their uncertainty (light: low; dark: high).}
\label{fig:distillation}
\end{figure}

People (including us) often confuse a digital twin with a simulator; these are similar in spirit, but there is a subtle and important difference. {\em Realistic visualization is what distinguishes a digital twin from the physical models and simulators} that chemical engineers have used for decades. Balances, thermodynamics, kinetics, estimators, controllers, and optimizers all exist in traditional tools. What a twin adds is a realistic geometric replica that resembles the actual equipment and that is fused with the quantities computed by the model and with the data produced by the system, so that the user sees what cannot be seen in the physical world: the interior of a vessel, a temperature field, a concentration profile, or the path of information from a sensor to a controller and to an actuator. Figure \ref{fig:distillation} illustrates this with five views of the same distillation column. 

Visualization is not just decoration; it gives the user \emph{augmented vision} and, with it, augmented understanding. It allows the user to see, and to imagine, what might be occurring inside a system, and this is what fosters understanding and idea generation. A student or an operator who can look inside a column begins to ask why the composition changes sharply on some trays and scarcely on others and wonders how we might be able to better place sensors to facilitate monitoring and reduce uncertainty. For example, Figure \ref{fig:distillation} renders the uncertainty of the compositions inferred from the physical model and the sensor data: it is concentrated in a few trays in the upper part of the column and is negligible in the lower part. This is consistent with the calibration results (Figure \ref{fig:calibration}): the composition changes sharply across the upper trays, where the estimates are most sensitive to the model and to the data and where the calibrated model deviates most from the laboratory samples; the lower trays contain nearly pure water. Visualization is also what makes a twin engaging and relatable to students, the general public, or a collaborator from another field. 

The augmented vision of a twin is of multiple kinds. One of them is the ability to see locations that cannot be reached, which geometry provides. Another is the ability to see quantities that are not measured, which requires inference. {\em Inference is a statistical technique} for estimating the unobserved state of a system from observable data. The state is understood in a broad sense: it comprises operating variables, such as temperatures, compositions, and flows, and also the condition of the equipment and of its materials. Most of what matters inside a process is not observed: tray compositions, the activity of a catalyst, the thickness of a fouling layer, or the wear of a vessel wall. Inference combines the observable data with the physical model, which relates the unobserved state to what is measured, and with prior knowledge, and it yields an estimate of that state together with its uncertainty. Soft sensors and state/parameter estimators, such as moving horizon estimators \cite{rao2003}, are inference techniques, and state estimation is regarded as a building block of industrial digital twins, with virtual sensing among its uses \cite{vanderauweraer2026}. {\em Inference is therefore the key complement of visualization}: the sensors report what we can see and the inference what we cannot see. Without inference, a visualization shows only geometry and the few quantities that happen to be measured; without visualization, inference produces a table of estimates that only a specialist reads. A third is the ability to see chemical engineering in a system in which it is not expected. A twin acts as a lens through which a familiar object reveals the balances, fluxes, and rates that govern it (the human body, for instance, can be seen as a chemical process), which helps people see the world through the eyes of a chemical engineer. 

A twin also conveys {\em dynamics and timescales}, because time in a twin can be accelerated or slowed. A lake that requires a winter to freeze can be observed in minutes, and a wax drop that moves too quickly to follow can be slowed. Chemical processes span timescales from fractions of a second to seasons, and observing them at a speed suited to the human eye conveys which are fast and which are slow in a way that a table of time constants does not. 

\subsection{Elements of a Digital Twin}

In our view, a digital twin has five fundamental elements: data, physics, decisions, visualization, and inference (Figure \ref{fig:overview}, Table \ref{tab:uses}). \emph{Physics} is the core: a physical model predicts how actions and external factors change the state of the system, at a level of fidelity that allows the twin to respond in real time; machine learning surrogates and hybrid models can be used where the complete physics is too slow \cite{vonstosch2014,bradley2022perspectives,karniadakis2021,cherifi2026}. \emph{Data} are the measurements and external signals that inform the twin, together with how they are generated (e.g., via algorithms) and how they flow in a communication network (e.g., from sensors to controllers to actuators). \emph{Inference} is the estimation of the unobserved state from observable data; what-if analysis is part of it, because it creates scenarios of states that have not been observed. \emph{Decisions} are the actions taken on the system, by a person or by an automated element such as a controller or an optimizer. Their nature depends on the purpose of the twin: they may concern design, control, the optimization of operation, or the experiments to be performed. \emph{Visualization} is the 3D geometric rendering of the system, combined with the data, the inferred states, and the decisions.

\begin{table}[!tp]
\centering
\caption{The five elements of a digital twin: what each element is and examples of what it includes. The elements are defined by the function that they perform and not by the technique that performs it, they are interconnected (Figure \ref{fig:overview}), and not every twin requires all of them at the same depth.}
\label{tab:uses}
\small
\begin{tabular}{L{1.2in} L{2.3in} L{2.6in}}
\specialrule{0.8pt}{0pt}{0pt}
\rowcolor{soft}\thd{Element} & \thd{What it is} & \thd{What it includes} \\
\specialrule{0.4pt}{0pt}{0pt}
\textbf{Data} & Measurements and external signals that inform the twin & Experimental, literature, and public data; sensors; networks and historians \\
\textbf{Physics} & A model that predicts how the system responds & Balances, thermodynamics, kinetics, and transport; surrogate and hybrid models \\
\textbf{Decisions} & Actions taken on the system & Design, control, optimization, experiments \\
\textbf{Visualization} & A realistic 3D rendering of the system & Views of the equipment, of its interior, and of measured and inferred states \\
\textbf{Inference} & Estimation of the unobserved state from observable data & Model calibration, state estimation, forecasting, fault detection, what-if scenarios \\
\specialrule{0.8pt}{0pt}{0pt}
\end{tabular}
\end{table}

An important distinction is that between physical flows and data flows. In a process, material and energy move through pipes and vessels; alongside them, measurement signals travel from sensors to estimators and controllers, and decision signals return to valves and pumps. A traditional simulator represents the first network and treats the second as instantaneous and perfect. A twin represents both, with the noise, sampling rates, delays, and failures of the information network, because {\em the behavior of the real system emerges from the two together}, and it can display both in the same scene. Such a framework has been referred to as a cyberphysical system \cite{jalving2019}. 

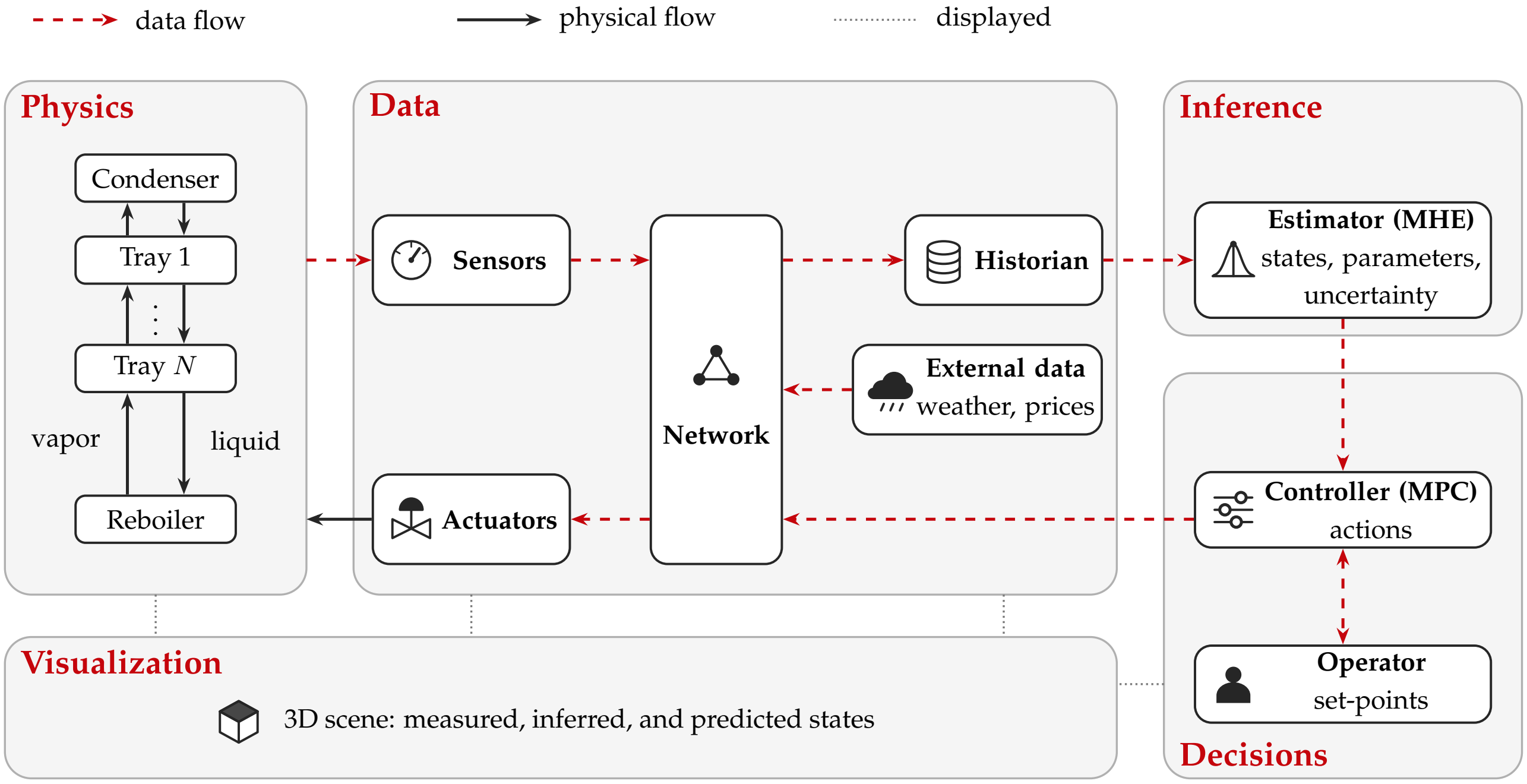
\begin{figure}[!tp]
\centering
\resizebox{\textwidth}{!}{
\begin{tikzpicture}[x=1cm,y=1cm,
  grp/.style={draw=g2,fill=soft!35,rounded corners=8pt,line width=0.6pt},
  glab/.style={font=\small\bfseries,text=uwred,anchor=north west,inner sep=3pt},
  b/.style={draw=ink,fill=white,rounded corners=5pt,line width=0.7pt,align=center,font=\scriptsize,minimum height=0.95cm,text width=2.2cm,inner sep=2pt},
  dat/.style={-{Stealth[length=5pt]},line width=0.9pt,draw=uwred,dashed},
  phy/.style={-{Stealth[length=5pt]},line width=0.9pt,draw=ink},
  vis/.style={line width=0.6pt,draw=line,densely dotted}]

\tikzset{ic/.style={line width=0.7pt,draw=ink,line cap=round,line join=round},
  pics/sensor/.style={code={\draw[ic,fill=white] (0,0) circle (0.2); \foreach \a in {150,90,30} \draw[ic,line width=0.5pt] (\a:0.14) -- (\a:0.2); \draw[ic,draw=ink,line width=0.9pt] (0,0) -- (55:0.15); \fill[ink] (0,0) circle (0.03);}},
  pics/network/.style={code={\draw[ic] (-0.18,-0.14) -- (0,0.16) -- (0.18,-0.14) -- cycle; \fill[ink] (-0.18,-0.14) circle (0.065) (0.18,-0.14) circle (0.065); \fill[ink] (0,0.16) circle (0.065);}},
  pics/database/.style={code={\draw[ic,fill=white] (-0.17,-0.17) -- (-0.17,0.13) arc (180:0:0.17 and 0.07) -- (0.17,-0.17) arc (0:-180:0.17 and 0.07); \draw[ic] (-0.17,0.13) arc (180:360:0.17 and 0.07); \draw[ic,draw=ink] (-0.17,0.03) arc (180:360:0.17 and 0.07); \draw[ic] (-0.17,-0.07) arc (180:360:0.17 and 0.07);}},
  pics/cloud/.style={code={\fill[ink] (-0.1,0) circle (0.1) (0.03,0.06) circle (0.13) (0.14,-0.01) circle (0.09) (-0.19,-0.04) circle (0.06); \fill[ink] (-0.19,-0.1) rectangle (0.14,0); \draw[ic,draw=ink] (-0.08,-0.15) -- (-0.11,-0.22) (0.02,-0.15) -- (-0.01,-0.22) (0.12,-0.15) -- (0.09,-0.22);}},
  pics/valve/.style={code={\draw[ic,fill=white] (-0.2,-0.2) -- (-0.2,0) -- (0,-0.1) -- cycle; \draw[ic,fill=white] (0.2,-0.2) -- (0.2,0) -- (0,-0.1) -- cycle; \draw[ic] (0,-0.1) -- (0,0.1); \draw[ic,draw=ink,fill=ink] (-0.12,0.1) arc (180:0:0.12) -- cycle;}},
  pics/estimate/.style={code={\draw[ic] (-0.22,-0.17) -- (0.22,-0.17); \draw[ic] plot[smooth,domain=-0.21:0.21,samples=21] (\x,{-0.17+0.34*exp(-(\x*\x)/0.012)}); \draw[ic,draw=ink] (0,-0.17) -- (0,0.17); \fill[ink] (0,0.17) circle (0.035);}},
  pics/sliders/.style={code={\foreach \y/\x in {0.13/0.08,0/-0.09,-0.13/0.03} {\draw[ic] (-0.2,\y) -- (0.2,\y); \fill[white] (\x,\y) circle (0.055); \draw[ic,draw=ink,line width=0.9pt] (\x,\y) circle (0.055);}}},
  pics/person/.style={code={\fill[ink] (0,0.1) circle (0.085); \fill[ink] (-0.18,-0.2) -- (-0.18,-0.12) arc (180:0:0.18 and 0.14) -- (0.18,-0.2) -- cycle;}},
  pics/cube/.style={code={\draw[ic,fill=white] (0,-0.22) -- (0.2,-0.11) -- (0.2,0.11) -- (0,0.22) -- (-0.2,0.11) -- (-0.2,-0.11) -- cycle; \draw[ic] (-0.2,0.11) -- (0,0) -- (0.2,0.11) (0,0) -- (0,-0.22); \fill[ink,opacity=0.85] (0,0.22) -- (0.2,0.11) -- (0,0) -- (-0.2,0.11) -- cycle; \draw[ic] (0,0.22) -- (0.2,0.11) -- (0,0) -- (-0.2,0.11) -- cycle;}}}
\newcommand{\ib}[1]{\hspace*{0.6cm}\begin{minipage}{\dimexpr\linewidth-0.6cm\relax}\centering #1\end{minipage}}
\draw[grp] (-0.2,0.2) rectangle (3.0,5.65);     \node[glab] at (-0.15,5.63) {Physics};
\draw[grp] (3.5,0.2) rectangle (11.6,5.65);     \node[glab] at (3.55,5.63) {Data};
\draw[grp] (12.1,2.95) rectangle (15.9,5.65);   \node[glab] at (12.15,5.63) {Inference};
\draw[grp] (12.1,-1.75) rectangle (15.9,2.55); \node[glab,anchor=south west] at (12.15,-1.73) {Decisions};
\draw[grp] (-0.2,-1.75) rectangle (11.6,-0.25);\node[glab] at (-0.15,-0.27) {Visualization};
\tikzset{st/.style={draw=ink,fill=white,rounded corners=3pt,line width=0.7pt,align=center,font=\scriptsize,minimum height=0.5cm,minimum width=1.7cm,inner sep=1pt}}
\node[st] (cond) at (1.4,4.62) {Condenser};
\node[st] (tr1) at (1.4,3.75) {Tray 1};
\node[font=\scriptsize] (dots) at (1.4,3.22) {$\vdots$};
\node[st] (trn) at (1.4,2.6) {Tray $N$};
\node[st] (reb) at (1.4,1.0) {Reboiler};
\foreach \a/\b in {tr1/cond,trn/tr1,reb/trn} {\draw[phy] ([xshift=-0.3cm]\a.north) -- ([xshift=-0.3cm]\b.south); \draw[phy] ([xshift=0.3cm]\b.south) -- ([xshift=0.3cm]\a.north);}
\node[font=\scriptsize,anchor=east] at (0.95,1.8) {vapor}; \node[font=\scriptsize,anchor=west] at (1.85,1.8) {liquid};
\node[b,text width=1.95cm] (sen) at (4.75,3.75) {\ib{\textbf{Sensors}}}; \pic at ([xshift=0.42cm]sen.west) {sensor};
\node[b,text width=1.25cm,minimum height=3.7cm] (net) at (7.35,2.375) {\rule{0pt}{0.75cm}\\\textbf{Network}}; \pic at ([yshift=0.25cm]net.center) {network};
\node[b,text width=1.95cm] (his) at (10.4,3.75) {\ib{\textbf{Historian}}}; \pic at ([xshift=0.42cm]his.west) {database};
\node[b,text width=2.5cm] (ext) at (10.12,2.375) {\ib{\textbf{External data}\\weather, prices}}; \pic at ([xshift=0.42cm]ext.west) {cloud};
\node[b,text width=1.95cm] (act) at (4.75,1.0) {\ib{\textbf{Actuators}}}; \pic at ([xshift=0.42cm]act.west) {valve};
\node[b,text width=3.0cm] (mhe) at (14.0,3.75) {\ib{\textbf{Estimator (MHE)}\\states, parameters,\\uncertainty}}; \pic at ([xshift=0.42cm]mhe.west) {estimate};
\node[b,text width=3.0cm,minimum height=0.8cm] (mpc) at (14.0,1.1) {\ib{\textbf{Controller (MPC)}\\actions}}; \pic at ([xshift=0.42cm]mpc.west) {sliders};
\node[b,text width=3.0cm,minimum height=0.8cm] (opr) at (14.0,-0.75) {\ib{\textbf{Operator}\\set-points}}; \pic at ([xshift=0.42cm]opr.west) {person};
\node[font=\scriptsize] (vtx) at (5.9,-1.15) {3D scene: measured, inferred, and predicted states}; \pic at ([xshift=-0.35cm]vtx.west) {cube};
\draw[dat] (3.0,3.75) -- (sen);
\draw[dat] (sen) -- (net.west|-sen); \draw[dat] (net.east|-his) -- (his); \draw[dat] (ext) -- (net);
\draw[dat] (his) -- (mhe.west|-his);
\draw[dat] (mhe) -- (mpc);
\draw[dat] (mpc.west|-act) -- (net.east|-act); \draw[dat] (net.west|-act) -- (act);
\draw[phy] (act) -- (3.0,1.0);
\draw[dat,{Stealth[length=5pt]}-{Stealth[length=5pt]}] (mpc) -- (opr);
\foreach \p in {1.4,4.75,10.4} \draw[vis] (\p,0.2) -- (\p,-0.25);
\draw[vis] (12.1,-0.75) -- (11.6,-0.75);
\draw[dat] (0.1,6.3) -- (1.0,6.3); \node[font=\scriptsize,anchor=west] at (1.05,6.3) {data flow};
\draw[phy] (4.6,6.3) -- (5.5,6.3); \node[font=\scriptsize,anchor=west] at (5.55,6.3) {physical flow};
\draw[vis] (8.6,6.3) -- (9.5,6.3); \node[font=\scriptsize,anchor=west] at (9.55,6.3) {displayed};
\end{tikzpicture}
}
\caption{Physical and data/information flows in the distillation twin, organized by the five elements of a digital twin. The figure shows the dual view of flows: physical flows (solid) inside the column and between the actuators and the column, and data flows (dashed) everywhere else, from the column to the sensors, the estimator, the controller, and back to the actuators.}
\label{fig:infoflow}
\end{figure}

The distillation twin illustrates the five elements and how they are connected (Figure \ref{fig:infoflow}). The readings of the sensors travel through a network, with its latency and lost packets, to a historian; an estimator infers the states and parameters of the column from the data that have arrived; a controller uses the estimate to compute the next decisions, which return to the actuators through the same network; and the visualization displays the measured, inferred, and predicted states together with their uncertainty. {\em The elements depicted here are not just sketches}: the twin contains a high-fidelity dynamic physics model of the column, a moving horizon estimator, and a model predictive controller (Figure \ref{fig:equations}), which the user can open and inspect.

\begin{figure}[!tp]
\centering
\newcommand{\eqpanel}[3]{\begin{minipage}[t]{#1}\setlength{\fboxsep}{0pt}%
\colorbox{soft}{\makebox[\linewidth][l]{\rule[-4pt]{0pt}{14pt}\hspace{6pt}\textcolor{black}{\small\bfseries #2}}}\\[-1pt]
\setlength{\fboxsep}{5pt}\fcolorbox{ink}{white}{\begin{minipage}[t]{\dimexpr\linewidth-10pt-0.8pt\relax}\scriptsize\setlength{\abovedisplayskip}{3pt}\setlength{\belowdisplayskip}{3pt}\setlength{\abovedisplayshortskip}{2pt}\setlength{\belowdisplayshortskip}{2pt}#3\end{minipage}}\end{minipage}}
\newcommand{\eqh}[1]{\par\vspace{2pt}{\bfseries\color{uwred}#1}\par}
\eqpanel{\textwidth}{Physics: tray-by-tray model}{%
\begin{minipage}[t]{0.47\linewidth}
\eqh{Stage balances}
\[\tfrac{dM_i}{dt}=L_{i-1}+V_{i+1}+F_i-L_i-V_i\]
\[\tfrac{d(M_ix_i)}{dt}=L_{i-1}x_{i-1}+V_{i+1}y_{i+1}+F_iz_F-L_ix_i-V_iy_i\]
\[\begin{aligned}\tfrac{d(M_ih_i)}{dt}={}&L_{i-1}h_{i-1}+V_{i+1}H_{i+1}+F_ih_F\\[-2pt]&-L_ih_i-V_iH_i-Q_{loss,i}\end{aligned}\]
\eqh{Phase equilibrium}
\[y_k^{*}P=x_k\,\gamma_k(x,T)\,P_k^{sat}(T),\quad \textstyle\sum_k x_k\gamma_kP_k^{sat}(T_i)=P_i\]
\[\ln\gamma_1=x_2^2\Big[\tau_{21}\Big(\tfrac{G_{21}}{x_1+x_2G_{21}}\Big)^{2}+\tfrac{\tau_{12}G_{12}}{(x_2+x_1G_{12})^2}\Big]\]
\[G_{ij}=e^{-\alpha\tau_{ij}},\qquad \log_{10}P_k^{sat}=A_k-\tfrac{B_k}{T+C_k}\]
\eqh{Tray efficiency}
\[y_i=y_{i+1}+E_{MV,i}\,(y_i^{*}-y_{i+1}),\quad E_0=0.492\,(\alpha\,\mu_L)^{-0.245}\]
\end{minipage}\hfill\begin{minipage}[t]{0.47\linewidth}
\eqh{Enthalpies}
\[h_L=\big(\textstyle\sum_kx_kC_{p,k}^{L}\big)(T-T_{ref})+h^{E}\]
\[H_V=\textstyle\sum_ky_k\big[C_{p,k}^{L}(T-T_{ref})+\Delta H_{vap,k}(T)\big]\]
\eqh{Tray hydraulics}
\[h_{cl}=\tfrac{M_i\,\overline{MW}}{\rho_LA_a},\qquad Q_L=1.84\,l_w\,(h_{cl}-h_w)^{1.5}\]
\[\Delta P_i=\rho_Lg\,(h_d+h_{cl}+h_\sigma)\]
\eqh{Flooding and weeping}
\[u_f=C_{sb}\,f_{hole}\Big(\tfrac{\sigma}{0.020}\Big)^{0.2}\sqrt{\tfrac{\rho_L-\rho_V}{\rho_V}}\]
\[W=\max\!\Big(0,\tfrac{u_{h,min}-u_h}{u_{h,min}}\Big)\]
\eqh{Reboiler and condenser}
\[\begin{aligned}V_B(H_B-h_B)={}&L_N(h_N-h_B)+Q_R\\[-2pt]&-Q_{loss,B}-M_B\tfrac{dh_B}{dt}\end{aligned}\]
\[Q_{avail}=\varepsilon\,(\dot mc_p)_{cw}(T_{dew}-T_{cw,in})\]
\[Q_{loss,i}=h_{wall}\,\pi DS\,(T_i-T_{amb})\]
\end{minipage}}\\[8pt]
\eqpanel{0.49\textwidth}{Inference: MHE}{%
\[\begin{aligned}\min_{x_0,\,\theta}\;& \|x_0-\bar x_0\|_{P}^2+\|\theta-\bar\theta\|_{S}^2+\sum_{k=0}^{N}\|y_k-h(x_k,\theta)\|_{V}^2\\
\text{s.t. }\;& x_{k+1}=\Phi_{\mathrm{MHE}}(x_k,u_k,\theta)\end{aligned}\]
\vspace{8.5pt}
}\hfill
\eqpanel{0.49\textwidth}{Decisions: MPC}{%
\[\begin{aligned}\min_{u_0,\dots,u_{N-1}}\;& \sum_{k=1}^{N}\|y_k-y^{sp}\|_{W}^2+\sum_{k=0}^{N-1}\|u_k-u_{k-1}\|_{R}^2\\
\text{s.t. }\;& x_{k+1}=\Phi_{\mathrm{MPC}}(x_k,u_k,\hat\theta),\quad x_0=\hat x\\
& y_k=h(x_k,\hat\theta),\quad u^{lo}\le u_k\le u^{hi}\end{aligned}\]
}

\caption{The equations behind the distillation twin: the dynamic tray-by-tray model (physics), the moving horizon estimation problem (MHE, inference), and the model predictive control problem (MPC, decisions). $x_k$, $u_k$, and $y_k$ are the states, inputs, and outputs at sample $k$; $h$ is the output model, $\theta$ the uncertain parameters, $N$ the horizon, $y^{sp}$ the set-points, and $P$, $S$, $V$, $W$, and $R$ weights; $\bar x_0$ and $\bar\theta$ are the previous estimates, and $\hat x$ and $\hat\theta$ the estimates supplied by the MHE. The models $\Phi_{\mathrm{MHE}}$ and $\Phi_{\mathrm{MPC}}$ need not be the same.}
\label{fig:equations}
\end{figure}

\begin{figure}[!tp]
\centering
\begin{tikzpicture}
\begin{groupplot}[group style={group size=2 by 2,horizontal sep=1.1cm,vertical sep=1.5cm},width=0.5\textwidth,height=4.6cm,
  xmin=-0.5,xmax=15.5,ymin=-0.03,ymax=0.8,xtick={0,3,6,9,12,15},ytick={0,0.2,0.4,0.6,0.8},
  tick label style={font=\scriptsize},label style={font=\scriptsize},title style={font=\scriptsize\bfseries,yshift=-3pt},
  legend style={font=\scriptsize,draw=none,fill=none,at={(0.98,0.95)},anchor=north east},legend cell align=left,
  axis line style={line},grid=major,grid style={soft}]
\nextgroupplot[title={Run 1 (total reflux), RMSE 0.024},ylabel={Ethanol mole fraction, liquid}]
\addplot[uwred,line width=1pt] coordinates {(0,0.7122) (1,0.6476) (2,0.5260) (3,0.2427) (4,0.0341) (5,0.0031) (6,0.0003) (7,0.0000) (8,0.0000) (9,0.0000) (10,0.0000) (11,0.0000) (12,0.0000) (13,0.0000) (14,0.0000) (15,0.0000)};
\addplot[only marks,mark=*,mark size=1.6pt,ink] coordinates {(0,0.6286) (1,0.6295) (2,0.5301) (3,0.2476) (4,0.0725) (5,0.0102) (6,0.0026) (7,0.0017) (8,0.0003) (9,0.0004) (10,0.0021) (11,0.0012) (12,0.0062) (13,0.0025) (14,0.0050) (15,0.0000)};
\legend{Calibrated model,Laboratory samples}
\nextgroupplot[title={Run 2 ($R=3.5$), RMSE 0.033}]
\addplot[uwred,line width=1pt] coordinates {(0,0.7040) (1,0.6471) (2,0.5621) (3,0.4057) (4,0.1405) (5,0.0338) (6,0.0177) (7,0.0156) (8,0.0153) (9,0.0153) (10,0.0152) (11,0.0152) (12,0.0170) (13,0.0028) (14,0.0004) (15,0.0001)};
\addplot[only marks,mark=*,mark size=1.6pt,ink] coordinates {(0,0.6306) (1,0.5906) (2,0.5137) (3,0.3808) (4,0.1399) (5,0.0535) (6,0.0359) (7,0.0319) (8,0.0296) (9,0.0302) (10,0.0295) (11,0.0310) (12,0.0735) (13,0.0091) (14,0.0038) (15,0.0142)};
\nextgroupplot[title={Run 3 ($R=1$), RMSE 0.039},ylabel={Ethanol mole fraction, liquid},xlabel={Stage (0: distillate, 15: reboiler)}]
\addplot[uwred,line width=1pt] coordinates {(0,0.6526) (1,0.5068) (2,0.3194) (3,0.1482) (4,0.0806) (5,0.0640) (6,0.0601) (7,0.0589) (8,0.0582) (9,0.0576) (10,0.0571) (11,0.0566) (12,0.0628) (13,0.0188) (14,0.0044) (15,0.0008)};
\addplot[only marks,mark=*,mark size=1.6pt,ink] coordinates {(0,0.6490) (1,0.4733) (2,0.3397) (3,0.2905) (4,0.1310) (5,0.0783) (6,0.0672) (7,0.0603) (8,0.0594) (9,0.0584) (10,0.0576) (11,0.0598) (12,0.0654) (13,0.0183) (14,0.0097) (15,0.0030)};
\nextgroupplot[title={Run 4 (total reflux), RMSE 0.022},xlabel={Stage (0: distillate, 15: reboiler)}]
\addplot[uwred,line width=1pt] coordinates {(0,0.6621) (1,0.6097) (2,0.5374) (3,0.4355) (4,0.2946) (5,0.1317) (6,0.0321) (7,0.0057) (8,0.0009) (9,0.0002) (10,0.0000) (11,0.0000) (12,0.0000) (13,0.0000) (14,0.0000) (15,0.0000)};
\addplot[only marks,mark=*,mark size=1.6pt,ink] coordinates {(0,0.6549) (1,0.6558) (2,0.6064) (3,0.4212) (4,0.2749) (5,0.1237) (6,0.0194) (7,0.0043) (8,0.0047) (9,0.0030) (10,0.0019) (11,0.0012) (12,0.0041) (13,0.0008) (14,0.0021) (15,0.0008)};
\end{groupplot}
\end{tikzpicture}

\caption{Calibration of the physical model of the distillation twin with data from the laboratory column: liquid composition on each stage in four runs, as measured in samples (points) and as computed by the calibrated model (lines). $R$ is the reflux ratio, and RMSE is the root-mean-square error of a run in mole fraction, $\mathrm{RMSE}=\big[\tfrac{1}{n}\sum_{i=1}^{n}(x_i^{\mathrm{model}}-x_i^{\mathrm{sample}})^2\big]^{1/2}$, with $x_i$ the mole fraction on stage $i$ and $n=16$ stages.}
\label{fig:calibration}
\end{figure}
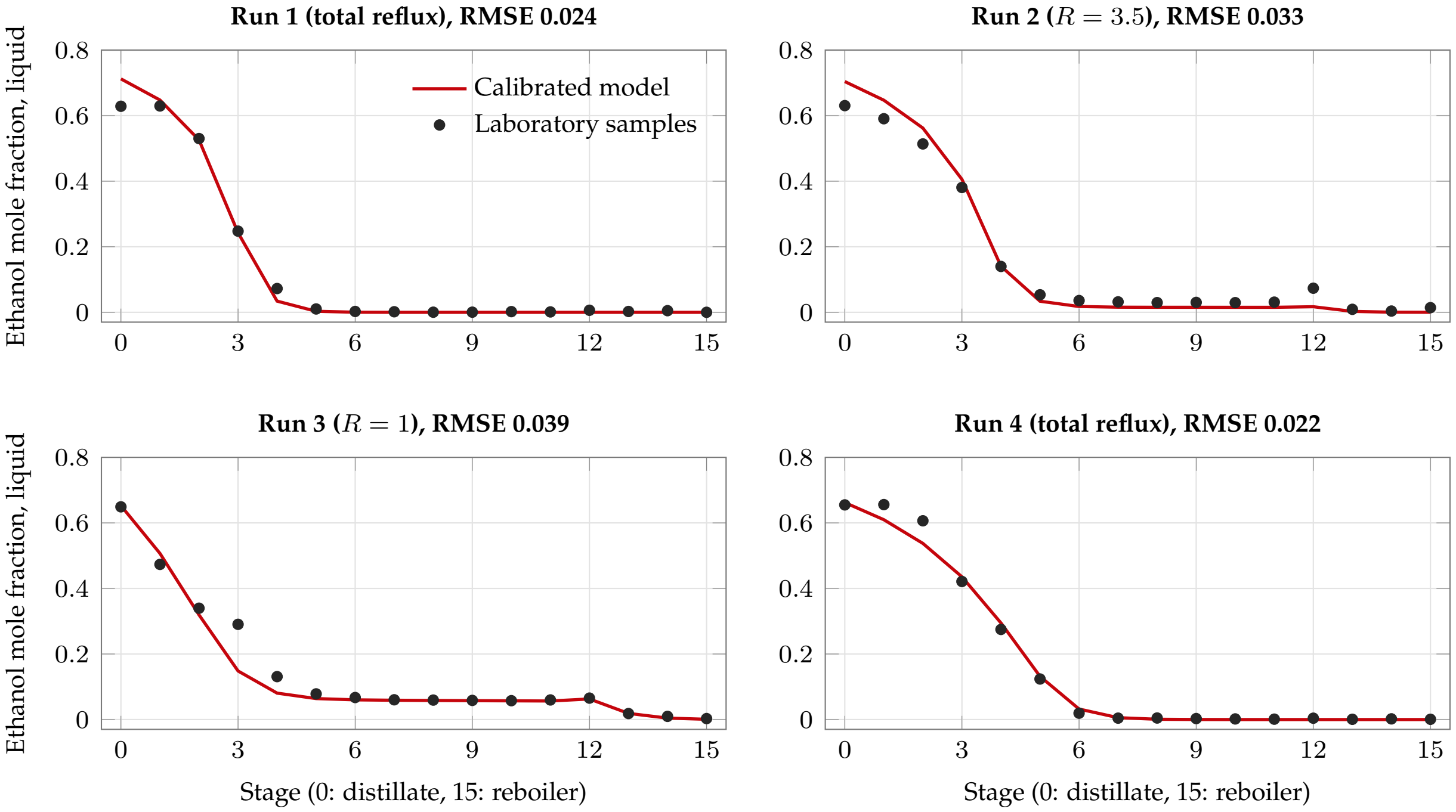

The physical model is calibrated with data from the real column (Figure \ref{fig:calibration}). In four runs of the laboratory column (two at total reflux and two at finite reflux ratios), liquid samples were taken from the distillate, the fourteen trays, and the reboiler, which gives 64 measured compositions. The Murphree efficiencies of the rectifying and stripping sections were fitted to these compositions by least squares, and {\em the calibrated model reproduces them with a root-mean-square error of 0.030 in mole fraction}. The comparison also shows where the model is weakest (the upper trays, where the composition changes most sharply), which the user of a twin should know.

Moving horizon estimation and model predictive control are specific to this twin and are not a requirement of the concept; a twin requires an inference tool and a decision tool, and each can be a different technique. Inference can be performed, for example, by a Kalman filter, by parameter regression, by a Bayesian method, or by a machine-learning model; decisions can be made by a feedback controller, by an optimizer for design or scheduling, by a planning policy that accounts for risk \cite{tezzele2026}, by an experimental design algorithm, or by a person. The elements are defined by the function that they perform and not by the technique that performs it. {\em Not every twin requires all elements at the same depth}; the purpose determines which are developed. A twin for teaching thermodynamics requires a transparent physical model, credible data, and a recognizable rendering; a twin for research on estimation and control also requires sensors, an estimator, and a controller. 

\subsection{Is a Real-Time, Bidirectional Connection Required?}

A common argument is that a simulator deserves the name digital twin only if data flow automatically in both directions between the physical system and its replica, so that the twin is, in effect, a real-time rendering of the system. This is the position of the classification and of the consensus study cited in Section \ref{sec:intro} \cite{kritzinger2018,nasem2024}. It is a useful distinction for describing how a twin is deployed. We suggest, however, that {\em a real-time, two-way connection is not essential to the concept} and is not required for a twin to be valuable. The value of a flight simulator, which has no connection to any aircraft in flight, derives from the fidelity of its physical model, the realism of what the pilot sees, and the freedom to rehearse situations that could not be staged in flight. The Apollo missions, which are frequently cited as the origin of the concept \cite{rosen2015,boschert2016,allen2021}, illustrate the same point. Engineers and crews used simulators, which were twins of the spacecraft and of the mission, to plan flights, to rehearse maneuvers and failures, and to develop procedures on the ground before the crew executed them; after the accident of Apollo 13, several simulators were used to evaluate the failure and to work out the return \cite{allen2021}. These simulators were operated by people on the ground, who brought them to the condition of the spacecraft with the data relayed from the mission; they were not an automated mirror of the spacecraft, and a twin was nevertheless used, with great success, to make decisions about a real system. {\em A twin can thus be used off-line, informed by historical and simulated data, for training, design, research, and teaching, or on-line, connected to live data, for operations}. Whether data arrive automatically or are supplied by a person is a property of how a twin is deployed and not of what a twin is. The twins described in this paper are off-line twins, and this is stated to their users.

\subsection{Systems Thinking and Multi-Scale Thinking}

A {\em twin is an integrative framework} for the different aspects of a system, and it therefore fosters {\em systems thinking}, which is fundamentally about connecting concepts and phenomena. To develop a twin of a column, for instance, one must bring together thermodynamics, transport, and hydraulics in the physical model; measurement and statistics in the data; estimation in the inference; control and optimization in the decisions; and economics, safety, and environmental impact in the questions that are posed to the twin. These subjects are usually taught in separate engineering courses and are often practiced by separate specialists. In a twin they operate together on a single cohesive object, and the user observes the consequences of each for the others: how a thermodynamic limit constrains what a controller can achieve, or how a slow analyzer limits what can be known. The need for such integration was identified in our earlier analysis of the curriculum as a graph of linked courses and concepts \cite{lopez2025curricula}; twins make those links visible. A twin also fosters {\em multi-scale thinking}, because the user can move between spatial and temporal scales. A real system connects phenomena from molecules and interfaces, to a pellet or a bubble, to a unit, to a plant, and to the supply chain and the environment. A 3D twin aims to capture these scales and to help the user navigate them. 

\section{Digital Twin Uses}\label{sec:uses}

The perspective of Section \ref{sec:vision} suggests {\em uses of digital twins that extend well beyond manufacturing}. Here, we describe what a twin allows its user to do and then its uses in research, education, and outreach. The twins that illustrate these uses are presented in detail in Section \ref{sec:cases}.

\subsection{What a Twin Allows Its User to Do}

The following are some common uses of digital twins in research and education: 
\begin{itemize}
\item \emph{Infer the physics behind a system.} A twin allows its user to infer, from what is observed, the physics that governs a system: which balance explains a level, which equilibrium a composition, which rate a delay. The user forms a hypothesis from the behavior displayed and, because the model is exposed, can verify it against the equations.
\item \emph{Decide what and where to measure and control.} A twin displays the complete state of a system, so the user can ask which variables should be measured and where a sensor would be most informative, and which variables should be controlled, with which actuators, and where in the system these should act. The user can also explore control scenarios and control architectures: change a set-point, introduce a disturbance, or compare architectures (for example, single loops, cascade control, or a multivariable predictive controller) and their tunings, and observe how the system responds. These questions are difficult to pose on a flowsheet and natural in a twin.
\item \emph{Understand how design determines 3D layout and overall behavior.} A design decision has a visible consequence, whether the object of design is a process or a product: changing a size, a number of stages, a configuration, or a formulation changes the 3D layout of the system (its appearance, its footprint, and the arrangement of its equipment) and the behavior of the system as a whole.
\item \emph{Determine how information flow and computation influence the system.} Because a twin represents the data flows as well as the physical flows, the user can examine how the sensors, the network, and the computing tasks affect the behavior of the system: a sensor that fails or drifts, a measurement that arrives late or is lost, a computation that takes longer than the sampling time, or a cyberattack that corrupts a measurement or a command. A twin makes the dependence of a physical system on data and actions visible and allows the user to assess its resilience.
\item \emph{Explore scenarios and risks.} The user can pose what-if questions, introduce disturbances and failures, and examine their consequences without risk. This includes scenarios that can never be run in the real system, such as safety scenarios: a loss of cooling, a failed instrument, or the approach to an operating limit. Exploration is particularly valuable in accelerated mode, in which the twin runs faster than real time, so that a transient that takes hours on the equipment can be observed in seconds and many scenarios can be compared in one session.
\end{itemize}

\subsection{Research}

In a research project, the model typically resides in the software scripts of a researcher (e.g., Python, Matlab, or Julia). A twin places the same model behind a scene, with its equations, parameters, and sources directly accessible, so that experimentalists and modelers can explore it together. It makes model--data disagreement visible to the team, and when inference and decisions are added {\em it becomes a test bed for estimation, control, and experimental design} before these are applied to real equipment, as in self-driving laboratories \cite{abolhasani2023rise,tom2024self}.

A twin can also inform experiments. Because inference reports the uncertainty of every estimated state and parameter, the twin indicates what is known with confidence and what is not, and therefore which data are missing: a parameter that the available data do not determine, a region of operating conditions not yet explored, or a location in the equipment where nothing is measured. The experimentalist can use this to decide which experiment to perform next, where to place a sensor, and when additional data would no longer reduce the uncertainty, and can test an experiment on the twin before committing time and material. The twin thus closes a loop between model and laboratory: {\em the data improve the model, and the model indicates which data to collect}. This is closed-loop experimental design, as in Bayesian optimization \cite{gonzalez2023parallel}. 

A twin also connects research to teaching and to the public. Several of the twins that we discuss later are based on our research studies, and they were developed by providing the publication, and where available the associated model, to an LLM (Section \ref{sec:cases}). A research paper reaches the specialists in its field and is written in their notation. A twin derived from the same paper can be operated by an undergraduate, with the mathematics still accessible but with the system and the question presented first. {\em The publications of a research group are thus a source of teaching material} that has seldom been used because the cost of converting a paper into an interactive experience was too high.

A twin is also a means of communicating research to broad audiences. A research result is usually an equation, a table, or a plot that only a specialist can interpret, whereas {\em a twin presents the system that the research concerns and allows a person to see what the result means}. Two of our twins were developed with this purpose (Section \ref{sec:case-research}). The campus energy twin communicates a study of how a university campus can be heated, cooled, and powered: in place of a table of energy demands and costs, the user sees the campus, with every building colored by its energy use (Figure \ref{fig:replica}), enters the heating plant (Figure \ref{fig:inside}), and observes how a choice of technology changes the cost and the emissions of a place that the user knows. The pastillation twin communicates a study of a process that few people have seen, the solidification of drops of a melt on a cooled steel belt \cite{gonzalez2025pastillation}: the user watches the drops form, cool, and solidify along the belt, and sees why a camera above the belt can serve as a sensor and how a controller uses it. In both cases the research is unchanged; what the twin adds is a setting that a student, a funding agency, an industrial partner, or a member of the public recognizes, and from which the question that the research answers becomes evident. Figures \ref{fig:campustwin} and \ref{fig:pasttwin} show these twins, with their core elements and the main equations that operate behind the scene. Each also displays a capability that only a twin provides. In the campus twin, the user can make visible the networks of steam and chilled water that run under the streets and that no visitor to the campus sees. In the pastillation twin, the user can zoom into the belt and switch to a thermal view in which the temperature computed by the model is displayed on every pastille; this is the field that a thermal camera above the belt records, from which a computer-vision sensor infers the product state.

\newcommand{\rtp}[2]{\begin{minipage}[b]{0.49\textwidth}\centering\fbox{\includegraphics[width=0.985\textwidth]{figures/#1.jpg}}\\[2pt]{\small\bfseries #2}\end{minipage}}
\newcommand{\rth}[1]{\par{\bfseries\color{uwred}#1}\par}
\newcommand{\rte}[1]{\par\vspace{2.5pt}{\centering$\displaystyle #1$\par}\vspace{2.5pt}}
\newcommand{\rtbox}[3]{\begin{minipage}[t]{0.49\textwidth}\setlength{\fboxsep}{0pt}%
\colorbox{soft}{\makebox[\linewidth][l]{\rule[-4pt]{0pt}{14pt}\hspace{6pt}\textcolor{black}{\small\bfseries #1}}}\\[-1pt]
\setlength{\fboxsep}{5pt}\setlength{\fboxrule}{0.4pt}\fcolorbox{ink}{white}{\begin{minipage}[t][#2][t]{\dimexpr\linewidth-10pt-0.8pt\relax}\scriptsize\raggedright #3\end{minipage}}\end{minipage}}

\begin{figure}[!tp]
\centering
\setlength{\fboxsep}{0pt}\setlength{\fboxrule}{0.4pt}
\rtp{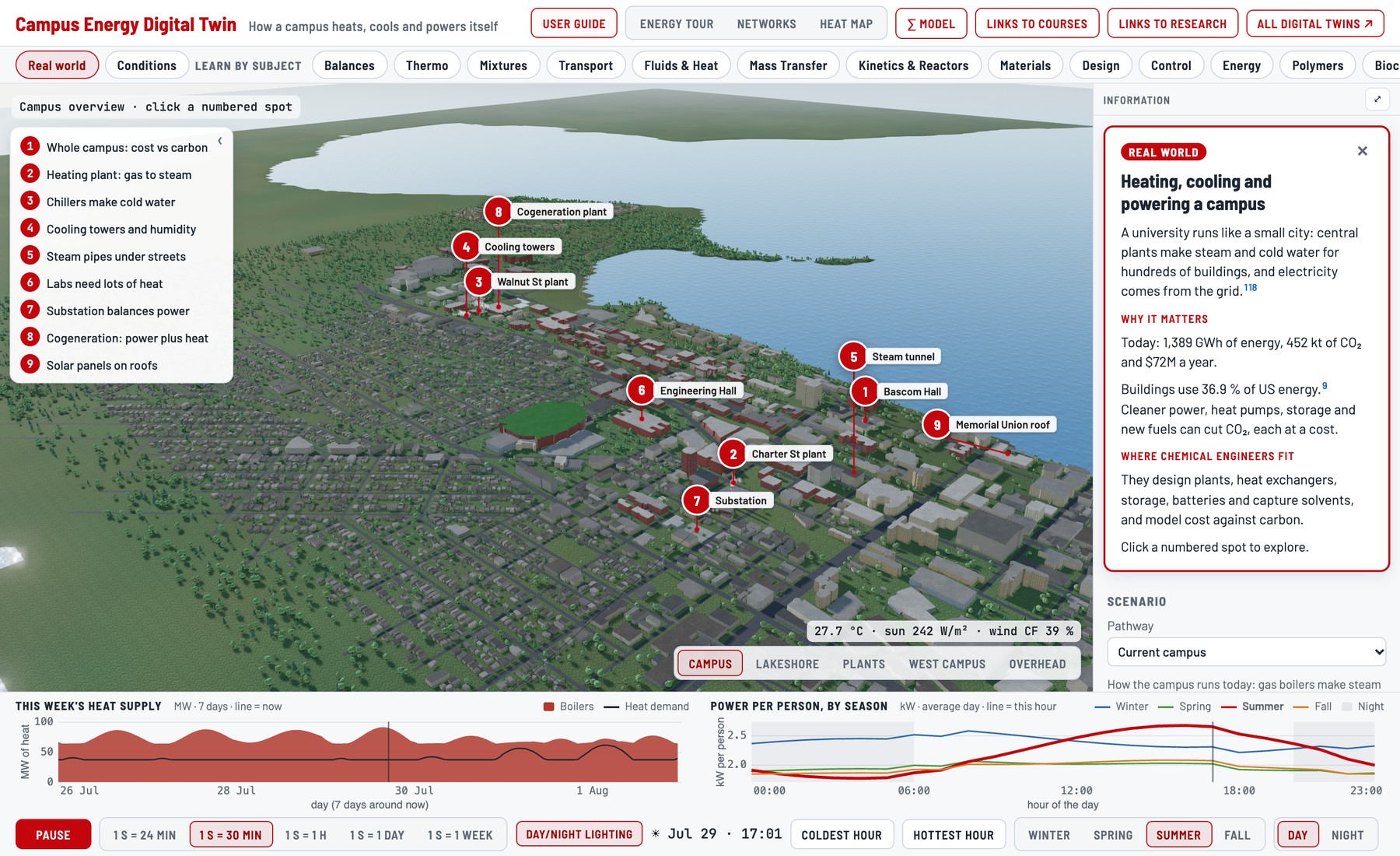}{The twin}\hfill\rtp{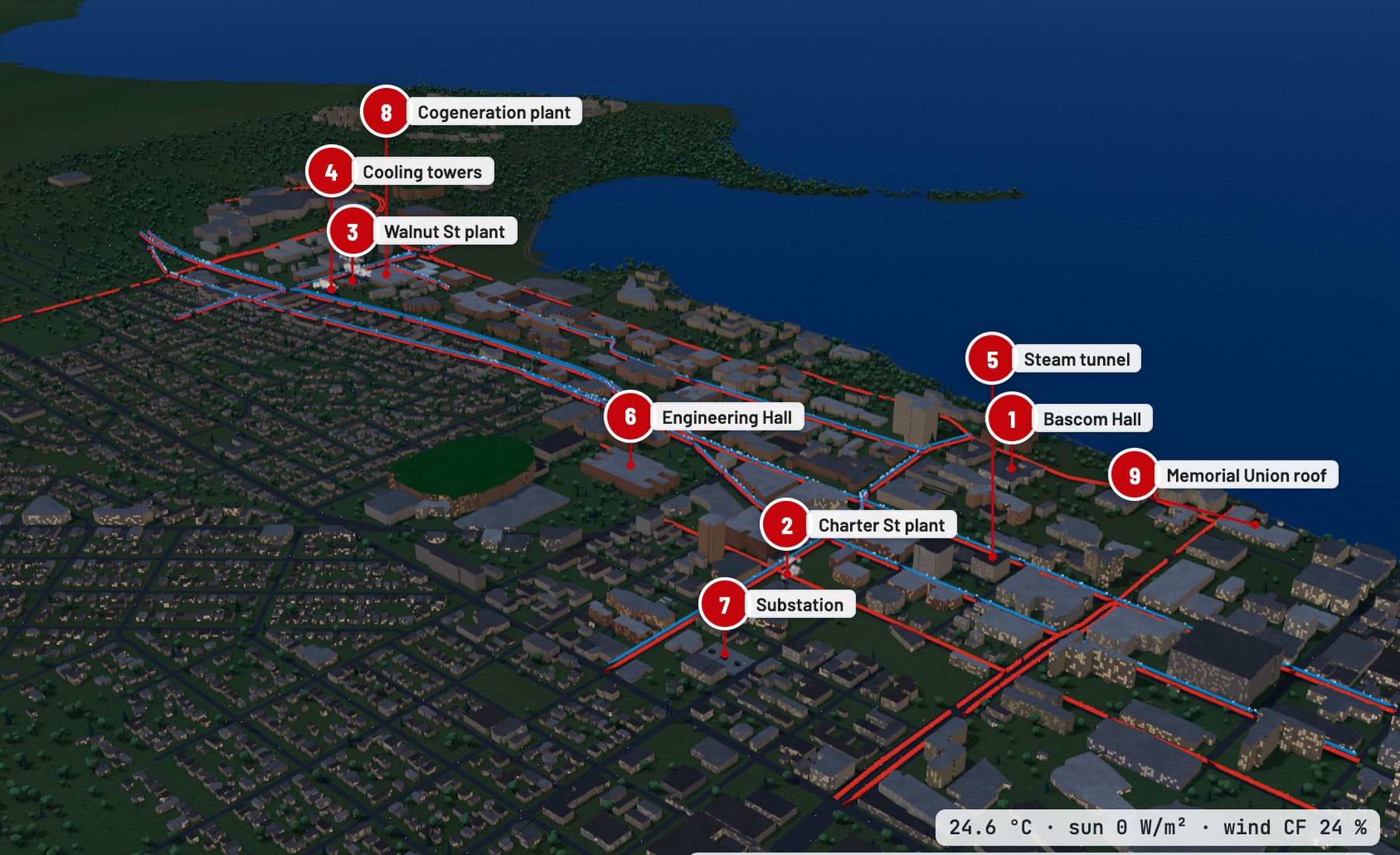}{Feature: networks under the streets}\\[6pt]
\rtbox{Core elements}{4.7cm}{%
\textbf{Data:} campus map and public map data for the geometry; public reports of energy use and emission factors; a teaching case study for demands and prices.\par\vspace{2pt}
\textbf{Physics:} hourly energy balances on heat, chilled water, and electricity over one year.\par\vspace{2pt}
\textbf{Inference:} three plant parameters fitted to reported annual totals; what-if scenarios of technology pathways.\par\vspace{2pt}
\textbf{Decisions:} design and planning; the user selects the equipment and the pathway.\par\vspace{2pt}
\textbf{Visualization:} the campus, its plants and networks, and the energy use of every building.}\hfill
\rtbox{Main model equations}{4.7cm}{%
\rth{Heating demand of the buildings in hour $t$}
\rte{H(t)=(1-\phi)\,k_H\big[H_b+U\!A_h\max(0,T_b-T(t))\,f_o(t)\big]+Q_{loss}}
\rth{Heat supply balance}
\rte{H=Q_{HR}+Q_{GS}+Q_{TES}+Q_{AS}+Q_{CHP}+Q_{B}-\tfrac{Q_{st}}{\mathrm{COP}_{abs}}}
\rth{Cooling demand}
\rte{C(t)=(1-\phi)\big[C_b+U\!A_c\big(\max(0,T(t)-T_c)+G(t)/G_0\big)\big]}
\rth{Heat pump performance (fraction of Carnot)}
\rte{\mathrm{COP}_h=\eta_C\,T_s/(T_s-T_{src})}
\rth{Fuel and emissions}
\rte{F=\tfrac{Q_{B}}{\eta_b}+\tfrac{Q_{CHP}}{\eta_{th}},\quad m_{CO_2}=\textstyle\sum_t\big[\varepsilon_g P_{grid}(t)+\varepsilon_f F(t)\big]+\dots}}
\caption{The campus energy twin. Top: the twin (left) and the steam (red) and chilled-water (blue) networks under the streets, displayed at night (right). Bottom: the core elements and the main equations. $H$ and $C$ are the heating and cooling demands, $T$ the outdoor temperature, $\phi$ the reduction of the load by retrofits, the $Q$ terms the heat delivered by each technology, $\mathrm{COP}_h$ the coefficient of performance of a heat pump, $F$ the fuel, and $\varepsilon$ emission factors; the complete nomenclature is given in the twin.}
\label{fig:campustwin}
\end{figure}

\begin{figure}[!tp]
\centering
\setlength{\fboxsep}{0pt}\setlength{\fboxrule}{0.4pt}
\rtp{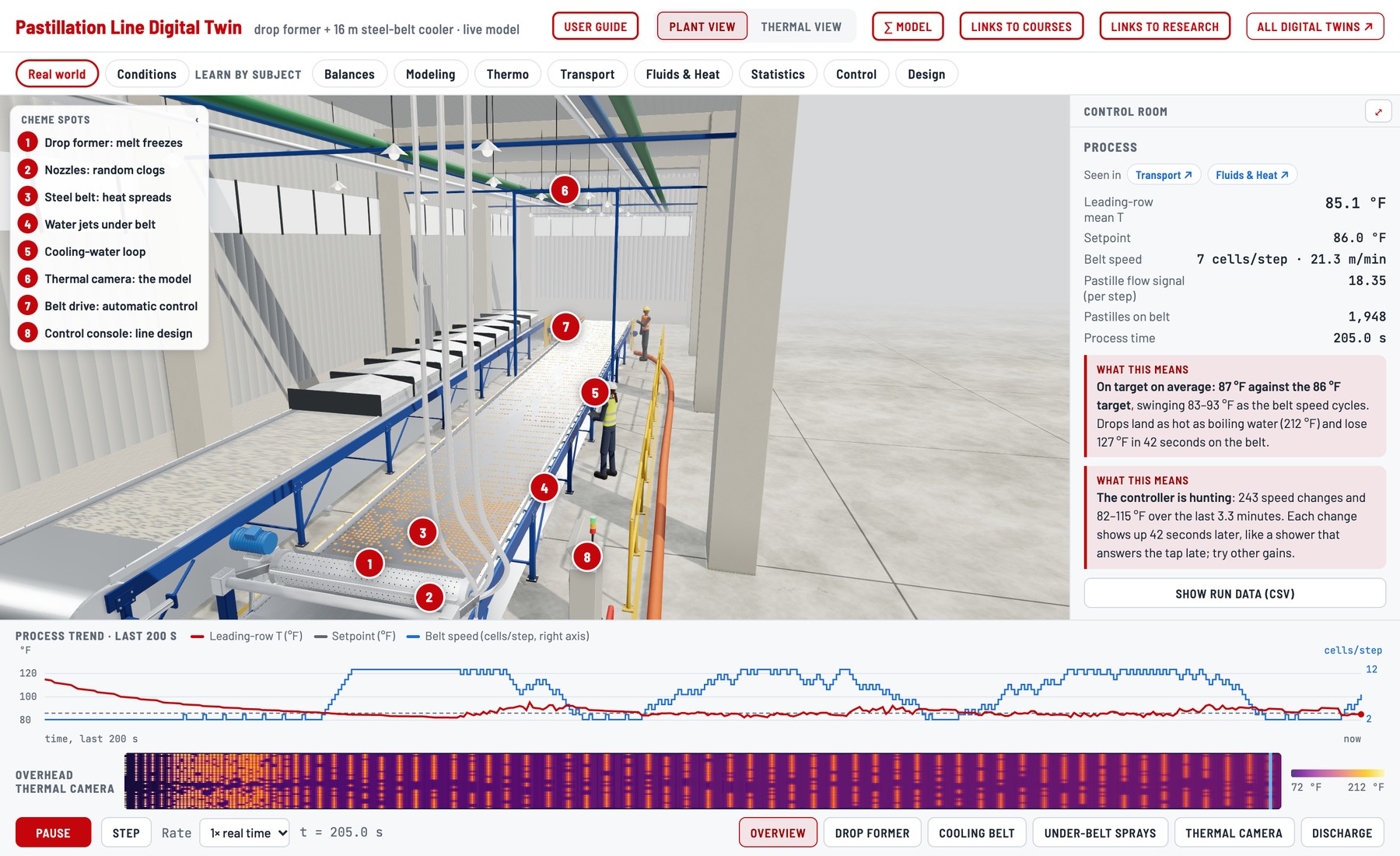}{The twin}\hfill\rtp{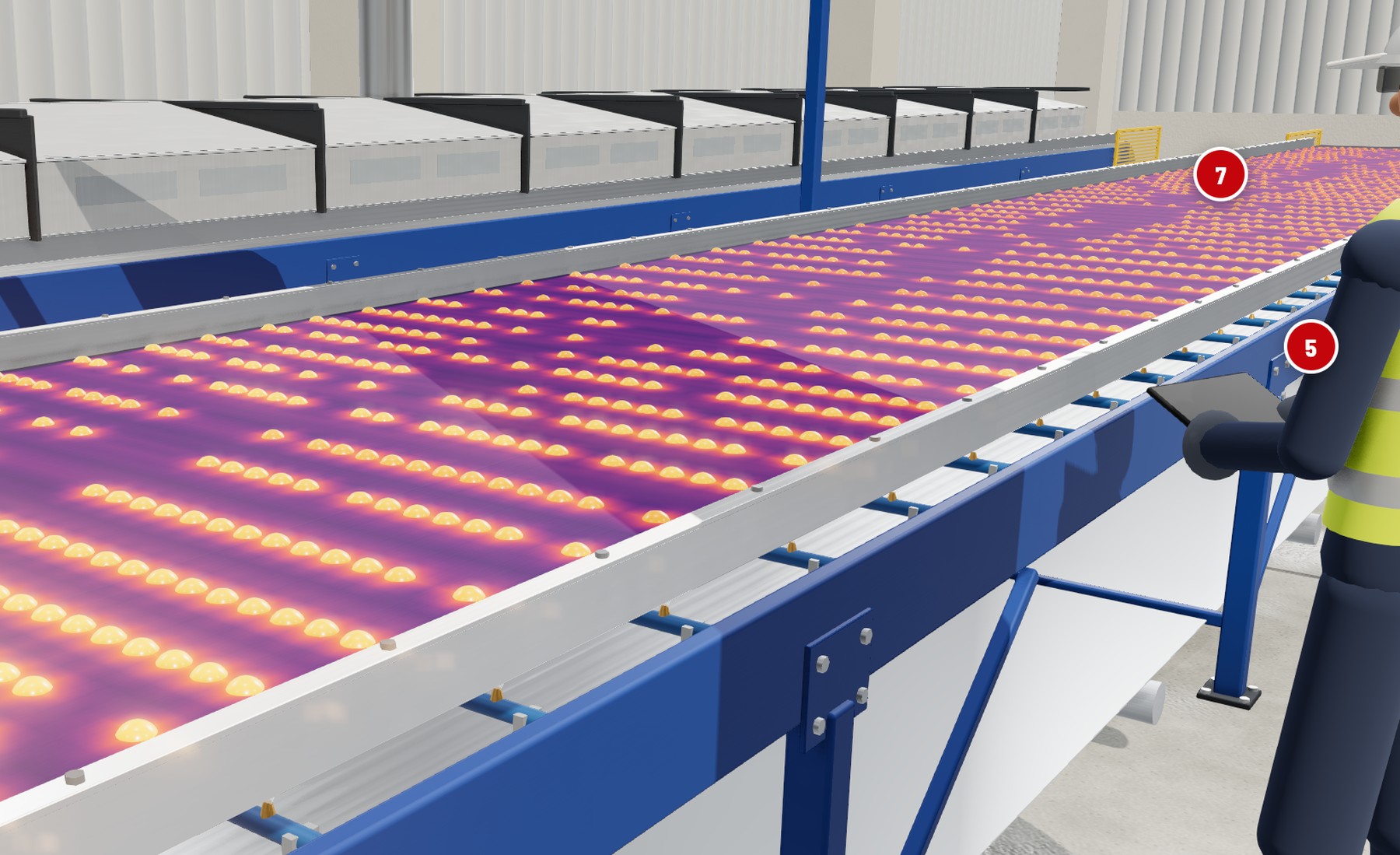}{Feature: a zoom into the belt, thermal view}\\[6pt]
\rtbox{Core elements}{5.2cm}{%
\textbf{Data:} the grid, the properties, and the controller settings of a published simulator; clogging probabilities of the nozzles derived from plant data in the source publication.\par\vspace{2pt}
\textbf{Physics:} transient heat conduction in 2D on a moving belt, cooled by water jets.\par\vspace{2pt}
\textbf{Inference:} the temperature of the product is obtained from the image of the belt; there is no estimator.\par\vspace{2pt}
\textbf{Decisions:} control; a PID controller adjusts the speed of the belt.\par\vspace{2pt}
\textbf{Visualization:} the line in a production hall, with the temperature field on the belt.}\hfill
\rtbox{Main model equations}{5.2cm}{%
\rth{Temperature of the product on the belt}
\rte{\tfrac{\partial T}{\partial t}+v\tfrac{\partial T}{\partial y}=\alpha\Big(\tfrac{\partial^2T}{\partial x^2}+\tfrac{\partial^2T}{\partial y^2}\Big)-\kappa\,\chi(y)\,(T-T_w)}
\rth{Drops deposited where nozzle $j$ is open}
\rte{T(x_j,0,t)=T_m}
\rth{Numerical solution (implicit Euler)}
\rte{(1+4F)\,T^{n+1}_{i,j}-F\textstyle\sum_{nb}T^{n+1}_{nb}=T^{n}_{i,j}-\Delta t\,\kappa\,\chi_j\,(T^{n}_{i,j}-T_w)}
\rth{Measurement: mean temperature of the leading row}
\rte{\bar T_k=\tfrac{1}{N_x}\textstyle\sum_{i}T_{i,k}}
\rth{PID controller, with $e_k=T^{sp}-\bar T_k$}
\rte{v_{k+1}=v_k+K_c\Big[(e_k-e_{k-1})+\tfrac{e_k}{\tau_I}+\tau_D\,(e_k-2e_{k-1}+e_{k-2})\Big]}}
\caption{The pastillation twin. Top left: the twin, with the scene of the line, numbered points of interest, the readings of the process, the trend of the controlled temperature and of the belt speed, and the image of the overhead thermal camera. Top right: a zoom into the belt in the thermal view, in which the temperature computed by the model is displayed on every pastille as it cools along the belt. Bottom: the core elements of the twin and its main equations. $T$ is the temperature of the product at position $(x,y)$ on the belt, $y$ the direction of travel, $v$ the speed of the belt, $\alpha$ the thermal diffusivity, $\kappa$ the rate of cooling by the water jets, which act where $\chi(y)=1$, $T_w$ the temperature of the water, $T_m$ the temperature of the melt, $x_j$ the position of nozzle $j$, $F=\alpha\Delta t/\Delta x^2$, and the sum is over the four neighbors of cell $(i,j)$; $T^{sp}$ the set-point, and $K_c$, $\tau_I$, and $\tau_D$ the settings of the controller.}
\label{fig:pasttwin}
\end{figure}

\subsection{Education}

A chemical engineering curriculum teaches its subjects in separate courses, and students often encounter a complete process only in the final design course. {\em A twin is a process that can be brought into every course}, and it lends itself to the active forms of learning whose benefits are well documented \cite{prince2004,freeman2014,prince2006}. The same distillation column illustrates vapor--liquid equilibrium, tray hydraulics, heat transfer, and feedback control. Instructors of different courses can refer to the same case study, so that students encounter one system several times and each course adds to what they know. Section \ref{sec:case-collection} quantifies these links for our collection.

\begin{figure}[!tp]
\centering
\newcommand{\icp}[2]{\begin{minipage}[t]{0.495\textwidth}\centering\fbox{\includegraphics[width=0.985\textwidth]{figures/#1.jpg}}\\[2pt]{\small\bfseries #2}\end{minipage}}
\setlength{\fboxsep}{0pt}\setlength{\fboxrule}{0.4pt}
\icp{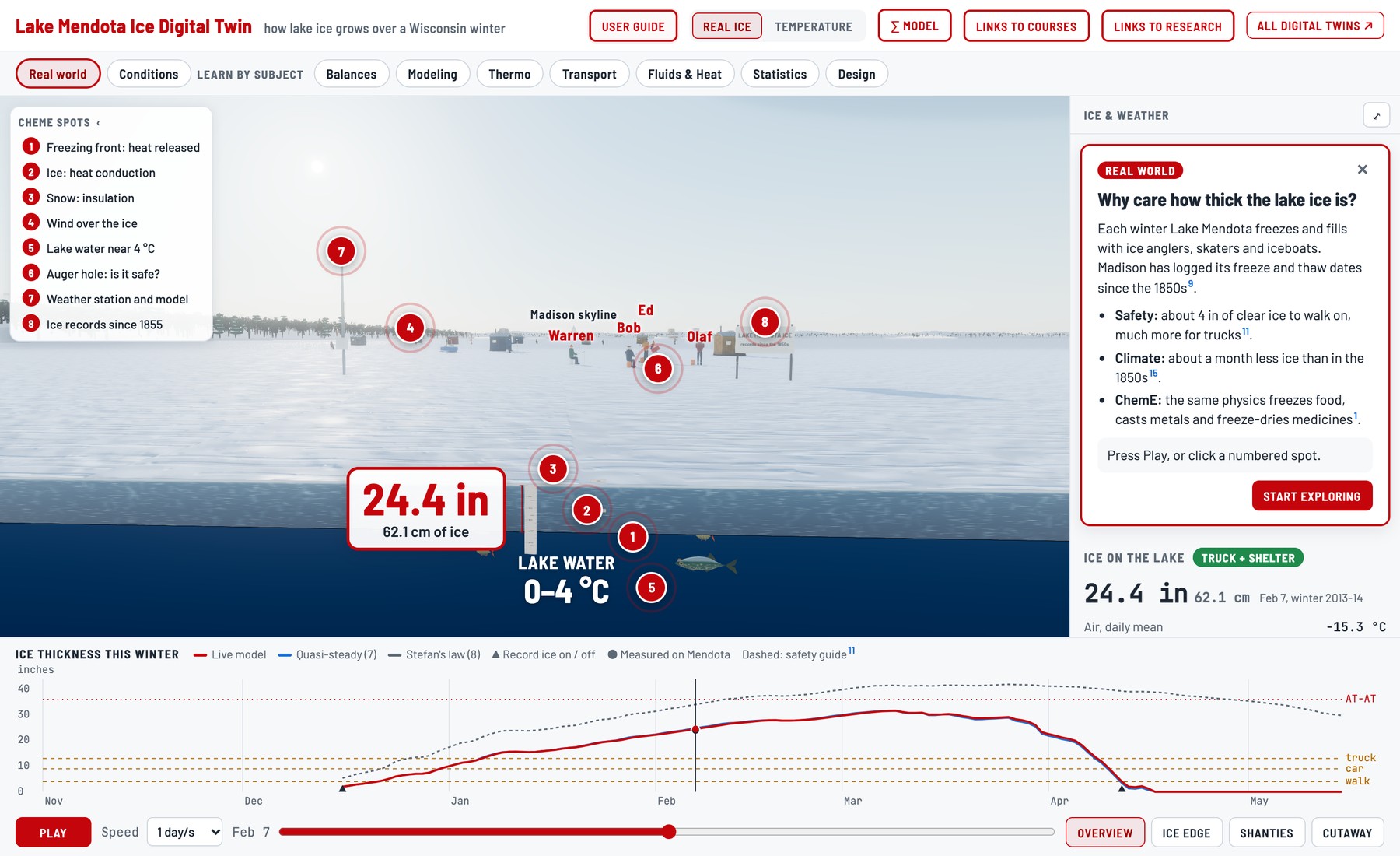}{Scene, data, and season chart}\hfill\icp{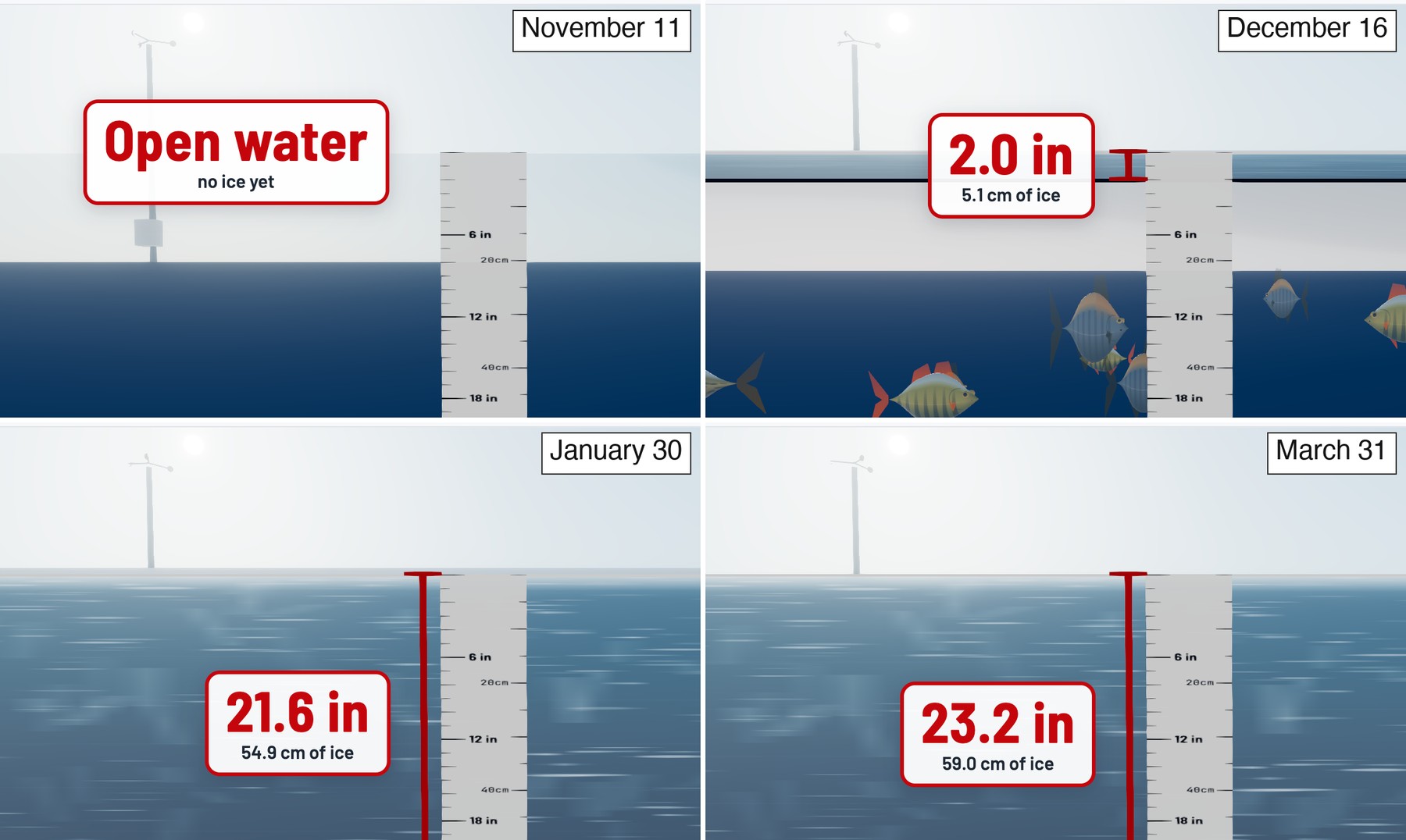}{Feature: a winter of months, played in minutes}\\[6pt]
\begin{minipage}[t]{0.495\textwidth}\centering
\setlength{\fboxsep}{4pt}\setlength{\fboxrule}{0.4pt}%
\newcommand{\eql}[1]{\par\vspace{2.5pt}{\centering$\displaystyle #1$\par}\vspace{2.5pt}}%
\newcommand{\ich}[1]{\par{\bfseries\color{uwred}#1}\par}%
\fcolorbox{ink}{white}{\begin{minipage}[b][\dimexpr0.588\linewidth-8pt\relax][c]{\dimexpr0.985\linewidth-8pt\relax}\scriptsize
\setlength{\abovedisplayskip}{0pt}\setlength{\belowdisplayskip}{1pt}\setlength{\abovedisplayshortskip}{0pt}\setlength{\belowdisplayshortskip}{1pt}
\ich{Heat conduction in the ice}
\eql{\rho c_p\tfrac{\partial T}{\partial t}=k\tfrac{\partial^2T}{\partial z^2},\qquad 0<z<h(t)}
\ich{Freezing front (energy balance with latent heat)}
\eql{T(h,t)=T_f,\qquad \rho L\tfrac{dh}{dt}=k\tfrac{\partial T}{\partial z}\Big|_{z=h}-q_w}
\ich{Surface: air film and snow in series}
\eql{k\tfrac{\partial T}{\partial z}\Big|_{z=0}=\tfrac{T(0,t)-T_{air}}{R},\qquad R=\tfrac{1}{h_{air}}+\tfrac{s}{k_{snow}}}
\ich{Simplified models, with $S=\int_0^t(T_f-T_{air})\,dt'$}
\eql{h=\sqrt{\tfrac{2kS}{\rho L}}\ \ \text{(Stefan's law)},\qquad \tfrac{h^2}{2k}+Rh=\tfrac{S}{\rho L}\ \ \text{(quasi-steady)}}
\end{minipage}}\\[2pt]{\small\bfseries Main model equations}\end{minipage}\hfill
\begin{minipage}[t]{0.495\textwidth}\centering\setlength{\fboxsep}{0pt}\setlength{\fboxrule}{0.4pt}%
\fbox{\resizebox{0.985\linewidth}{!}{
\begin{tikzpicture}[x=1cm,y=1cm,crs/.style={draw=ink,line width=0.6pt,rounded corners=4pt,fill=white,inner sep=3pt,align=center,font=\footnotesize,text width=2.8cm,minimum height=0.95cm}]
\useasboundingbox (-6.3,-3.62) rectangle (6.3,3.62);
\draw[line width=0.9pt,draw=uwred!70] (0,0) -- (-1.90,2.95);
\draw[line width=0.9pt,draw=uwred!70] (0,0) -- (1.90,2.95);
\draw[line width=0.9pt,draw=uwred!70] (0,0) -- (4.60,1.50);
\draw[line width=0.9pt,draw=uwred!70] (0,0) -- (4.70,0.00);
\draw[line width=0.9pt,draw=uwred!70] (0,0) -- (4.60,-1.50);
\draw[line width=0.9pt,draw=uwred!70] (0,0) -- (1.90,-2.95);
\draw[line width=0.9pt,draw=uwred!70] (0,0) -- (-1.90,-2.95);
\draw[line width=0.9pt,draw=uwred!70] (0,0) -- (-4.60,-1.50);
\draw[line width=0.9pt,draw=uwred!70] (0,0) -- (-4.70,0.00);
\draw[line width=0.9pt,draw=uwred!70] (0,0) -- (-4.60,1.50);
\node[crs] (c0) at (-1.90,2.95) {\textbf{Process synthesis}\\[-2pt]{\scriptsize\color{line}energy balances}};
\node[crs] (c1) at (1.90,2.95) {\textbf{Process modeling}\\[-2pt]{\scriptsize\color{line}numerical methods}};
\node[crs] (c2) at (4.60,1.50) {\textbf{Thermodynamics}\\[-2pt]{\scriptsize\color{line}phase equilibrium}};
\node[crs] (c3) at (4.70,0.00) {\textbf{Transport phenomena}\\[-2pt]{\scriptsize\color{line}heat conduction}};
\node[crs] (c4) at (4.60,-1.50) {\textbf{Transport laboratory}\\[-2pt]{\scriptsize\color{line}data analysis}};
\node[crs] (c5) at (1.90,-2.95) {\textbf{Fluid flow and heat transfer}\\[-2pt]{\scriptsize\color{line}convection}};
\node[crs] (c6) at (-1.90,-2.95) {\textbf{Statistics}\\[-2pt]{\scriptsize\color{line}regression}};
\node[crs] (c7) at (-4.60,-1.50) {\textbf{Process design}\\[-2pt]{\scriptsize\color{line}safety and risk}};
\node[crs] (c8) at (-4.70,0.00) {\textbf{Process control}\\[-2pt]{\scriptsize\color{line}dynamic modeling}};
\node[crs] (c9) at (-4.60,1.50) {\textbf{Energy and sustainability}\\[-2pt]{\scriptsize\color{line}energy needs}};
\node[draw=uwred,line width=1pt,rounded corners=6pt,fill=uwred,text=white,inner sep=6pt,align=center,font=\normalsize\bfseries] at (0,0) {Lake Mendota\\ice twin};
\end{tikzpicture}
}}\\[2pt]{\small\bfseries Links to courses}\end{minipage}
\caption{The Lake Mendota ice twin. Top: the scene with the chart of ice thickness, in which three models are compared with measurements (left), and the cutaway of the ice on four days of the winter of 2013--14, played at one day per second (right). Bottom: the main equations (left), where $T(z,t)$ is the temperature of the ice at depth $z$, $h$ its thickness, $q_w$ the heat flux from the water, $R$ the thermal resistance at the surface, and $S$ the accumulated freezing degree-time, and ten courses linked to the twin, each with one linking topic (right).}
\label{fig:ice}
\end{figure}
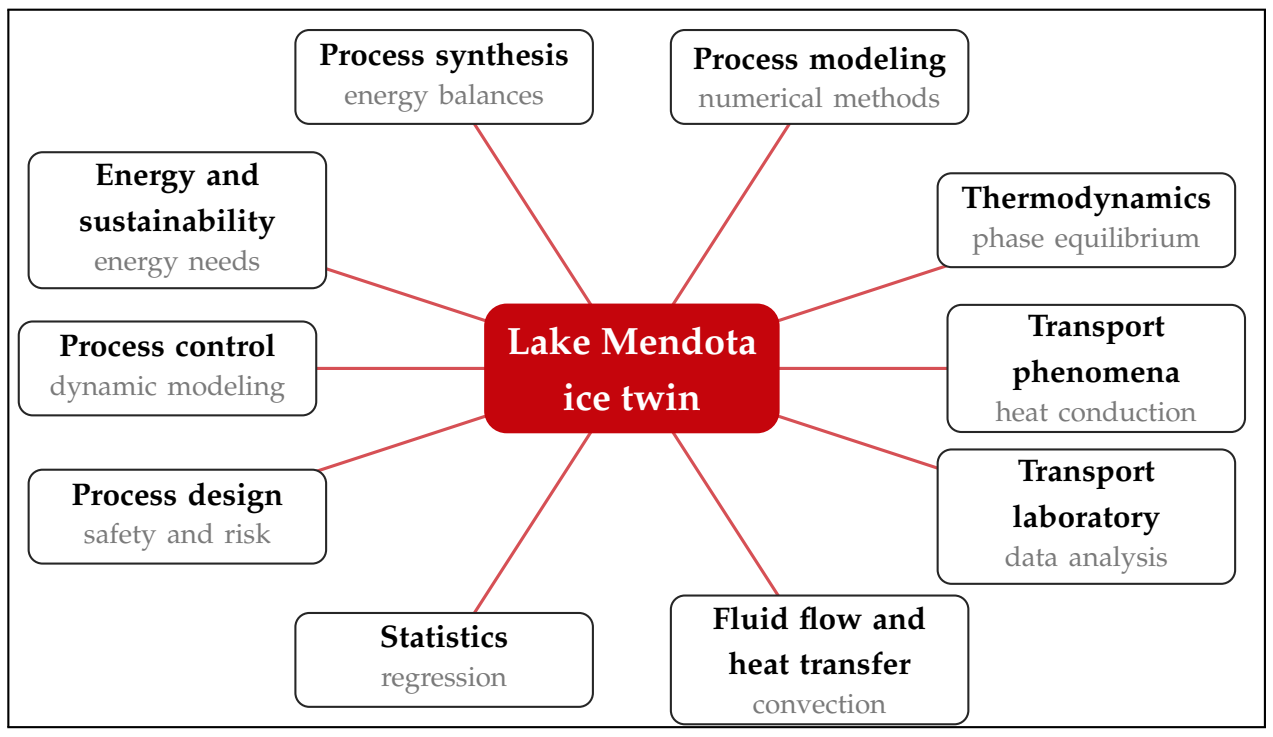

The twin of the ice cover of Lake Mendota, which borders the UW-Madison campus, illustrates how a twin connects chemical engineering concepts (Figure \ref{fig:ice}). The formation of lake ice is a classical problem of transport phenomena \cite{bird2002}: heat is conducted through the ice to the cold air, and the latent heat released at the freezing front determines how fast the front advances. In a course the student meets this problem as an equation and its analytical solution. In the twin the student meets a lake, and the phenomena appear one at a time as the scene is explored. Water is densest near $4\,^\circ$C, which is why the lake freezes from the top. Heat is conducted upward through the ice, so that thick ice insulates and growth slows. Snow adds a resistance, and wind lowers the resistance of the air above it. On a clear night, thermal radiation can form ice with the air above freezing. Each phenomenon belongs to a different course (thermodynamics, heat transfer, transport phenomena, numerical methods, statistics), and {\em the twin places them in one system in which their relative importance can be seen}. This example also displays the elements of a twin. The \emph{data} are public: the daily weather of Madison winters, the record of the freezing and thawing dates of the lake, which begins in the 1850s, and measurements of ice thickness. The \emph{physics} is the conduction of heat in the ice with a moving freezing front, solved numerically and displayed together with two simplified models, so that the student can observe when a simplification holds. \emph{Inference} appears in two forms: the fraction of the snowfall that remains on the ice, which cannot be measured directly, is estimated from measured thicknesses, and what-if scenarios of warmer winters show how the ice season would change. The \emph{decisions} are those of a person on the lake: whether the ice is thick enough to walk on, to fish from, or to drive on, according to published safety thresholds. The \emph{visualization} joins them: a 3D scene of the lake, a cutaway of the ice that displays the temperature profile, and a chart of the season in which the models and the measurements are compared.

A twin also prepares students for laboratory work. Students can experiment with the twin before they operate the equipment: they plan their experiments, decide which data to collect, learn the time constants, and consider disturbances and risks. With the distillation twin, they can explore the design of the system and of its control architecture, which the equipment does not allow: they can change the reflux ratio, the reboiler duty, and the feed conditions and observe how the composition profile and the approach to flooding respond; they can close a control loop, select the variable that it controls, and tune it; and they can ask how a different design, such as another feed location or number of trays, or control architecture would change the separation. They arrive at the laboratory with a hypothesis and a plan, and {\em the run on the real column becomes a test of what they predicted}. Afterwards they compare their run with the twin and explain the differences.

Visual representation is especially valuable for abstract and mathematically demanding subjects, such as transport phenomena, and for students in the early years of a program who cannot yet read a phenomenon from its governing equation. A twin does not replace the mathematics; {\em it provides the physical picture first, which the mathematics then explains}. Students can also develop and verify twins with an LLM (Section \ref{sec:llm}). 

\subsection{Outreach}

Chemical engineering is not visible to most K--12 students or to the public. Twins of familiar things (a football game, a running shoe, an ice cream plant, a lava lamp) show where the discipline appears in everyday life and help students to discover non-traditional applications: {\em chemical engineering is present in a great many systems, but it has to be identified}, and much of it cannot be seen. This in turn shows how a chemical engineering education applies across sectors such as food, energy, agriculture, water, health, pharmaceuticals, and consumer products.

\begin{figure}[!tp]
\centering
\newcommand{\lmp}[2]{\begin{minipage}[b]{0.49\textwidth}\centering\includegraphics[width=\textwidth]{figures/#1.jpg}\\[2pt]{\small\bfseries #2}\end{minipage}}
\newcommand{\eql}[1]{\par\vspace{2.5pt}{\centering$\displaystyle #1$\par}\vspace{2.5pt}}%
\newcommand{\lmh}[1]{\par{\bfseries\color{uwred}#1}\par}
\edef\lampH{\the\dimexpr0.44\textwidth\relax}\edef\lampW{\the\dimexpr0.51\textwidth\relax}%
\begin{minipage}[b]{0.225\textwidth}\centering\includegraphics[height=\lampH]{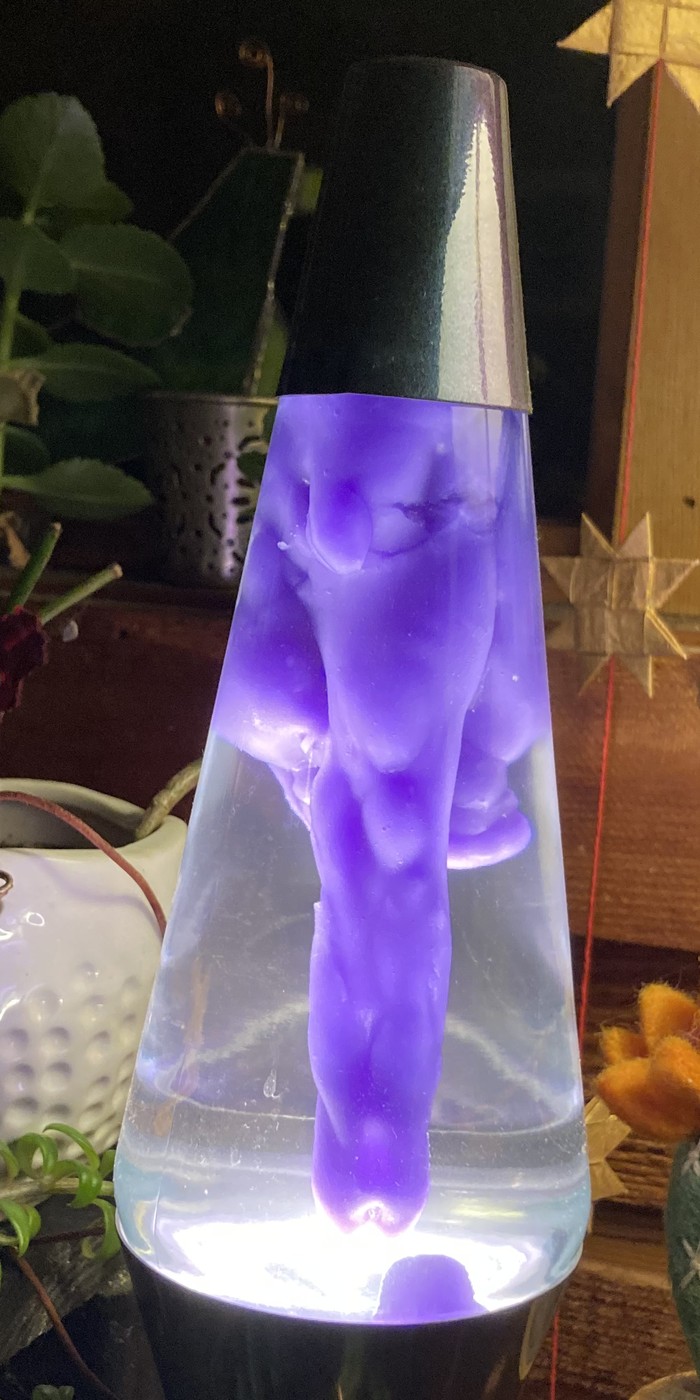}\\[2pt]{\small\bfseries Photograph}\end{minipage}\hfill
\begin{minipage}[b]{0.225\textwidth}\centering\includegraphics[height=\lampH]{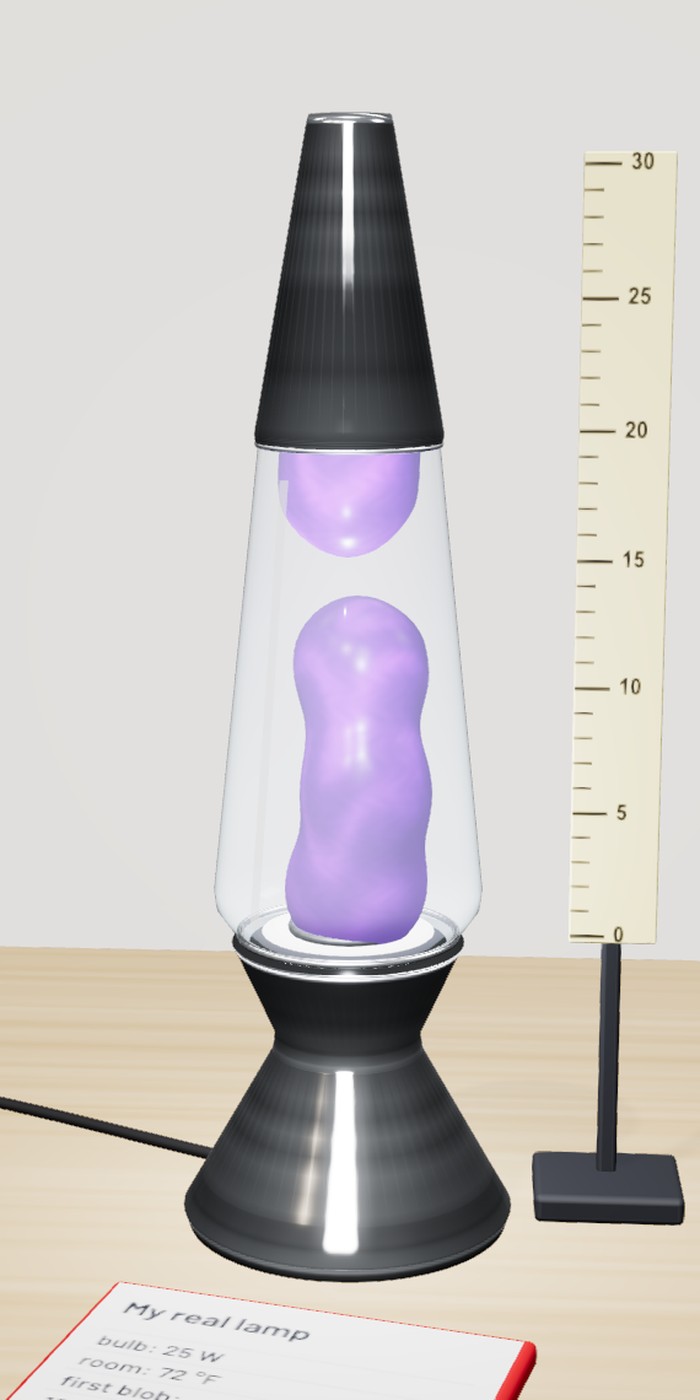}\\[2pt]{\small\bfseries Digital twin}\end{minipage}\hfill
\begin{minipage}[b]{0.52\textwidth}\centering
\setlength{\fboxsep}{4pt}\setlength{\fboxrule}{0.4pt}%
\fcolorbox{line}{white}{\begin{minipage}[b][\dimexpr\lampH-8.8pt\relax][c]{\dimexpr\lampW-8.8pt\relax}\footnotesize
\lmh{Lamp: heat balance of the liquid (bottom and top)}
\eql{C_b\tfrac{dT_b}{dt}=\eta P-G\,(T_b-T_t)-hA_b\,(T_b-T_r)}
\eql{C_t\tfrac{dT_t}{dt}=G\,(T_b-T_t)-hA_t\,(T_t-T_r)}
\lmh{Steady state of the bottom zone}
\eql{T_b=T_r+\eta P\Big/\Big(hA_b+\tfrac{G\,hA_t}{G+hA_t}\Big)}
\lmh{Wax and liquid: densities that cross at $T_x$}
\eql{\rho_W=\rho_x[1-\beta_W(T_W-T_x)],\quad \rho_L=\rho_x[1-\beta_L(T_L-T_x)]}
\lmh{The wax circulates when}
\eql{T_b>\max(T_x,T_m)\quad\text{and}\quad T_t<T_x}
\lmh{One drop: temperature, time constant, and speed}
\eql{\tau\tfrac{dT_W}{dt}=T_L-T_W,\qquad \tau=\tfrac{\rho_x c_W d^2}{12\,k_L}}
\eql{\tfrac{dz}{dt}=v,\qquad v=\pm\sqrt{\tfrac{4\,g\,d\,|\rho_L-\rho_W|}{3\,C_d\,\rho_x}}}
\end{minipage}}\\[2pt]{\small\bfseries Main model equations}\end{minipage}\\[6pt]
\lmp{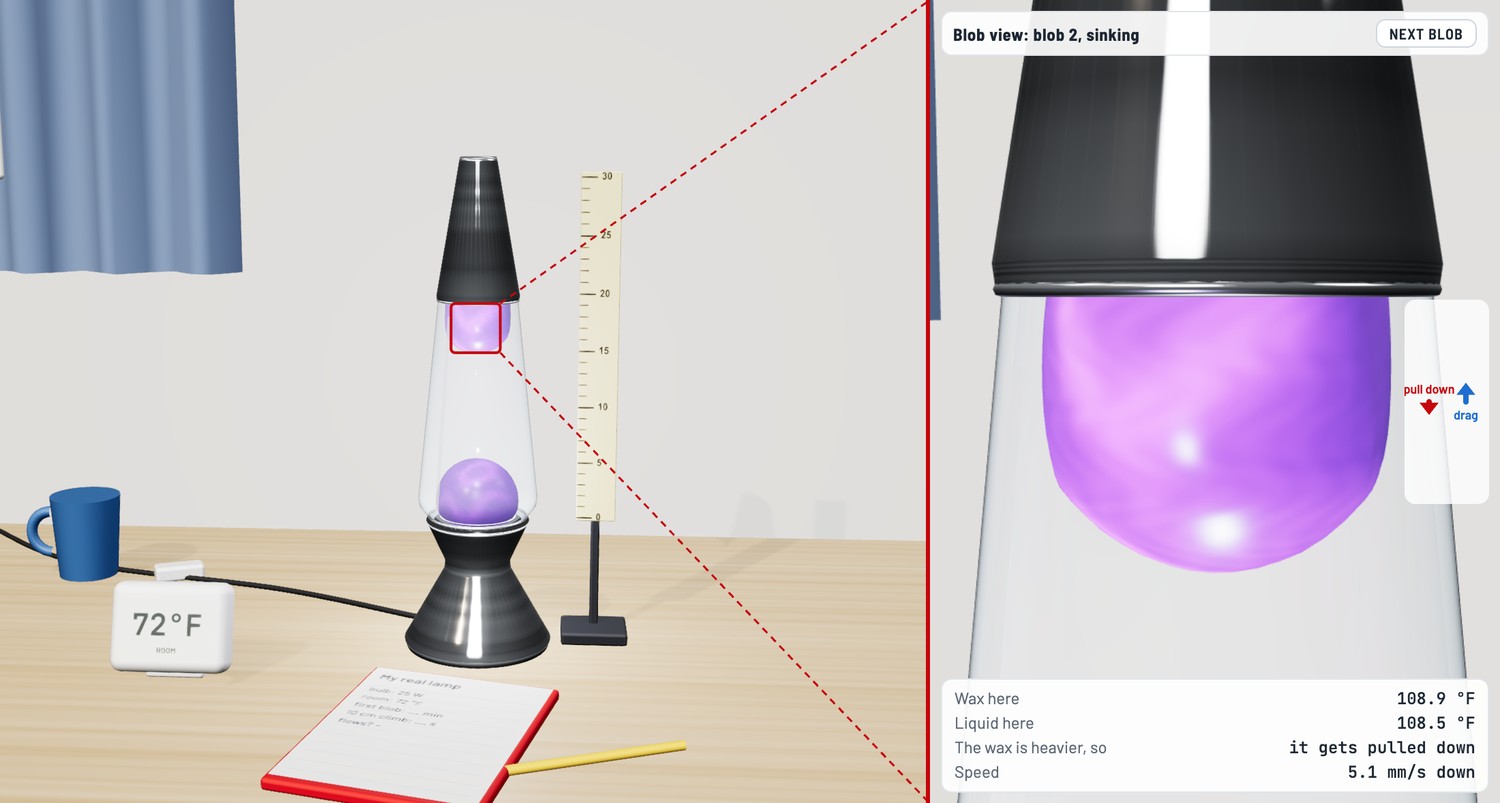}{Zoom in: one drop of wax}\hfill\lmp{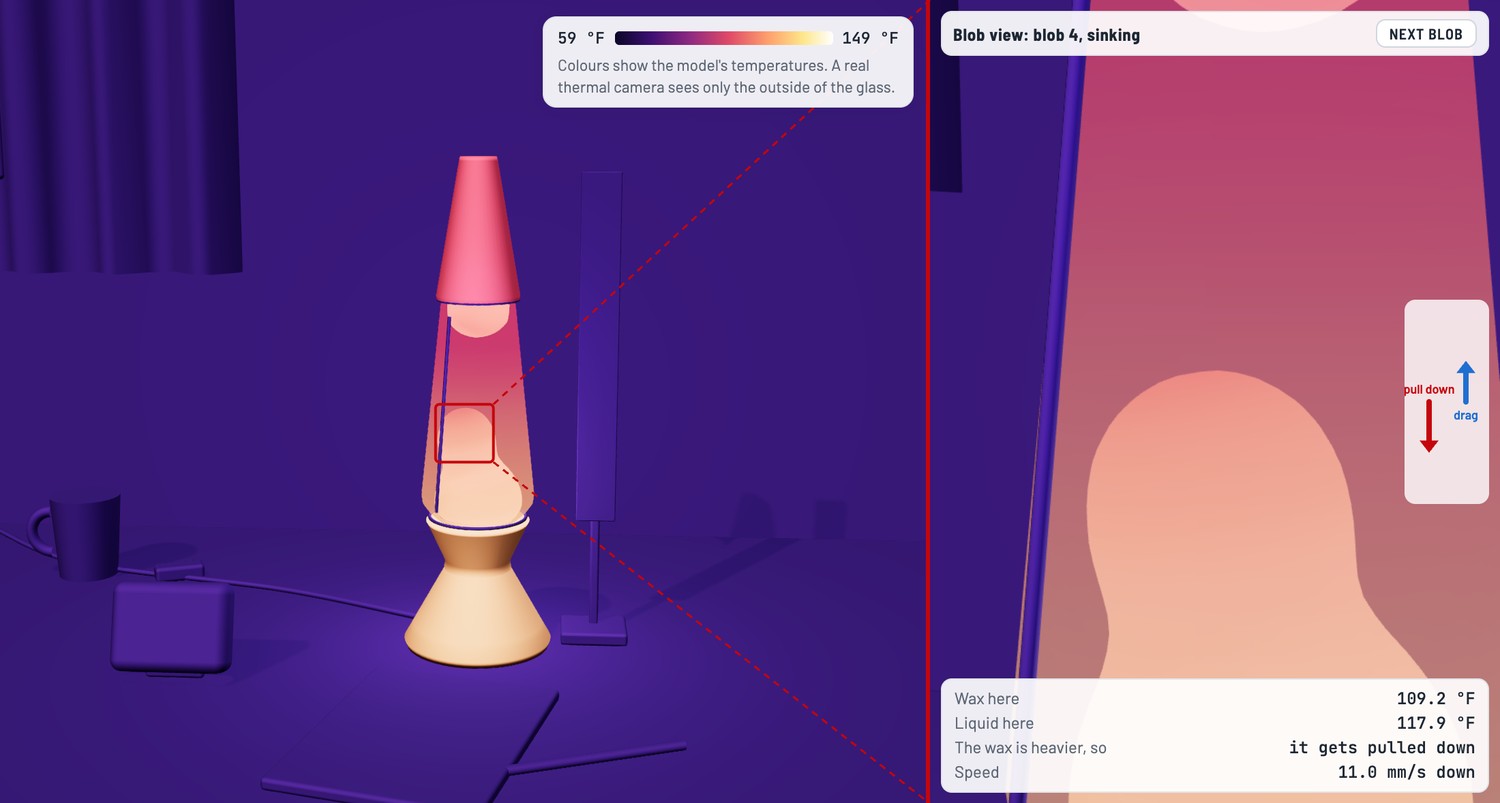}{Thermal view}
\caption{The lava lamp twin. Top: a photograph of the first author's lamp beside its rendering in the twin, and the main model equations. Bottom: a zoom into one drop of wax (left) and the thermal view (right). $T_b$, $T_t$, and $T_r$ are the temperatures of the liquid at the bottom and at the top of the lamp and of the room, $P$ the power of the bulb, $\rho_W$ and $\rho_L$ the densities of the wax and of the liquid, which cross at $T_x$, $T_m$ the melting point of the wax, and $v$ the speed of a drop; the complete nomenclature is given in the twin.}
\label{fig:lamp}
\end{figure}

The lava lamp is a down-to-earth example (Figure \ref{fig:lamp}). It is an object that many people have at home and have watched without asking why the wax moves. The rendering was generated from a photograph of a lamp in the home one of the authors, and Figure \ref{fig:lamp} places the two side by side: the shape of the globe, the cap and the base, the color of the wax, and the way in which the wax stretches as it rises are recognizable in the twin. This realism matters for outreach, because {\em a person who recognizes the object is willing to believe what the twin shows inside it}. The twin shows it at three scales. At the scale of the room, the lamp is a familiar object on a desk, with a bulb of a given power and a room at a given temperature, both of which the user can change. At the scale of the lamp, the user observes the cycle: the wax is heated at the bottom, rises, cools at the top, and sinks, and the thermal view displays the difference in temperature between the bottom and the top that drives it. At the scale of a single drop of wax, the twin reports the temperature of the wax and of the liquid around it and states the consequence in plain words: the wax is lighter than the liquid and is pushed up, or heavier and is pulled down, at a speed that is displayed. The explanation of the whole lamp lies at the smallest scale, in a small difference in density that no one can see, and the twin allows a person with no technical training to move between the scales and to make the connection. Heat transfer, thermal expansion, buoyancy, and phase behavior, which are core subjects of chemical engineering, thus appear as the reasons why a household object functions, and the user learns that the same phenomena govern industrial equipment.

There is a strong synergy between digital twins and educational video games, because both are interactive: the user acts, the system responds, and the user learns from the response; games have been explored extensively for teaching chemical engineering \cite{udeozor2021}. Video games are a powerful mechanism for reaching broad audiences because {\em they combine a narrative with a physics engine}: the narrative gives the player a reason to care about the system, and the physics engine ensures that the world responds to the actions of the player in a consistent way. The two also share the same underlying technology (see Section \ref{sec:tools}). {\em A twin can be regarded as a game whose rules are physical laws}, and it can be converted into a game by adding a goal, a score, and challenges of increasing difficulty. Students can, for example, vary the parameters of a lava lamp to determine when it ceases to function, or vary the weather to observe the effect on the ice cover of a lake. Our own experience with developing educational video games on nutrient pollution, \emph{Lakeland} \cite{lakeland} and \emph{Bloom} \cite{bloom}, preceded the twins and informed their design; both games place a physical model of the system behind a story that the player follows. A twin is, finally, a form of visual storytelling: it has a setting, an order in which the user is led, and a goal, and what an author has learned explaining a problem to the public can be built into it.

\section{Designing a Digital Twin}\label{sec:design}

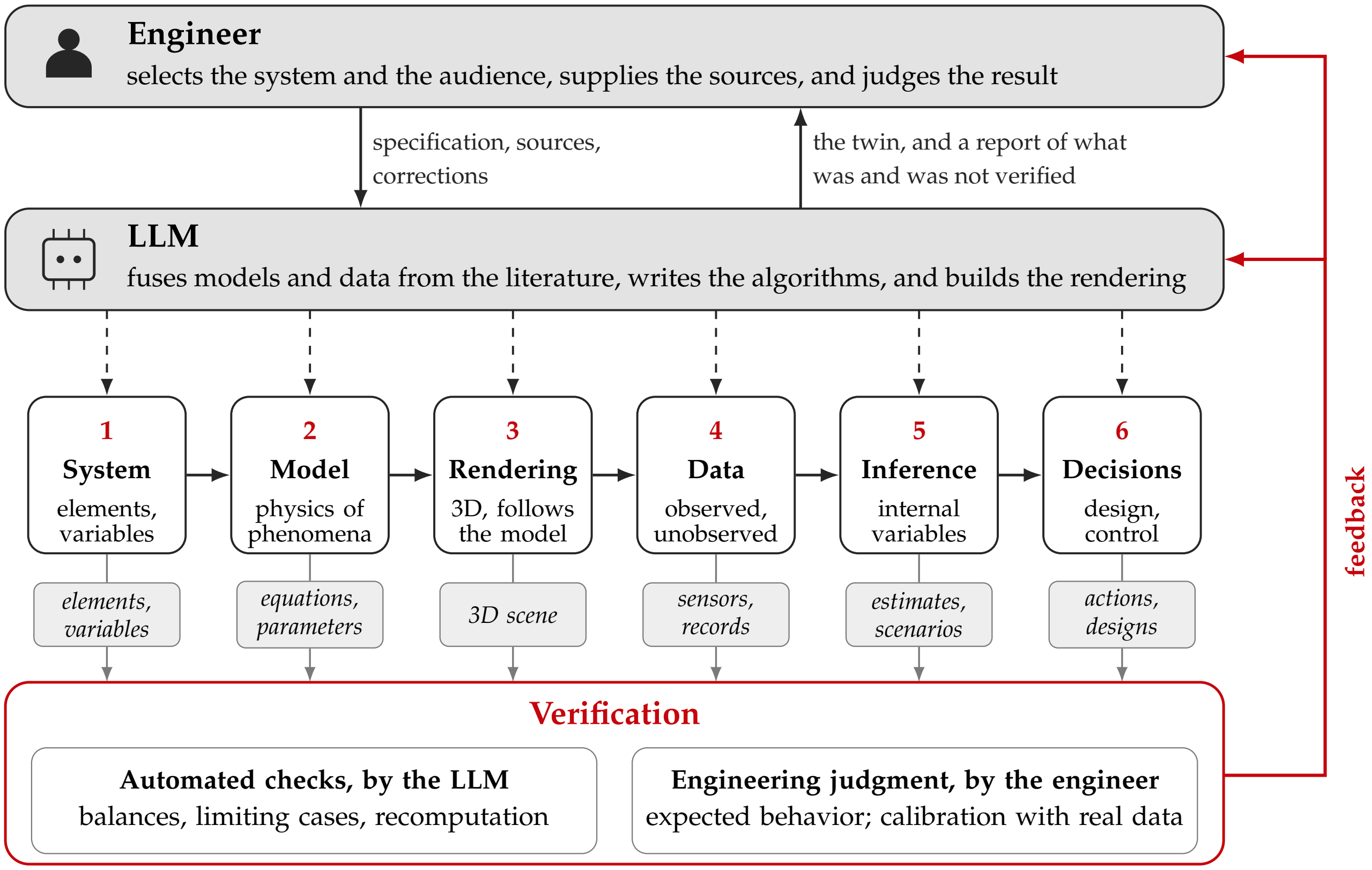
\begin{figure}[!tp]
\centering
\resizebox{\textwidth}{!}{
\begin{tikzpicture}[x=1cm,y=1cm,font=\small,
  stp/.style={draw=ink,line width=0.7pt,rounded corners=6pt,fill=white,inner sep=3pt,align=center,text width=1.65cm,minimum height=1.85cm,font=\footnotesize},
  outp/.style={draw=line,rounded corners=3pt,fill=soft!60,inner sep=2.5pt,align=center,text width=1.55cm,minimum height=0.75cm,font=\scriptsize\itshape},
  chk/.style={draw=line,rounded corners=5pt,fill=white,inner sep=4pt,align=center,text width=6.4cm,minimum height=1.25cm,font=\footnotesize},
  arr/.style={-{Latex[length=2.2mm]},line width=0.9pt,draw=ink},
  gen/.style={-{Latex[length=2mm]},line width=0.7pt,draw=ink,dashed},
  fb/.style={-{Latex[length=2.4mm]},line width=1.1pt,draw=uwred},
  lab/.style={font=\scriptsize,align=center,text=ink}]
\draw[draw=ink,line width=0.7pt,rounded corners=8pt,fill=soft] (0,9.3) rectangle (14.4,10.5);
\begin{scope}[shift={(0.75,9.95)},scale=1.5]\fill[ink] (0,0.1) circle (0.085); \fill[ink] (-0.18,-0.2) -- (-0.18,-0.12) arc (180:0:0.18 and 0.14) -- (0.18,-0.2) -- cycle;\end{scope}
\node[anchor=west,align=left] at (1.3,9.9) {{\normalsize\bfseries Engineer}\\[-1pt]{\footnotesize selects the system and the audience, supplies the sources, and judges the result}};
\draw[draw=ink,line width=0.7pt,rounded corners=8pt,fill=soft] (0,6.9) rectangle (14.4,8.1);
\begin{scope}[shift={(0.75,7.5)}]\draw[ink,line width=0.9pt,rounded corners=2pt] (-0.3,-0.24) rectangle (0.3,0.24); \foreach \x in {-0.18,0,0.18} {\draw[ink,line width=0.7pt] (\x,0.24) -- (\x,0.36) (\x,-0.24) -- (\x,-0.36);} \fill[ink] (-0.1,0) circle (0.045) (0.1,0) circle (0.045);\end{scope}
\node[anchor=west,align=left,text=black] at (1.3,7.5) {{\normalsize\bfseries LLM}\\[-1pt]{\footnotesize fuses models and data from the literature, writes the algorithms, and builds the rendering}};
\draw[arr] (4.2,9.3) -- (4.2,8.1) node[midway,right,lab,align=left] {specification, sources,\\corrections};
\draw[arr] (9.4,8.1) -- (9.4,9.3) node[midway,right,lab,align=left] {the twin, and a report of what\\was and was not verified};
\foreach \sn/\st/\sd/\so in {1/System/{elements,\\variables}/{elements,\\[-2pt]variables},
                         2/Model/{physics of\\phenomena}/{equations,\\[-2pt]parameters},
                         3/Rendering/{3D, follows\\the model}/{3D scene},
                         4/Data/{observed,\\unobserved}/{sensors,\\[-2pt]records},
                         5/Inference/{internal\\variables}/{estimates,\\[-2pt]scenarios},
                         6/Decisions/{design,\\control}/{actions,\\[-2pt]designs}} {
  \node[stp] (s\sn) at ({-1.2+2.4*\sn},4.95) {\parbox[c][1.5cm][t]{1.65cm}{\centering{\color{uwred}\bfseries\sn\strut}\par\vspace{0pt}\textbf{\st\strut}\par\vspace{2pt}{\scriptsize\setlength{\baselineskip}{8.5pt}\sd\par}}};
  \node[outp] (o\sn) at ({-1.2+2.4*\sn},3.3) {\so};
  \draw[gen] ({-1.2+2.4*\sn},6.9) -- (s\sn.north);
  \draw[line width=0.6pt,draw=line] (s\sn.south) -- (o\sn.north);
  \draw[-{Latex[length=1.8mm]},line width=0.6pt,draw=line] (o\sn.south) -- ({-1.2+2.4*\sn},2.5);
}
\foreach \a/\b in {s1/s2,s2/s3,s3/s4,s4/s5,s5/s6} \draw[arr] (\a) -- (\b);
\draw[draw=uwred,line width=0.9pt,rounded corners=8pt,fill=white] (0,0.35) rectangle (14.4,2.5);
\node[anchor=north,font=\normalsize\bfseries,text=uwred] at (7.2,2.42) {Verification};
\node[chk] (c1) at (3.65,1.1) {\textbf{Automated checks, by the LLM}\\[-1pt]balances, limiting cases, recomputation};
\node[chk] (c2) at (10.75,1.1) {\textbf{Engineering judgment, by the engineer}\\[-1pt]expected behavior; calibration with real data};
\draw[fb] (14.4,1.4) -- (15.6,1.4) -- (15.6,7.5) -- (14.4,7.5);
\draw[fb] (15.6,7.5) -- (15.6,9.9) -- (14.4,9.9);
\node[lab,rotate=90,text=uwred,font=\footnotesize\bfseries] at (15.95,4.4) {feedback};
\end{tikzpicture}
}
\caption{Workflow used to design a digital twin. The engineer directs the LLM, which generates six steps in order (dashed arrows): the system, the physical model, a 3D rendering consistent with the model, the data, the inference, and the decisions. All outputs are verified by automated checks that the LLM runs and by the judgment of the engineer, and the feedback (red) passes by both before the steps are revised.}
\label{fig:workflow}
\end{figure}

This section documents our experience in designing digital twins for different purposes. We emphasize that {\em LLMs are a key enabling technology that facilitates the design and implementation of digital twins}: a twin requires a physical model, data from various sources, algorithms for inference and decisions, an interface, and a realistic 3D rendering, a combination that previously required a team of specialists and that an engineer can now obtain by directing an LLM in natural language. All of the twins described in this paper were designed and implemented using an LLM. The design workflow used (see Figure \ref{fig:workflow}) has six main steps, which follow the elements of Section \ref{sec:vision}. We begin by defining the system, build the physical model, design the visual rendering, and then consider the data, the inference, and the decision. We first describe the role of the LLM (Section \ref{sec:design-llm}), then the six design steps (Section \ref{sec:design-steps}), and then how the engineer interacts with the LLM to design and to verify the twin (Section \ref{sec:design-verify}). The tools on which the workflow relies are discussed in Section \ref{sec:tools}, and the cases in which it was applied in Section \ref{sec:cases}. A design protocol that can be given to an LLM at the start of a new twin is provided as supplementary material.

\subsection{The Role of the LLM}\label{sec:design-llm}

In this workflow, the LLM performs three tasks that previously required different specialists. First, it fuses models and data from the literature: given a system, an LLM retrieves the balances, the property correlations, and the parameter values that describe it and assembles them into one model, with the sources stated. Second, it builds the algorithms for computation: the integrators, the estimators, the optimizers, and the checks. Third, it builds realistic visualizations. The distillation twin illustrates the second task: all of its numerical algorithms, including those of the estimator and the controller, were written by the LLM for this twin, in the language of the browser, and no external solver is used (Section \ref{sec:case-distillation}). An engineer could equally connect a twin to established solvers; the point is that {\em the algorithms needed for a working twin can be generated together with the model and the rendering}, and can then be read and verified.

We highlight that the LLM acts as the {\em orchestrator} of the digital twin design (Figure \ref{fig:workflow}), and not only as a generator of code. Within a single working session, the LLM collects the data (it searches the literature and public records for property correlations, parameter values, and measurements, and it reads the photographs, drawings, and publications that the engineer supplies), implements the physical model and the algorithms for inference and decisions, builds the 3D rendering and the interface, runs the verification scripts and reads their output, opens the twin in a browser to inspect the rendering, and assembles the files for release. It also calls external tools where needed, such as a library, a process simulator, or an optimization solver, and compares their results with those of the twin. The tools are thus connected by the LLM and not by the engineer, who directs the work in natural language and in the vocabulary of the discipline (Section~\ref{sec:tools}).

{\em The division of labor in this workflow is its essential feature}. The LLM generates the model, the rendering, the interface, the checks, and the problems. The engineer selects the system, decides what matters in it, supplies the data, establishes the connections to the discipline, and judges whether the model and the rendering are correct.

\subsection{Design Steps}\label{sec:design-steps}

The first step in designing a digital twin (Figure \ref{fig:workflow}) is to select a system and to think about all of its physical elements and the variables that are in play: the equipment and its parts, the materials, the streams that enter and leave, the quantities that change, and the boundary between the system and its surroundings. One also states the purpose of the twin and its audience, since these determine which phenomena matter. {\em Very little is required to begin}. Each of our first four twins started from a different kind of input: a photograph of the equipment, a published manuscript with its simulation model, a verbal description of the system and its equations, and public data. All available information should be supplied to the LLM, including measurements, drawings, dimensions, photographs, and publications, together with a statement of what must remain confidential.

One then builds the physical model that explains the phenomena of interest. {\em The model is chosen for the question and not for completeness}: it contains the balances, the thermodynamics, and the rates that are needed to reproduce the behavior that the user should observe, at a resolution that runs in real time. The LLM infers a great deal from context, and what it infers must be examined. The model is written as code that is separate from the graphics and is verified by a script against a textbook case, a conservation balance, an exact solution, or an independent implementation. Only equations that the code solves are presented to the user, in the same symbols and units, with the parameters, their sources, the numerical method, and the validity limits.

One then designs the 3D rendering of the system, based on real pictures where they exist and on engineering judgment where they do not, at true scale and with realistic materials and lighting. The essential requirement is that {\em the rendering be consistent with the physical model}: the equipment that is drawn is the equipment that is modeled, with the same dimensions and the same number of parts, and the scene displays the state of the model and does not generate numbers of its own. A rendering that departs from the model misleads the user, however realistic it appears. The rendering must be inspected visually, by a person, on the running page; automated checks do not detect a building without walls. It also makes the project tangible to everyone involved and exposes what the LLM has assumed about the system.

With the model and the rendering in place, one thinks about what can be observed in the system and what cannot. Some variables are measured by an instrument, some could be measured but are not, and some cannot be measured at all, such as the composition on an interior tray or the temperature inside a pellet. This step defines the sensors of the twin, with their locations, noise, and delays, and identifies the data that are available to calibrate and to validate the model: laboratory runs where they exist, public data sets, and values from the literature. Every value is cited or labeled as assumed, {\em no data or citations are invented}, and the LLM must state what it could not verify.

One then thinks about how the physical model can be used to infer the state of the system from the data, and about which internal variables are most useful to the user. {\em Not every unobserved variable deserves to be estimated}; the useful ones are those that explain the behavior of the system or that a decision depends on. This step defines what the twin estimates (states, parameters, or both), the technique that it uses, and how the uncertainty of the estimates is reported, and it determines what the rendering displays inside the equipment. Uncertainty estimates must state what they omit.

Finally, one thinks about how inference influences the decisions that might be taken, whether these concern design, control, or other purposes such as the planning of experiments. {\em A decision can only be as good as the information on which it rests}, and the twin makes this dependence explicit: a controller acts on the estimated state, and a designer acts on the estimated parameters. This step defines the decision tool, which may be a controller, an optimizer, or the user, and the physical limits that the decisions must respect.

\subsection{Interaction and Verification}\label{sec:design-verify}

{\em The interaction between the engineer and the LLM is a loop} (Figure \ref{fig:workflow}). The engineer opens a working session with a brief written in natural language: the system, the purpose of the twin and its audience, the phenomena that matter, and the available sources (photographs, drawings, measurements, and publications). The LLM, used as a coding agent with access to the files of the project, returns a first version of the twin (the model, the rendering, and the interface) together with a report of what it verified and what it could not verify. The engineer then examines the running twin, compares it with what is known about the real system, and replies with corrections, additional sources, and new requirements, and the LLM revises the twin. The loop is repeated for each of the steps of Section \ref{sec:design-steps}, and the decisions reached are recorded in a written specification, so that they persist across sessions.

The engineer interacts with the LLM in two ways: to design and to verify. To design, the engineer states in words what the twin should contain and how it should behave (for example, the phenomena to include, the variables to display, the views to offer, and the level of the explanations), and the LLM implements the request and reports what it has assumed. To verify, {\em the engineer does not rely on the account that the LLM gives of its own work}. The engineer asks the LLM to write and run scripts that test the model (balances that close, limiting cases with a known solution, and an independent recomputation of the numbers that are displayed), to list the source of every parameter and to label those that are assumed, and to compare the predictions of the model with data where they exist. The engineer then operates the twin and changes its inputs; any discrepancy with expected behavior is described to the LLM in words, and the LLM locates its cause and corrects it.

The six steps are followed by verification, which requires either real data with which to calibrate the model or engineering judgment to establish that the twin behaves as expected. Where data from the real system exist, the model is calibrated against them and the remaining error is reported, as was done for the distillation column (Figure \ref{fig:calibration}). Where they do not exist, the engineer must judge whether the twin responds as the real system would: whether its trends have the correct direction, its time constants the correct magnitude, its limits the correct location, and its balances close. {\em A twin that has neither been calibrated nor examined in this way is an animation}. Every step is therefore reviewed, because the output of an LLM reads with the same confidence whether it is correct or not. The steps are also revisited: the data may show that the model lacks a phenomenon, and the decisions may require a variable that the model does not compute.

For teaching, the LLM is also asked to identify how the features of the twin connect to the courses and topics of the curriculum, given the connections that the instructor considers most important. The connections are presented as a map of features against courses, and {\em problems are generated whose numerical answers are computed by the model of the twin}. For a collection, the elements required in every twin are recorded in a template, which becomes a single written specification that accumulates decisions; one working session per twin and a coordinating session that verifies and publishes proved effective. Public releases are produced by a script that scans its output and stops if material resembling an answer key is detected.

\section{Software Tools}\label{sec:tools}

The workflow of Section \ref{sec:design} relies on tools for visualization and for computation, and on LLMs to connect them. Because visualization is central to a digital twin, it is worth understanding the origin of the tools that provide it. {\em These tools originate in video games, computer animation, and computer vision}, and they leverage powerful graphics processing units (GPUs). It is important for chemical engineers to understand the terminology, inner workings, and capabilities of these tools. 

\subsection{Origins: Video Games, Computer Animation, and Computer Vision}

Consumer 3D graphics hardware was developed for video games. NVIDIA dates the GPU to 1999 \cite{nvidia_geforce256}; programmable shading followed in 2001 \cite{lindholm2001}, and with it the use of the same hardware for general computation \cite{owens2008,nickolls2008}. Deep learning subsequently moved to this hardware \cite{raina2009}, and the network that marked its breakthrough in image recognition in 2012 was trained on GPUs \cite{krizhevsky2017}. {\em The machine learning on which current LLMs depend is therefore a descendant of video-game hardware}. Game engines are now platforms for real-time 3D applications such as digital twins \cite{unrealengine,unity}.

The realism of a modern rendering derives from work done for film. A scene is described by four elements: the geometry of the objects, which is a mesh of triangles (Figure \ref{fig:replica}); the material of each surface; the lights; and a camera. To produce an image, the computer projects every triangle onto the screen of the camera, determines for each pixel which surface is nearest, and computes its color from its material and from the light that reaches it. The calculation of the color is physical: light is energy, and the light that leaves a point of a surface equals the light that it emits plus the light that it receives from all directions and reflects. {\em This is an energy balance, familiar to a chemical engineer from radiative heat transfer}, and it is known as the rendering equation \cite{kajiya1986}. A material is described by a few physical properties (color, roughness, whether it is a metal) that determine how it reflects light, which is why brushed steel, glass, and insulation are recognizable in a twin without an artist painting them \cite{pharr2023}. The scene description format developed at Pixar was released as open source in 2016 \cite{pixar_usd2016} and is being standardized as \pkg{OpenUSD} \cite{aousd}. A twin inherits its materials and lighting from this work: the standard material of our graphics library is physically based \cite{threejs}, as is that of the \pkg{glTF} format \cite{khronos_gltf}.

{\em Computer vision is the inverse of rendering}: rendering computes an image from a scene, and vision infers the scene from images. In one use, a neural network is trained to recognize what an image contains: it applies a sequence of small filters that respond to simple patterns such as edges, then to combinations such as corners and textures, and finally to objects; the filters are not designed by hand but are fitted to many labeled images \cite{krizhevsky2017}. The same approach estimates a quantity from an image, such as the size of a drop or the level of a liquid. In another, a 3D scene is reconstructed from photographs: the same points are identified in several photographs, and their locations in space and the positions of the cameras are obtained by triangulation, as in surveying \cite{schonberger2016}; recent methods represent the scene by a function fitted so that rendering it reproduces the photographs \cite{mildenhall2020,kerbl2023}. Game engines are in turn used to generate synthetic images with which vision systems are trained \cite{dosovitskiy2017,tobin2017}. Both directions are relevant: a twin can serve as a source of images for developing vision-based monitoring, an approach with precedents in process engineering \cite{aldrich2010,larsen2006}, and reality capture offers a means of bringing an existing plant into a twin.

\begin{figure}[!tp]
\centering
\resizebox{0.97\textwidth}{!}{
\begin{tikzpicture}[x=1cm,y=1cm,font=\small,
  im/.style={inner sep=0pt,draw=ink,line width=0.5pt},
  cpt/.style={align=center,font=\small,anchor=north},
  tool/.style={align=center,font=\small,text=ink,anchor=north,draw=line,rounded corners=4pt,fill=soft!60,inner sep=4pt,minimum width=16.7cm},
  ttl/.style={font=\normalsize\bfseries,text=uwred,anchor=south west},
  arr/.style={-{Latex[length=2.8mm]},line width=1.2pt,draw=ink},
  arv/.style={-{Latex[length=2.8mm]},line width=1.2pt,draw=uwred}]
\def\w{4.9cm}
\node[ttl] at (-2.45,3.85) {Computer vision: from a photograph to the scene};
\node[im] (p1) at (0,0) {\includegraphics[width=\w]{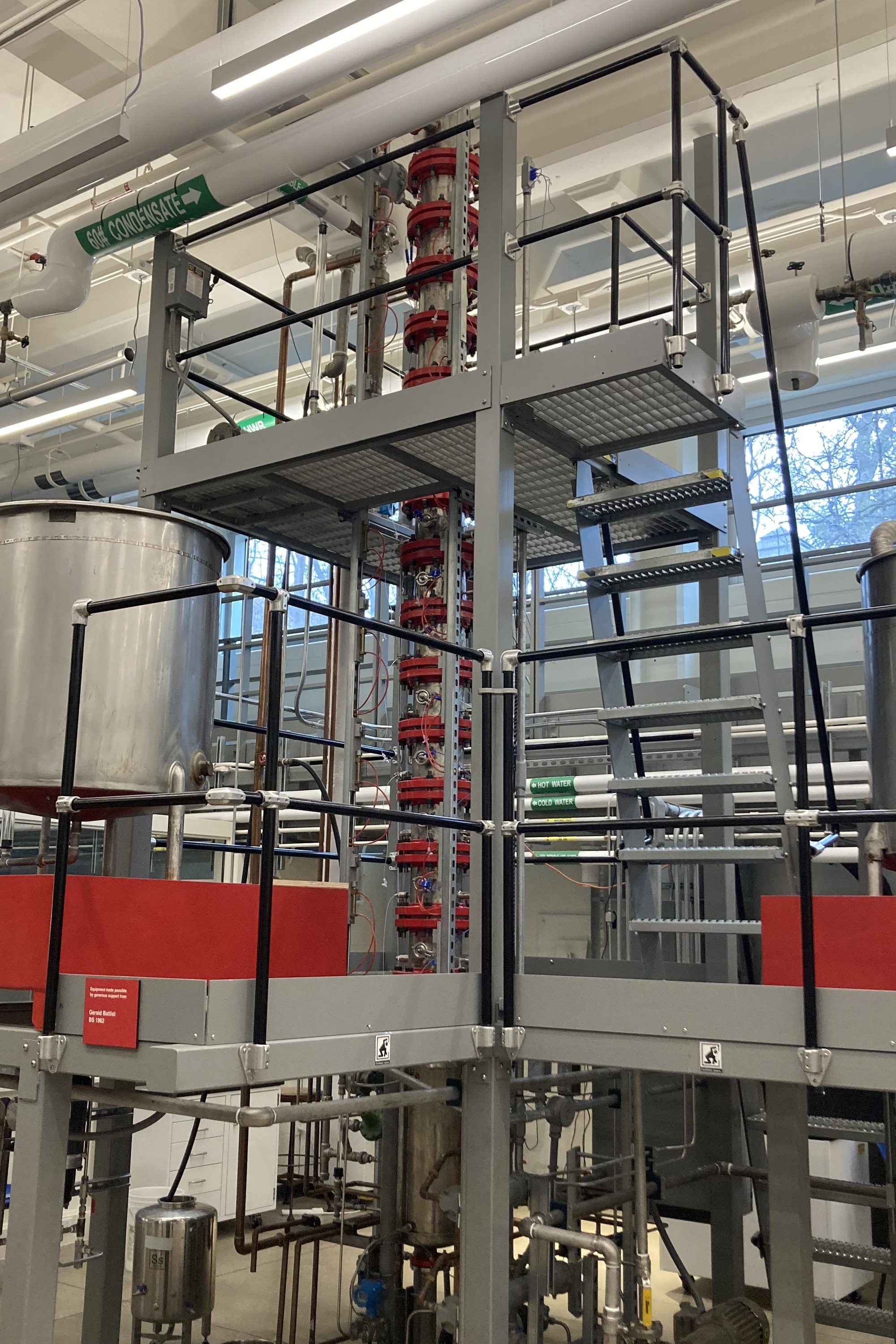}};
\node[im] (p2) at (5.9,0) {\includegraphics[width=\w]{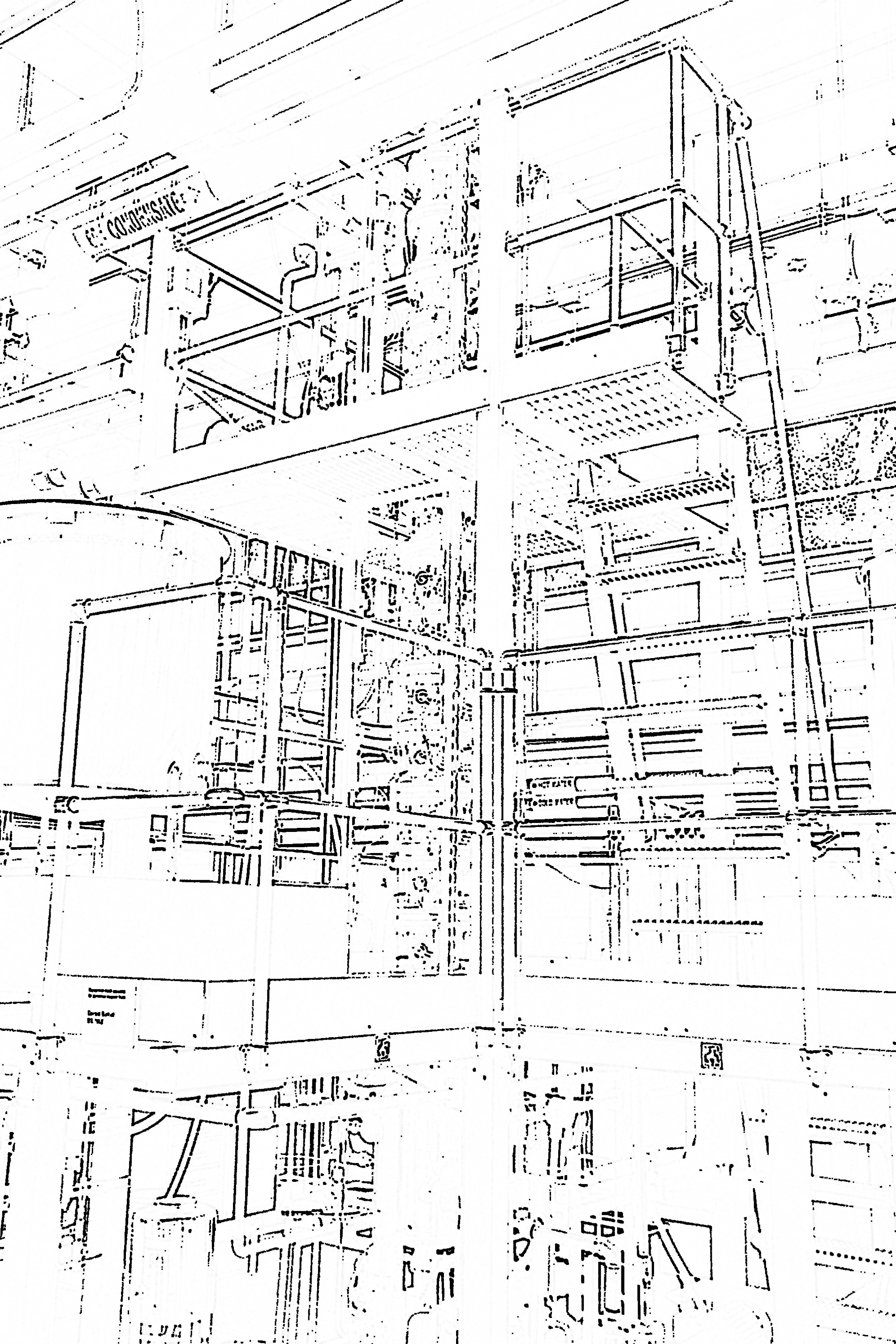}};
\node[draw=ink,line width=0.9pt,rounded corners=6pt,fill=soft!60,minimum width=\w,minimum height=7.35cm,inner sep=6pt,align=left,text width=4.3cm] (p3) at (11.8,0) {%
  {\normalsize\bfseries Scene description}\\[6pt]
  \textbf{Geometry:} column with trays, condenser, and reboiler\\[5pt]
  \textbf{Materials:} glass, steel, red flanges\\[5pt]
  \textbf{Lights and camera}\\[5pt]
  \textbf{State:} from physical model};
\node[cpt] at (0,-3.8) {\textbf{1. Photograph}};
\node[cpt] at (5.9,-3.8) {\textbf{2. Features:} edges};
\node[cpt] at (11.8,-3.8) {\textbf{3. Objects} and their layout};
\draw[arv] (p1) -- (p2); \draw[arv] (p2) -- (p3);
\node[ttl] at (-2.45,-5.05) {Rendering: from the scene to an image};
\node[im] (r1) at (11.8,-8.9) {\includegraphics[width=\w]{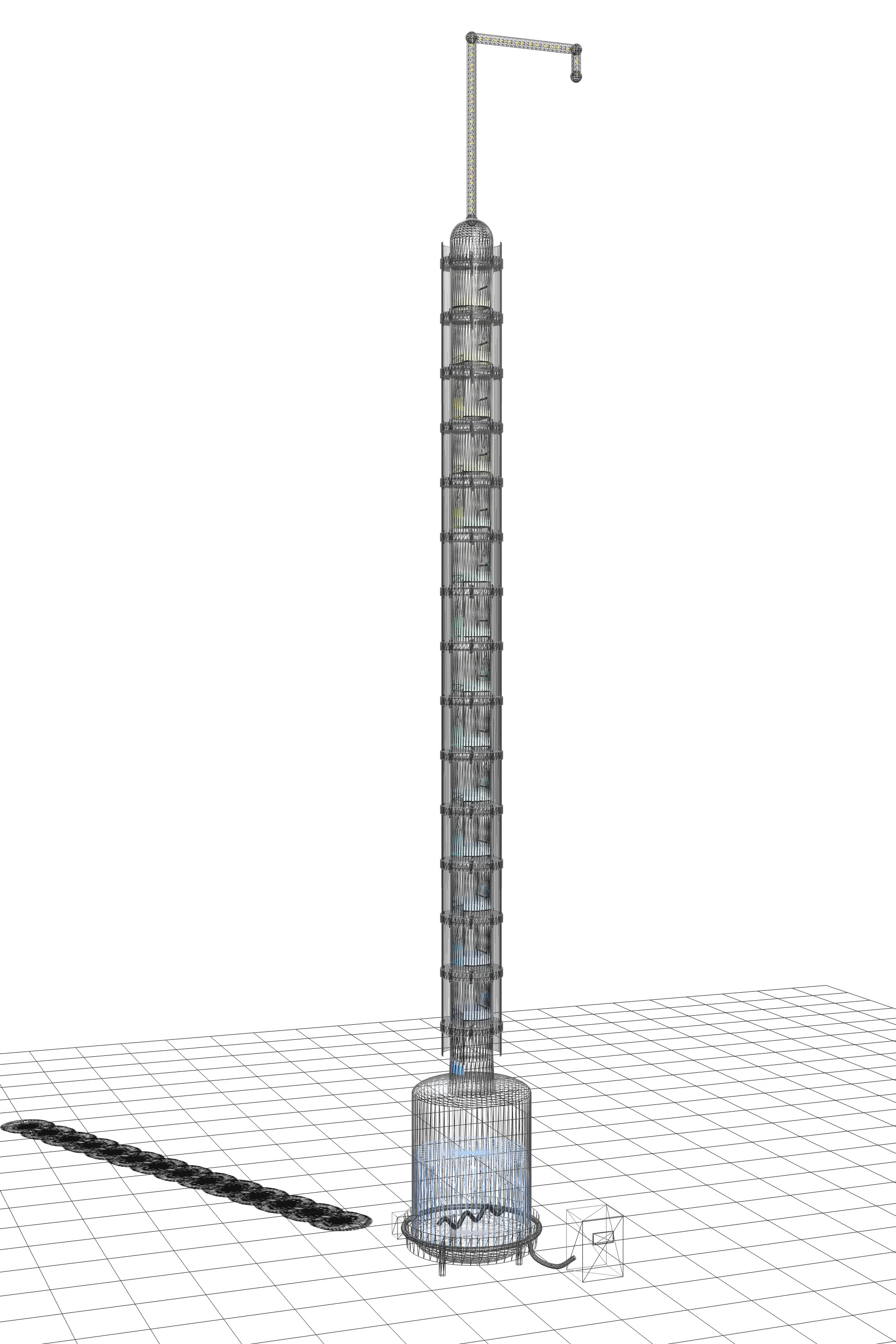}};
\node[im] (r2) at (5.9,-8.9) {\includegraphics[width=\w]{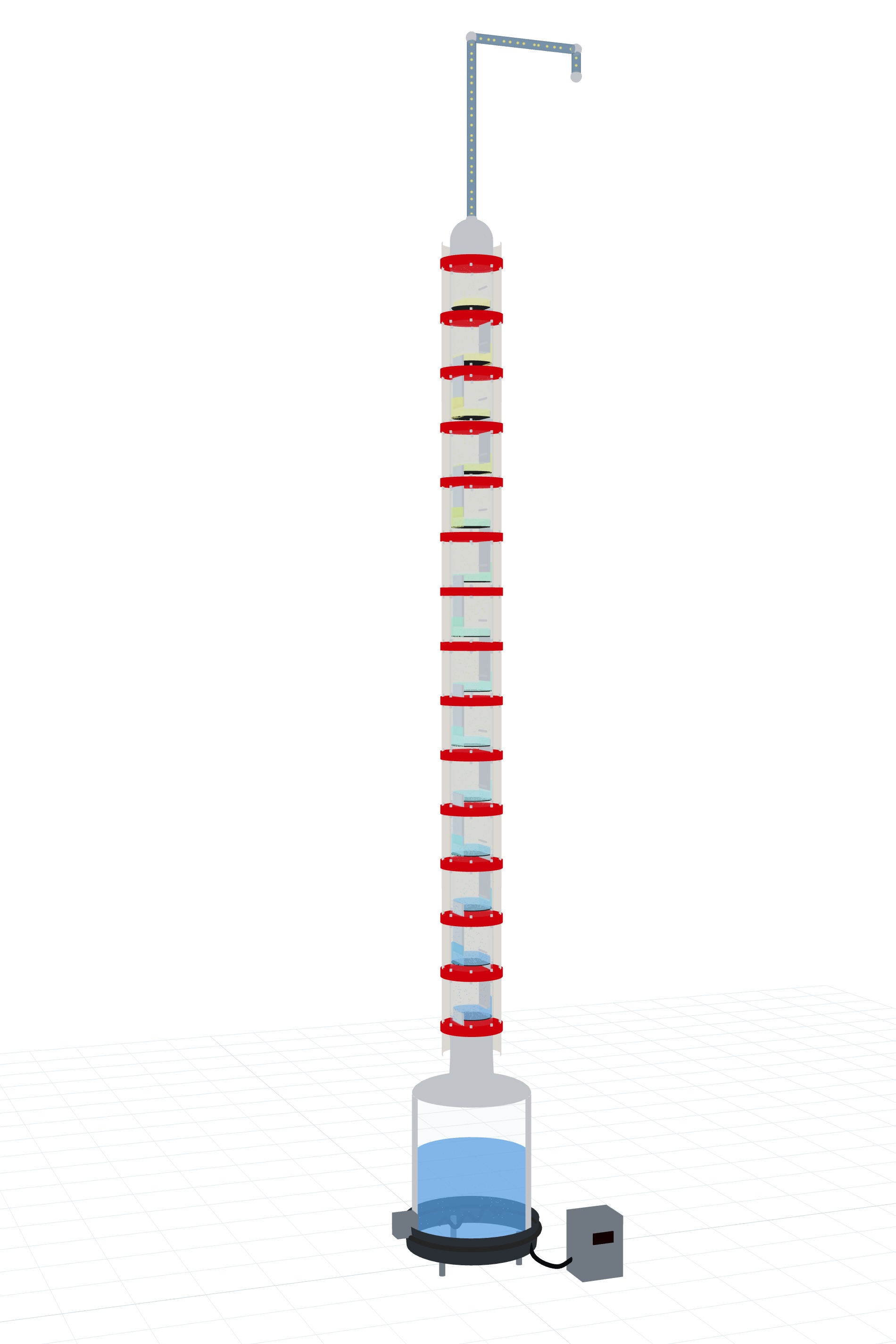}};
\node[im] (r3) at (0,-8.9) {\includegraphics[width=\w]{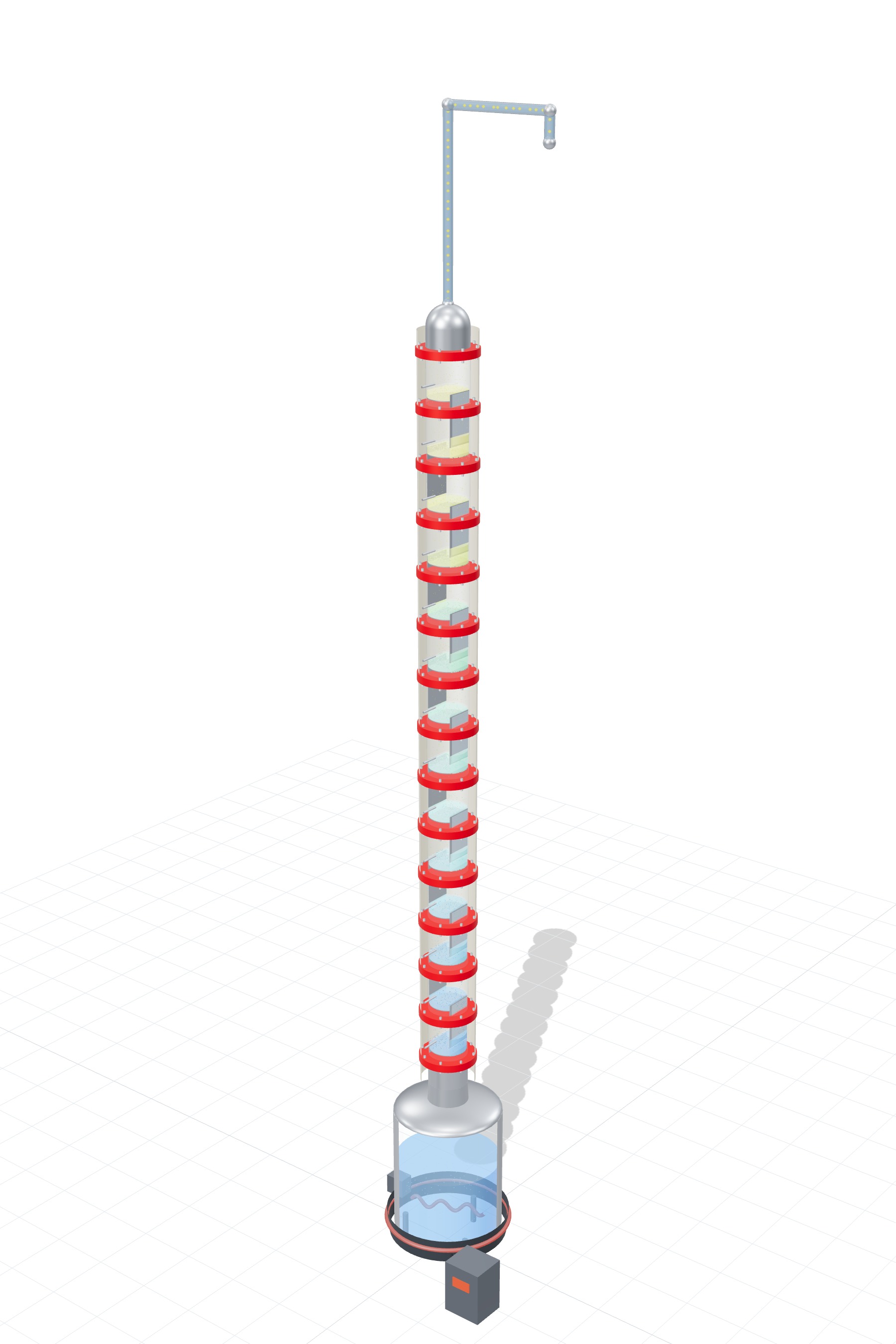}};
\node[cpt] at (11.8,-12.7) {\textbf{4. Geometry:} mesh of triangles};
\node[cpt] at (5.9,-12.7) {\textbf{5. Materials:} base colors};
\node[cpt] at (0,-12.7) {\textbf{6. Lights,} from a rotated viewpoint};
\draw[arr] (p3.east) -- (14.75,0) -- (14.75,-8.9) -- (r1.east);
\draw[arr] (r1) -- (r2); \draw[arr] (r2) -- (r3);
\end{tikzpicture}
}
\caption{From a photograph to a rendering of our laboratory distillation column. Top, computer vision: from a photograph (1), features such as edges are detected (2), and the objects and their layout are identified, which gives a scene description (3). Bottom, rendering: a mesh of triangles (4), the base colors of the materials (5), and the lights (6), from a rotated viewpoint.}
\label{fig:rendervision}
\end{figure}
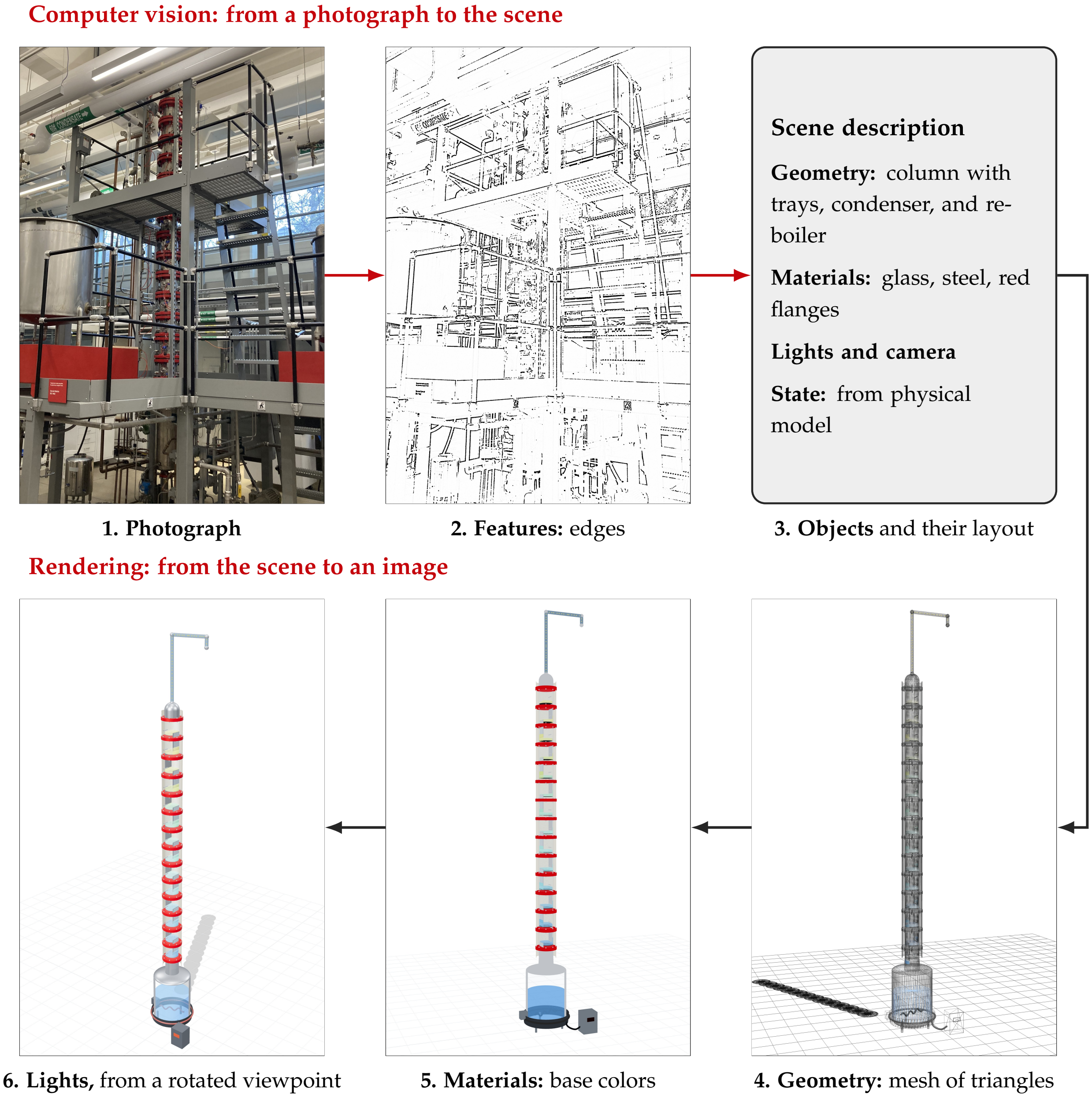

Figure \ref{fig:rendervision} shows these steps for the distillation column of our laboratory. Computer vision starts from a photograph and ends with a scene description (geometry, materials, lights, and camera), to which a twin adds the state computed by the physical model. In our case this step was performed by the LLM from a photograph of the column and a few facts supplied by the engineer. Rendering follows the opposite path, from the scene description to an image, and is repeated for every frame by the graphics library \pkg{three.js} \cite{threejs}, which runs on \pkg{WebGL} \cite{khronos_webgl} and thus on the graphics processor of the user's device. The photograph and the final image can be compared, and {\em this comparison is the first verification of a twin}. Because every object of the scene is described separately, the column can be shown alone and from any viewpoint, and the twin produces images together with the exact position and identity of every object, which are the labels that a vision method requires.

\pkg{WebGL}, released in 2011, gave web browsers access to the GPU without plug-ins \cite{khronos_webgl2011}, and its successor, \pkg{WebGPU}, is being standardized \cite{w3c_webgpu}. A twin built on these standards {\em runs on a laptop or a phone with nothing to install}, which is important for education and outreach.

\subsection{Tools for Digital Twins}

Table \ref{tab:tools} summarizes the main families of tools for building digital twins. The choice depends on the purpose. For a twin that must reach students and the public, {\em the browser is the natural platform}, and it is the one we adopted, with a graphics library for the scenes \cite{threejs} and a typesetting library for the equations \cite{katex}. For an immersive twin, or one that represents a large facility at high fidelity, a real-time engine is the usual choice. For a twin of an operating plant, industrial platforms provide the as-built model of the facility, the connection to plant data, and, in training products, a dynamic process simulator coupled to an immersive plant. Immersive tools have been explored in chemical engineering teaching and operator training for two decades \cite{bell2004,norton2008development,seifan2019,nazir2012,manca2013bridging,patle2019,garciafracaro2021towards}.

A twin also requires tools for computation, and the choice again depends on the purpose. In our twins, which run in a browser, {\em all numerical algorithms were written for each twin, without numerical libraries}: the solvers of the differential and algebraic equations, the regressions, the plots, and the estimation and control algorithms of the distillation twin (Section \ref{sec:case-distillation}). This keeps a twin self-contained, as a set of static files that opens from a link and requires no server, and it keeps every algorithm readable. Scientific computing libraries in Python were used alongside, to verify these twins: the models of several twins were implemented a second time with \pkg{NumPy} and \pkg{SciPy} \cite{harris2020numpy,virtanen2020scipy}, and the two implementations were compared. Specialized libraries served as sources of parameters or as reference implementations; the parameters of the battery twin, for example, are taken from the parameter sets of a battery modeling library \cite{sulzer2021pybamm}. Where a model is larger, or where its results must agree with published ones, established equation-oriented modeling environments and optimization solvers \cite{hart2011pyomo,lee2021idaes,wachter2006ipopt,prommis2025software} serve as the reference against which the model that runs in the browser is checked. One can also use advanced modeling and optimization tools from Python and Julia, such as \pkg{Pyomo} \cite{hart2011pyomo} and \pkg{JuMP} \cite{lubin2023jump}, to formulate and solve the estimation, control, and design problems of a twin (the TEP twin exports its model to both; Section \ref{sec:case-tep}), or even embed process simulators such as \pkg{BioSTEAM} \cite{cortespena2020biosteam} and \pkg{Aspen Plus}. The options are wide: algorithms generated with the twin, where transparency and access matter most, and established solvers, where scale and agreement with existing models do.

\begin{table}[!tp]
\centering
\caption{Families of visualization tools that can be used to develop digital twins.}
\label{tab:tools}
\small
\begin{tabular}{L{1.3in} L{2.3in} L{2.45in}}
\specialrule{0.8pt}{0pt}{0pt}
\rowcolor{soft}\thd{Family} & \thd{Examples} & \thd{Typical use in a twin} \\
\specialrule{0.4pt}{0pt}{0pt}

Browser standards and libraries & \pkg{WebGL}, \pkg{WebGPU}, \pkg{three.js}, \pkg{Babylon.js}, \pkg{vtk.js} \cite{khronos_webgl,threejs,babylonjs,vtkjs} & Twins that open from a link on any device; education and outreach \\
Asset formats & \pkg{glTF}, \pkg{OpenUSD} \cite{khronos_gltf,openusd} & Exchange of 3D models \\
Real-time engines & \pkg{Unity}, \pkg{Unreal Engine}, \pkg{Godot}, \pkg{NVIDIA Omniverse} \cite{unity,unrealengine,godot,omniverse} & High-fidelity and immersive twins; synthetic data \\
Scientific visualization & \pkg{ParaView}, \pkg{VTK}, \pkg{Blender} \cite{ahrens2005,schroeder2006,blender} & Fields from detailed simulations; geometry \\
Industrial platforms & Plant design systems, operations twins, immersive operator training \cite{aveva_e3d,bentley_itwin,azure_digitaltwins,aveva_xr} & As-built models with live data; operator training \\
Devices and capture & Headsets, laser scanning, photogrammetry, neural scene representations \cite{metaquest,mildenhall2020,kerbl2023} & Immersion; capture of an existing plant \\
\specialrule{0.8pt}{0pt}{0pt}
\end{tabular}
\end{table}

\subsection{Large Language Models}\label{sec:llm}

Most of the tools used for building digital twins have existed for a decade or more. {\em What has changed is who can use them}; in the past, this required programmers or artists with specialized training. As discussed in Section \ref{sec:design-llm}, an LLM used as a coding agent orchestrates all of the tools described in this section; the engineer previously had to learn each of them and to write the code that joins them. The rendering, which is what distinguishes a twin and was the element most difficult for an engineer to produce, has become the element that is easiest to obtain. At the time of writing, the dominant commercial LLMs are the GPT models of OpenAI, the Claude models of Anthropic, and the Gemini models of Google, which are accessed as services and are also offered as coding agents. There are also models whose weights are openly released and that can be run on local hardware, such as DeepSeek, Qwen (Alibaba), GLM (Z.ai), Kimi (Moonshot AI), Gemma (Google), Llama (Meta), and Mistral; in most cases it is the weights and not the training data or code that are open. This landscape changes within months, and the workflow that we describe does not depend on a particular model. The twins described in this paper were generated with two Claude models, Fable 5.2 and Sonnet 5.5. Conversely, a twin is a use of an LLM whose output can be inspected: equations that can be read, numbers that can be recomputed, and behavior that can be observed. 

An LLM also communicates. Engineering knowledge is written in a technical vocabulary (driving forces, residence times, degrees of freedom) that excludes most readers, and an LLM translates between this vocabulary and ordinary language in both directions. Given the equations of a model, it can explain what each one states and why it matters, propose an everyday analogy, and adjust the explanation to the reader, whether an engineer, an operator, a student, or a visitor with no technical training. In the twins of our collection, the short texts that accompany each point of interest, the plain-language statements of what a reading means, and the two versions of the lava lamp twin for different audiences were drafted in this way and then reviewed by the first author. The LLM is therefore the orchestrator of the tools that build a twin and also {\em the interpreter that makes the content of the twin accessible to the general public}.

LLMs change the role of the student, and their use in education is the subject of active discussion \cite{tsai2023,kasneci2023}. As noted in Section \ref{sec:uses}, {\em students can develop twins as well as use them}. A student can ask an LLM to modify a design, of a process or of a product, and obtain a new rendering with the model updated accordingly; design, which is central to engineering education \cite{dym2005}, can then be explored by stating alternatives in words and comparing the results. Students can also develop a twin of a system that interests them and, in doing so, discover the equations behind it, at a level of fidelity suited to their preparation. An LLM can likewise adapt the description of a twin to what students know at a given point, using a map of the curriculum \cite{lopez2025curricula}.

A particularly promising use is to {\em have an LLM develop a twin and to make students responsible for verifying it}. The students must determine which equations the twin solves and whether they are appropriate, where each parameter originates and whether the source supports it, which values are assumed, and whether the predictions agree with a hand calculation, with published data, or with an experiment. They must defend why the system behaves as it does and identify the gaps: data that the model requires and that were not supplied, and knowledge that the LLM did not have available because it is unpublished, proprietary, or specific to a piece of equipment. This is the task of a practicing engineer who receives a model from someone else. It requires care because an LLM does not reliably indicate when it has filled a gap with a plausible assumption; a student who understands this treats its output as a proposal to be examined. As our own audit shows (Section \ref{sec:case-audit}), a twin produced in this way contains assumptions that deserve scrutiny, and what is a weakness for the author becomes an assignment for the student.


\section{Case Studies}\label{sec:cases}

This section presents the digital twins that we have developed. We begin with two twins that contain all five elements of Section \ref{sec:vision} at depth: a distillation column with estimation and control (Section \ref{sec:case-distillation}) and the Tennessee Eastman process with optimization, control, and anomaly detection (Section \ref{sec:case-tep}). Both are available, with their codes and documentation, at \url{https://github.com/zavalab/DigitalTwinsPaper}. The supplementary material documents these two twins: it contains the design protocol (Section \ref{sec:design}), illustrated with the distillation twin, and an audit of their data, models, and software. We continue with twins derived from our research, a collection developed for the undergraduate curriculum, and a twin for school outreach, and we conclude with an account of the literature data and models on which the twins rest. All the twins presented in this section are available at \url{https://zavalab.github.io/DigitalTwins/}. {\em For each case we indicate what was supplied to the LLM and what it produced}.

\subsection{A Distillation Column with Estimation and Control}\label{sec:case-distillation}

The first digital twin that we developed was of the distillation column in the unit operations laboratory of our department. Development began with the visualization and not with the model. The LLM was given a photograph of the column and asked to produce a 3D rendering of it, and then of the laboratory; the result was remarkably close to the actual equipment. A dynamic model of the ethanol--water separation was then requested, with basic information on the design of the equipment, and the LLM inferred most other aspects of the system from context. Finally, laboratory data were supplied to calibrate the model. This first twin was thus developed in a different order from the workflow of Section \ref{sec:design}, which we now follow, and the experience showed that {\em a photograph and a few facts about the equipment are sufficient to begin a twin}.

\begin{figure}[!tp]
\centering
\resizebox{\textwidth}{!}{
\begin{tikzpicture}[x=1cm,y=1cm,font=\small,
  mod/.style={draw=ink,line width=0.8pt,rounded corners=5pt,fill=soft,inner sep=3pt,align=center,text width=6.3cm,minimum height=1.25cm},
  ext/.style={draw=uwred,line width=1.1pt,rounded corners=5pt,fill=white,inner sep=3pt,align=center,text width=3.6cm,minimum height=1.05cm},
  plat/.style={draw=ink,line width=0.8pt,rounded corners=5pt,fill=white,inner sep=3pt,align=center,text width=3.9cm,minimum height=1.05cm},
  use/.style={-{Latex[length=2.2mm]},line width=0.9pt,draw=uwred},
  run/.style={-{Latex[length=2.2mm]},line width=0.9pt,draw=ink},
  hd/.style={font=\normalsize\bfseries,text=ink}]
\node[hd,text=uwred] at (4.3,12.2) {Libraries};
\node[hd] at (12.6,12.2) {Code written for the twin};
\node[hd] at (20.9,12.2) {Browser and runtime};
\node[mod] (scene) at (12.6,9.3) {\textbf{3D scene}\\{\footnotesize equipment, five views, labels}};
\node[mod] (ui) at (12.6,6.3) {\textbf{Interface}\\{\footnotesize panels, charts, equations}};
\node[mod] (phys) at (12.6,3.7) {\textbf{Physics and algorithms}\\{\footnotesize plant model, thermodynamics, integrator,}\\{\footnotesize sensors, MHE, MPC (no library)}};
\node[mod] (cal) at (12.6,1.2) {\textbf{Calibration and tests}\\{\footnotesize fit to laboratory data, balances}};
\node[ext,text width=6.2cm] (three) at (4.3,10.9) {\textbf{\pkg{three.js}}\\{\footnotesize geometry, materials, lights, camera}};
\node[ext] (orbit) at (2.3,9.0) {\textbf{\pkg{OrbitControls}}\\{\footnotesize camera navigation}};
\node[ext] (room) at (6.3,9.0) {\textbf{\pkg{RoomEnvironment}}\\{\footnotesize image-based lighting}};
\node[ext] (comp) at (2.3,7.6) {\textbf{\pkg{EffectComposer}}\\{\footnotesize bloom, vision view}};
\node[ext] (css) at (6.3,7.6) {\textbf{\pkg{CSS2DRenderer}}\\{\footnotesize labels on 3D objects}};
\draw[draw=uwred,dashed,rounded corners=8pt,line width=0.7pt] (0.15,6.35) rectangle (8.45,9.75);
\node[font=\scriptsize,text=uwred,anchor=south west] at (0.35,6.42) {\pkg{three.js} add-ons};
\node[ext,text width=6.2cm] (katex) at (4.3,5.2) {\textbf{\pkg{KaTeX}}\\{\footnotesize typeset equations}};
\node[ext,text width=6.2cm] (vite) at (4.3,3.7) {\textbf{\pkg{Vite}}\\{\footnotesize development server, bundler}};
\node[plat] (webgl) at (20.9,9.3) {\textbf{\pkg{WebGL}}\\{\footnotesize rendering on the GPU}};
\node[plat] (canvas) at (20.9,7.0) {\textbf{\pkg{Canvas 2D}}\\{\footnotesize charts}};
\node[plat] (dom) at (20.9,5.6) {\textbf{HTML and CSS}\\{\footnotesize panels and controls}};
\node[plat] (js) at (20.9,3.7) {\textbf{JavaScript engine}\\{\footnotesize runs all numerical code}};
\node[plat] (node) at (20.9,1.2) {\textbf{\pkg{Node.js}}\\{\footnotesize runs the scripts off-line}};
\draw[use] (three.east) -- ([yshift=0.3cm]scene.west);
\draw[use] (8.45,8.6) -- ([yshift=-0.3cm]scene.west);
\draw[use] (katex.east) -- ([yshift=-0.2cm]ui.west);
\draw[use] (vite.east) -- (8.95,3.7);
\draw[draw=line,dashed,rounded corners=10pt,line width=0.8pt] (8.95,2.55) rectangle (16.25,10.75);
\node[font=\scriptsize,text=ink,anchor=north west] at (9.1,10.68) {static page};
\draw[run] (scene) -- (webgl);
\draw[run] ([yshift=0.2cm]ui.east) -- (canvas.west);
\draw[run] ([yshift=-0.2cm]ui.east) -- (dom.west);
\draw[run] (phys) -- (js);
\draw[run] (cal) -- (node);
\draw[run] (cal) -- (phys);
\end{tikzpicture}
}
\caption{Libraries used by the distillation twin. Red boxes are the external libraries (\pkg{three.js} with four add-ons, \pkg{KaTeX}, and \pkg{Vite}), gray boxes the code written for the twin (approximately 7,000 lines, generated by the LLM), and white boxes the facilities of the browser and runtime. Red arrows indicate which code uses a library and black arrows where the code runs; the model, the estimator, and the controller use no library.}
\label{fig:software}
\end{figure}
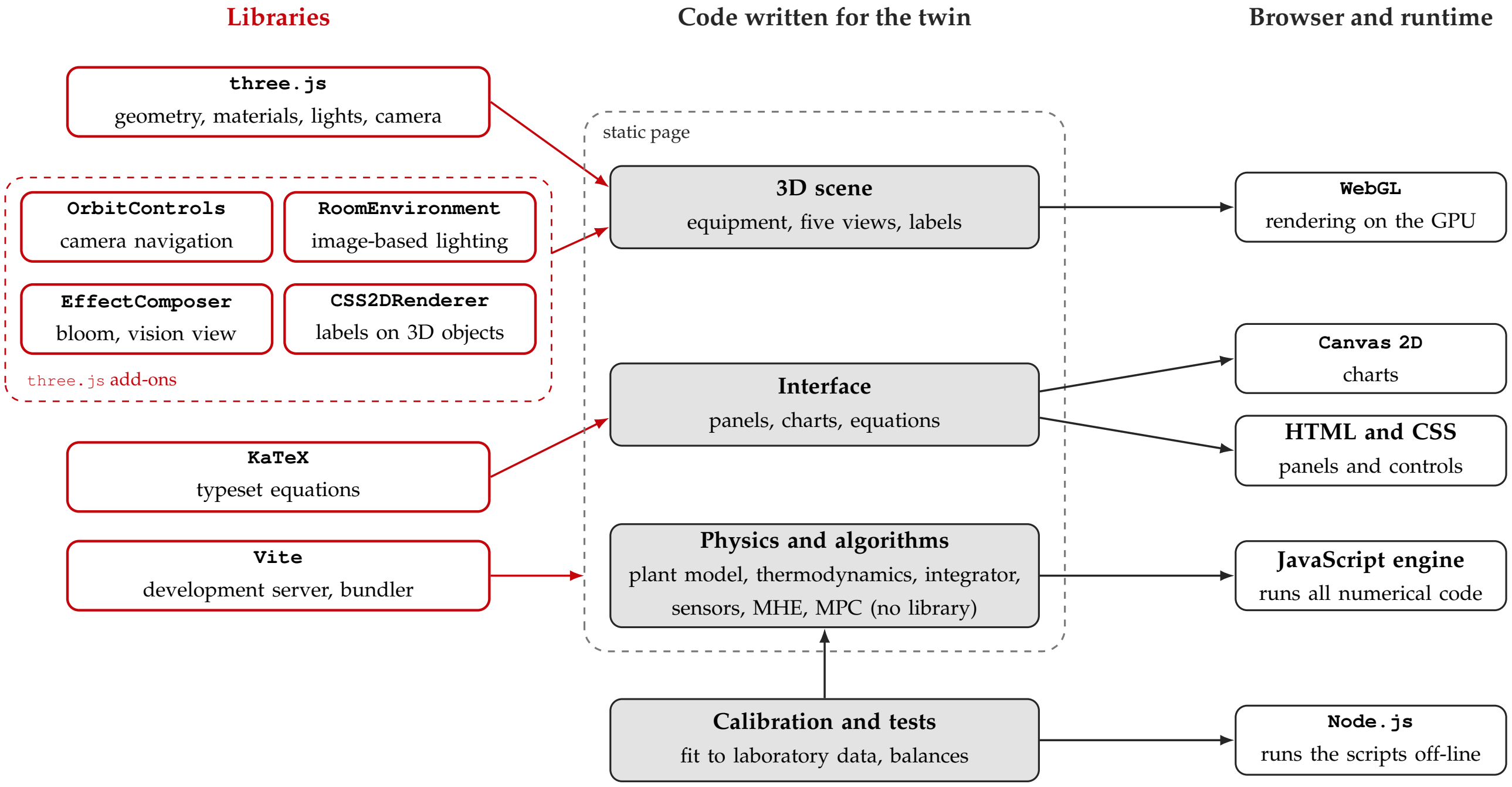

The twin was subsequently extended to include all five elements (Figures \ref{fig:distillation}--\ref{fig:equations}). The visualization is a 3D rendering of the column and its auxiliary equipment with a marker at each sensor. The physics is a dynamic tray-by-tray model with non-ideal vapor--liquid equilibrium and tray hydraulics, which plays the role of the plant and is calibrated with data from the laboratory column (Figure \ref{fig:calibration}). The data comprise twelve sensors, including fast temperature and flow measurements and two composition analyzers that report with delays of several minutes, together with external factors. Inference is performed by a moving horizon estimator \cite{rao2003} that combines the fast and the delayed measurements to estimate the composition on every tray and three uncertain parameters, with uncertainty bands. Decisions are made by a model predictive controller \cite{qin2003} that manipulates the reflux ratio and the reboiler duty to drive the distillate and bottoms compositions to operator set-points. Both problems are formulated and solved in JavaScript code that runs in the browser and that was generated with the LLM; {\em no algebraic modeling framework and no external optimization solver are used}. The estimator and the controller share a reduced-order model of the column (constant molar overflow, a Murphree tray efficiency, and non-ideal vapor--liquid equilibrium), which is deliberately simpler than the model of the plant, so that plant--model mismatch is part of the demonstration. The MHE problem is solved by single shooting with a Gauss--Newton method with Levenberg--Marquardt damping and bounds, a finite-difference Jacobian, and Cholesky factorization. The MPC problem is solved by successive linearization: step responses of the reduced model to each future move are obtained by finite differences, and the resulting quadratic program with input bounds is solved by a projected gradient method. The twin displays the formulation, the algorithm, and the statistics of each solution, including the cases in which the solver does not converge. These compact implementations were chosen so that the twin requires no server; the same formulations could be posed in a modeling framework such as \pkg{Pyomo} and solved with a nonlinear optimization solver such as \pkg{Ipopt} \cite{hart2011pyomo,wachter2006ipopt}. The elements are connected by a model of the information flow that includes network delays, computing times, and lost messages. The libraries on which the twin relies are shown in Figure \ref{fig:software}. 

The user can observe the composition and temperature on every tray, including those on which nothing is measured, can follow a measurement from a sensor to the estimator, can examine what the estimator infers and with what confidence, and can compare the plan of the controller with the action implemented. Scripted scenarios replace the hours required by a physical run: a set-point change, an analyzer bias, an unmeasured disturbance in the feed composition, a loss of cooling water, and a degraded information network. The last scenario is instructive because the column and the model are unaltered and {\em performance nevertheless degrades because information arrives late or is lost}.

The twin serves {\em research on estimation and control under delayed, missing, or biased data and under model mismatch}. It serves education at the same time: students in a process control course observe an estimator and a predictive controller operating on equipment that they have themselves operated. A teaching version without the estimation and control layers is part of the collection described below.

\subsection{Tennessee Eastman Process}\label{sec:case-tep}

The second twin represents the Tennessee Eastman process (TEP), the problem of Downs and Vogel \cite{downs1993}, a test bed for three decades for plant-wide control \cite{lyman1995,ricker1996,larsson2001} and fault detection and diagnosis \cite{chiang2001}. Unlike the distillation column, {\em no photograph and no measurement of the plant exist, but a detailed published description does}. The LLM was given two published flowsheets of the process \cite{tep_fig_cis,tep_fig_technologies} and a request for a twin to explore optimization, control, and fault detection. The problem statement was not supplied: the LLM retrieved the reactions, properties, base case, constraints, and disturbances from its knowledge of the problem, which must be checked against the publication. In a single session it produced the model, a 3D rendering, the control system, the estimators, and experiment laboratories; the twin was then revised to follow the workflow of Section \ref{sec:design}.

\begin{figure}[!tp]
\centering
\begin{subfigure}[t]{0.495\textwidth}
\centering
\captionsetup{position=top,skip=2pt}
\caption{}
\label{fig:tep-pid}
\includegraphics[width=\linewidth,height=0.604\linewidth]{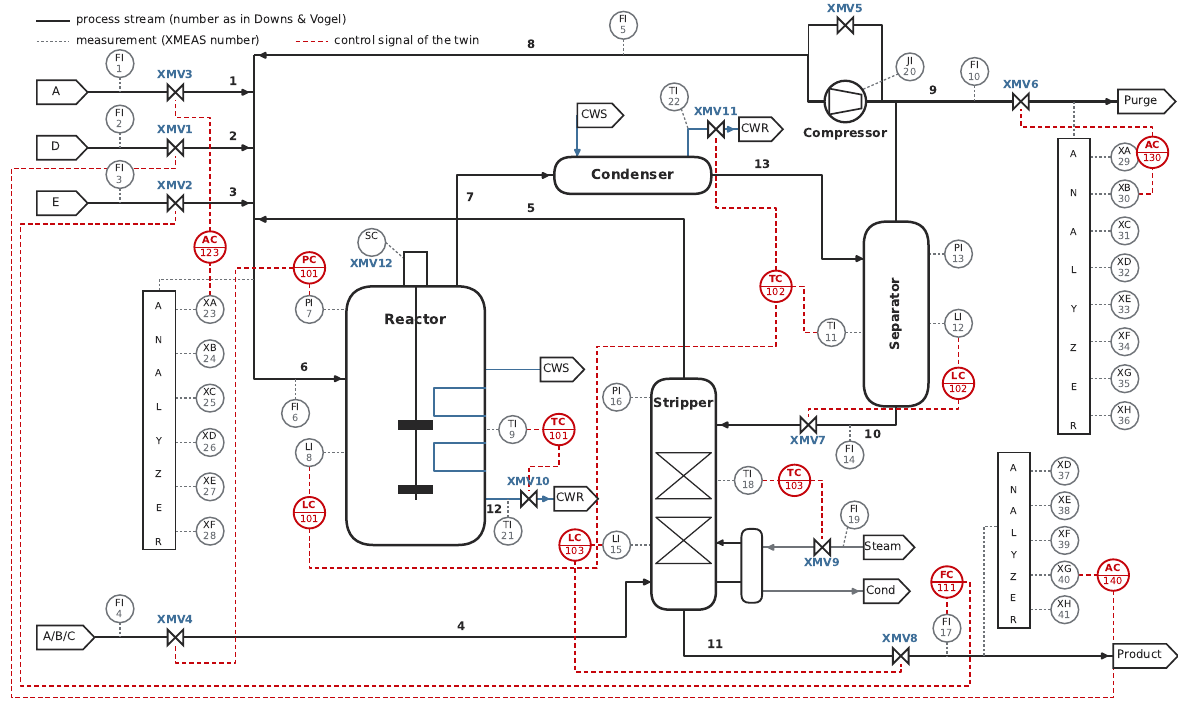}
\end{subfigure}\hfill
\begin{subfigure}[t]{0.495\textwidth}
\centering
\captionsetup{position=top,skip=2pt}
\caption{}
\label{fig:tep-info}
\includegraphics[width=\linewidth,height=0.604\linewidth]{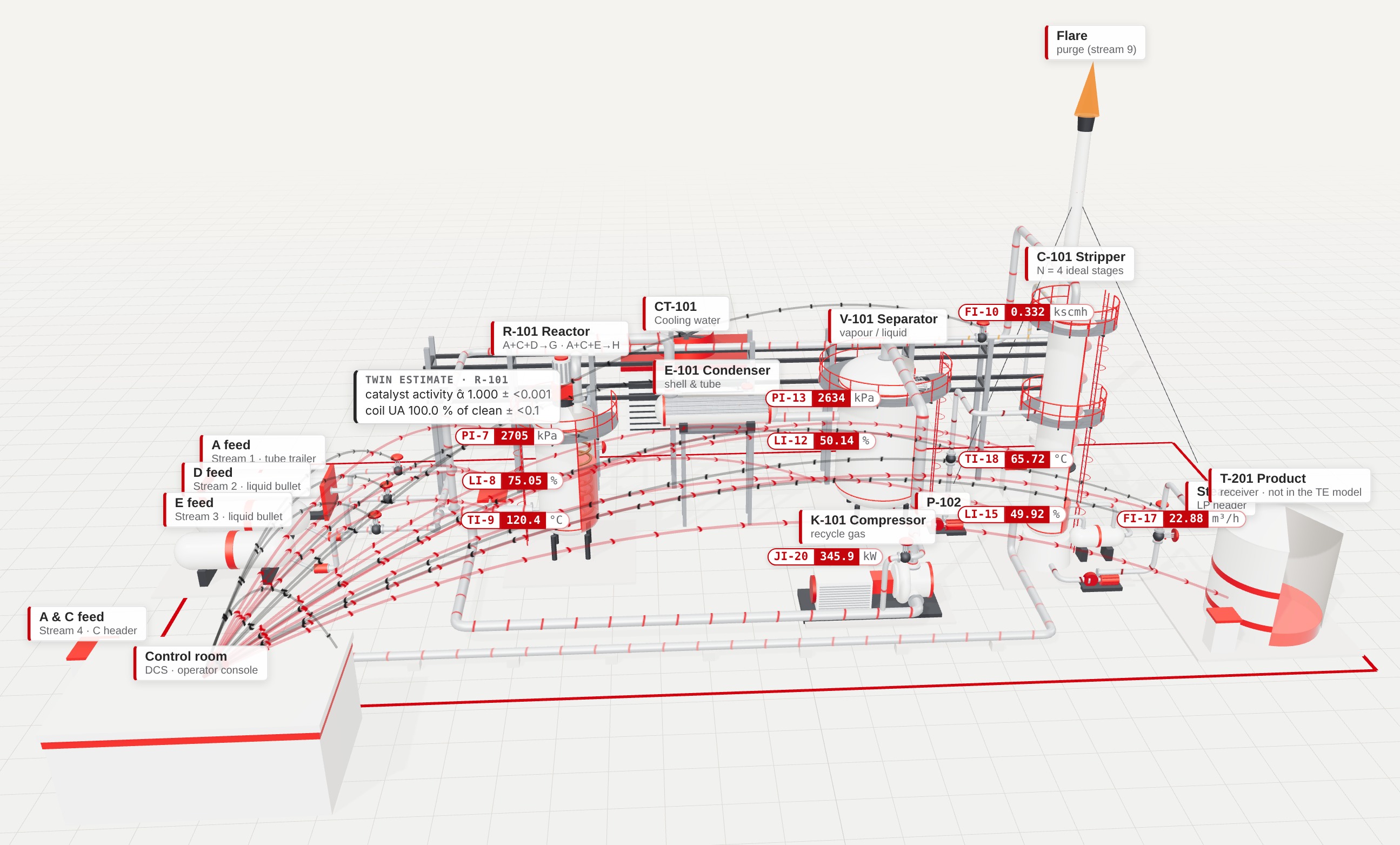}
\end{subfigure}
\caption{The Tennessee Eastman process and its twin. (a) Piping and instrumentation diagram, with the streams numbered as in the original problem \cite{downs1993}: measurements (gray circles), manipulated variables (XMV1--XMV12), and the eleven PI controllers of the twin (red circles). (b) The same control structure in the information view: measurements travel to the control room (red chevrons) and commands return to the valves (dark chevrons); the estimates of catalyst activity and coil fouling are placed on the reactor.}
\label{fig:tep}
\end{figure}

The twin contains the five elements (Figure \ref{fig:tep}). The physics is a reduced-order dynamic model with 43 process states and 12 valve lags: component balances for eight species in the reactor, separator, and stripper, four reactions with Arrhenius rates, a flash for the condenser and separator, energy balances, and pressure-driven flows. The data comprise 22 noisy continuous measurements and 19 analyzer measurements sampled every 6 or 15~min and reported one sample late, as in the original problem; they reach the controllers through a network with latency and lost packets, and any sensor can be biased, drifting, frozen, or failed. {\em Inference estimates what no sensor measures}: catalyst activity, fouling of the reactor coil, and the product composition between analyzer samples, with mechanistic, data-driven, and hybrid soft sensors \cite{psichogios1992}; each estimate carries an uncertainty band. Decisions are made by eleven PI controllers with a cascade, in two alternative structures; the user can also identify and tune the loops \cite{skogestad2003}, compute the relative gain array \cite{bristol1966}, and optimize the operating cost. The visualization draws the vessels at their model volumes and offers standard, computer-vision, X-ray, thermal, and information views. As in the distillation twin, the estimators use simpler models.

No data from the real plant are available, and {\em the twin was therefore calibrated against the published base case} \cite{downs1993}: the median absolute deviation over its 41 measurements is 1.4\%, and the largest deviations arise from the lumped models of the stripper and the condenser. Every parameter is listed with its source, and ten automated checks run inside the twin (e.g., the plant mass balance closes to round-off, the base case is steady, and halving the time step changes nothing). The model has not been compared with the trajectories of the original simulation code or of its revised version \cite{bathelt2015}, and the twin states this. The user can introduce disturbances, sensor faults, and a degraded network; the last two change what the control system sees while the process is unchanged: a frozen pressure transmitter during a loss of the A feed silences the pressure alarm, and the plant trips earlier.

The twin also serves research as {\em a generator of data for testing algorithms}: every anomaly is switched on at a known time, the true state is known, and the noise has a fixed seed, so that each run yields reproducible, labeled data. We generated a data set for anomaly detection, exported as files. The training data are a 120~h run of normal operation and the test data 35 runs of 10~h, sampled every 3~min (41 measurements and 12 controller outputs). Four test runs are normal, and each of the other 31 contains an anomaly beginning 2~h into the run (fifteen disturbances, six sensor faults, four network faults, two equipment degradations, and four combinations). Principal component analysis (25 components, $T^2$ and squared prediction error limits) detects 28 of the 31 anomalies, with false alarms in 0.9\% of normal samples; it misses a disturbance that has no effect at the base case and the two mildest network faults. The twin also exports \pkg{Pyomo} \cite{hart2011pyomo} and \pkg{JuMP} \cite{lubin2023jump} notebooks of the model and the case studies. The data come from a reduced-order model, are not comparable number for number with the classical data sets of this process \cite{chiang2001,rieth2017}, and are not an established benchmark; unlike those static data sets, the twin can generate the scenario that an algorithm requires, including information-system faults. The twin also serves process control and design courses (Table \ref{tab:audit}).

\subsection{Twins Derived from Research}\label{sec:case-research}

\begin{figure}[!tp]
\centering
\includegraphics[width=\textwidth]{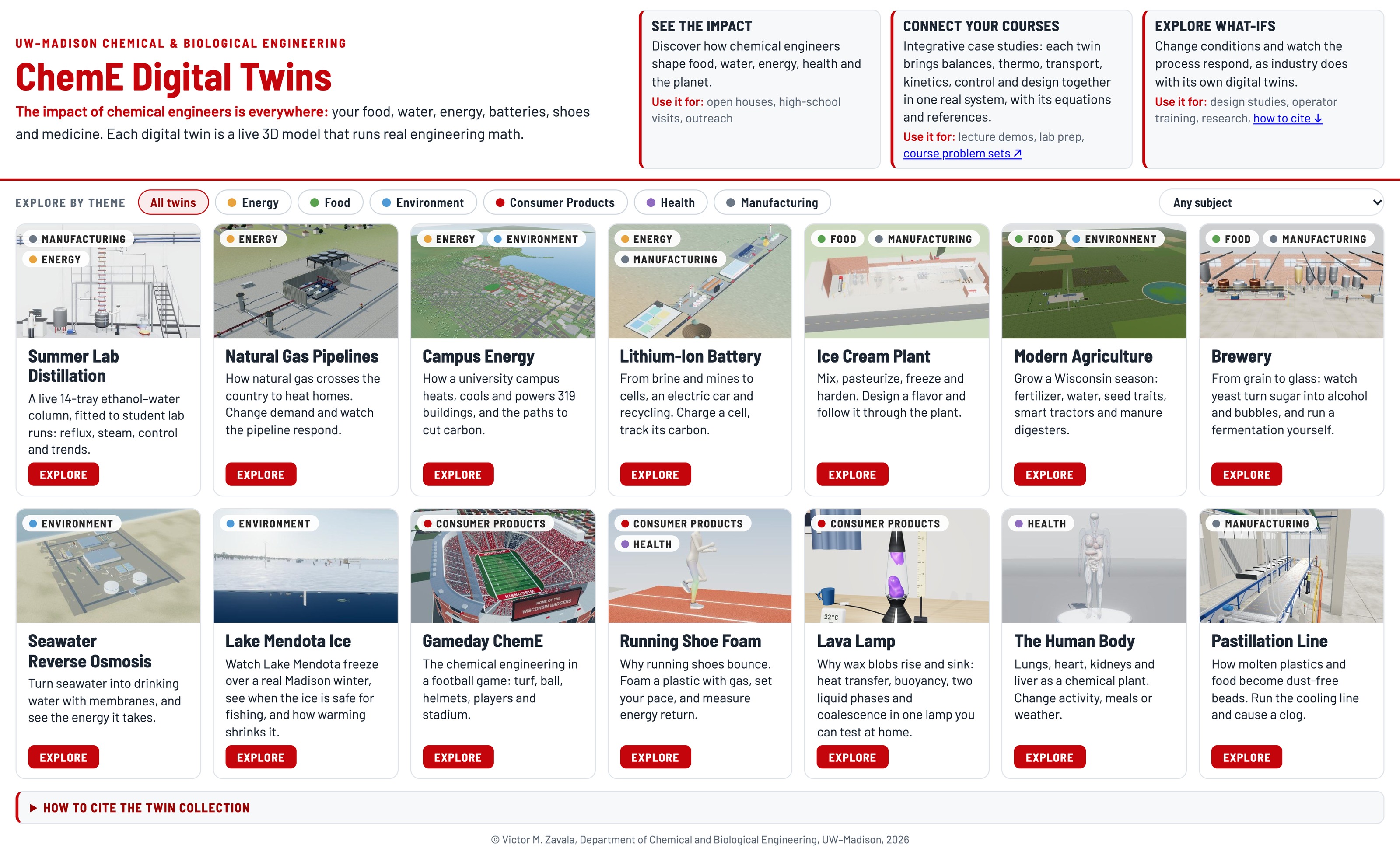}
\caption{The collection of digital twins that we have developed, as presented on its public page. It includes the twins derived from research, the twins developed for education, and the twins for outreach.}
\label{fig:collection}
\end{figure}

Figure \ref{fig:collection} shows the collection of digital twins that we have developed; it includes twins derived from research, twins developed for education, and twins for outreach, discussed in turn below.

Four of these twins are based on our own publications, and they illustrate {\em how research can be translated into educational experiences} (Section \ref{sec:uses}).

\subsubsection{Campus Energy}
This twin (Figure \ref{fig:campustwin}) represents a campus of several hundred buildings, and it rests on our study of technology pathways for the decarbonization of university campuses \cite{lopez2024campus}, which we had also used in teaching as an integrative case study to show how chemical engineering relates to energy infrastructure. {\em The LLM was given this case study}; it generated the scene procedurally from the public campus map and from OpenStreetMap data \cite{osm}, extruding each building from its footprint and number of floors, and obtained energy use from public reports. Embedding an existing case study in a realistic rendering of the system made its arguments considerably more compelling, and it showed that much of what a twin requires is already public.

\subsubsection{Pastillation}
After the distillation column we set a more demanding test. In earlier work we had developed a simulator of the pastillation process described in Section \ref{sec:uses} (Figure \ref{fig:pasttwin}), and had used it to study soft sensors based on computer vision and feedback control of the belt \cite{gonzalez2025pastillation}. {\em The LLM was given the manuscript and the published simulation model}, and no information on the equipment. It produced a realistic rendering of a pastillation line that conveys the speed of the conveyor, visualizations of the process variables along the belt, and a controller that the user can tune. The appearance of the equipment derives entirely from what the LLM knows or could find publicly. A manuscript is therefore a sufficient brief; the caution is that the rendering is plausible and not measured, and the twin must state this.

\subsubsection{Natural Gas Pipelines}
This twin was the first developed specifically for education, to show students how different parts of their education converge in a realistic setting. It is based on a model of gas networks developed for studies of optimal control \cite{zavala2014gas}. In the absence of a photograph or a suitable manuscript, {\em the LLM was given a verbal description of the system}: the features of a transmission pipeline, the points of supply and delivery, the elements of the infrastructure, and the governing equations. The LLM was also asked to identify how the twin connects to the topics of chemical engineering, given the links of greatest interest (thermodynamics, compression, energy losses). This request is the origin of the course maps and of the collection. The knowledge of the engineer enters at two points that the LLM cannot supply: what matters in the system, and the connections to the discipline.

\subsubsection{Agriculture}
This twin derives from our work on the management of livestock manure and of the nutrients that reach lakes \cite{sampat2018,hu2019,sampat2019,martinhernandez2022}. {\em The LLM was given the story of the problem}, drawing on what had been learned from that research, from the development of the educational games mentioned in Section \ref{sec:uses}, and from discussions with the public: fertilizer is applied, rain falls, the crop grows, nutrients move, and the user is led to the digester and the lake until the system and its trade-offs are in view.

\subsection{Twins Developed for Education}\label{sec:case-collection}

After the first twins, {\em a template of the elements required in every twin was defined}: a realistic rendering, a model that the student can inspect, and links from its features to the courses and topics of the curriculum. With it, a collection of twins was assembled across themes through which students and the public encounter chemical engineering (Figure \ref{fig:collection}, Table \ref{tab:audit}). Each twin has a user guide, a panel that presents the model (numbered equations, parameters with sources, numerical method, assumptions, and validation), a map of its features against courses, links to research, and problems.

The \emph{Lake Mendota} twin (Figure \ref{fig:ice}) conveys the dynamics and timescales that the analytical solution does not: how many cold days the first centimeters of ice require, how growth slows as the ice thickens, and how a warm week or a snowfall alters a season. The \emph{running shoe} twin concerns a subject that the first author knows as a runner but not as a materials scientist or physiologist; developing it quickly revealed its governing equations and exposed unexpected links to dynamics and control, as we expect students to experience when they develop a twin. The \emph{football game} twin showed that an LLM is a source of ideas: it proposed unforeseen links to chemical engineering, such as electrolyte thermodynamics and heat transfer in artificial turf.

\begin{figure}[!htbp]
\centering
\resizebox{0.95\textwidth}{!}{\setlength{\tabcolsep}{3.2pt}\renewcommand{\arraystretch}{1.45}
\footnotesize
\mbox{\begin{tabular}{l|cccccccccccccccccccc}
 & \makebox[1em][l]{\rotatebox{60}{Introduction}} & \makebox[1em][l]{\rotatebox{60}{Process synthesis}} & \makebox[1em][l]{\rotatebox{60}{Process modeling}} & \makebox[1em][l]{\rotatebox{60}{Thermodynamics}} & \makebox[1em][l]{\rotatebox{60}{Mixture thermodynamics}} & \makebox[1em][l]{\rotatebox{60}{Transport phenomena}} & \makebox[1em][l]{\rotatebox{60}{Statistics}} & \makebox[1em][l]{\rotatebox{60}{Transport laboratory}} & \makebox[1em][l]{\rotatebox{60}{Fluid flow and heat transfer}} & \makebox[1em][l]{\rotatebox{60}{Mass transfer and separations}} & \makebox[1em][l]{\rotatebox{60}{Kinetics and reactors}} & \makebox[1em][l]{\rotatebox{60}{Process design}} & \makebox[1em][l]{\rotatebox{60}{Process control}} & \makebox[1em][l]{\rotatebox{60}{Operations laboratory}} & \makebox[1em][l]{\rotatebox{60}{Materials}} & \makebox[1em][l]{\rotatebox{60}{Energy and sustainability}} & \makebox[1em][l]{\rotatebox{60}{Polymers}} & \makebox[1em][l]{\rotatebox{60}{Colloids and interfaces}} & \makebox[1em][l]{\rotatebox{60}{Biochemical engineering}} & \makebox[1em][l]{\rotatebox{60}{Electrochemistry}}\\ \hline
\raisebox{-0.28\height}{\includegraphics[height=0.46cm]{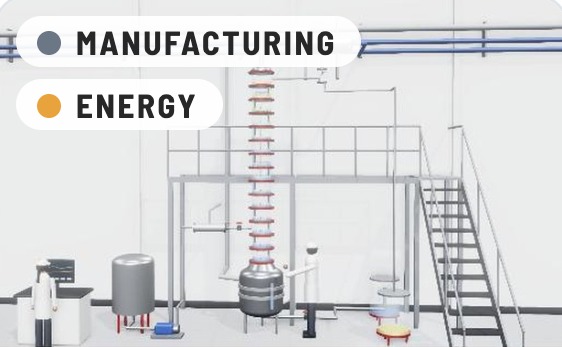}}\hspace{4pt}Summer Lab Distillation &  & \cellcolor{black!10}1 & \cellcolor{black!10}1 & \cellcolor{black!10}1 & \cellcolor{black!10}1 & \cellcolor{black!10}1 & \cellcolor{black!10}1 &  & \cellcolor{black!10}1 & \cellcolor{black!24}2 &  & \cellcolor{black!24}2 & \cellcolor{black!42}3 & \cellcolor{black!24}2 &  &  &  &  &  & \\
\raisebox{-0.28\height}{\includegraphics[height=0.46cm]{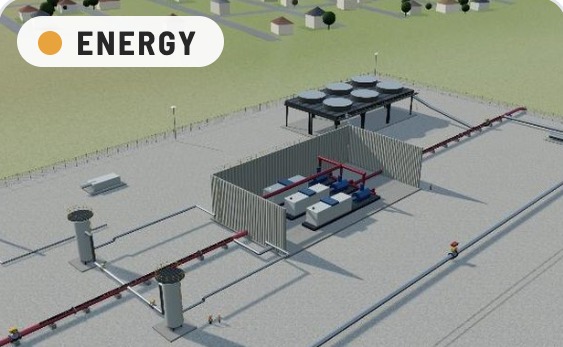}}\hspace{4pt}Natural Gas Pipelines & \cellcolor{black!10}1 & \cellcolor{black!24}2 & \cellcolor{black!10}1 & \cellcolor{black!10}1 & \cellcolor{black!10}1 & \cellcolor{black!10}1 & \cellcolor{black!10}1 &  & \cellcolor{black!24}2 & \cellcolor{black!10}1 & \cellcolor{black!10}1 & \cellcolor{black!24}2 & \cellcolor{black!24}2 &  & \cellcolor{black!10}1 & \cellcolor{black!10}1 &  &  &  & \\
\raisebox{-0.28\height}{\includegraphics[height=0.46cm]{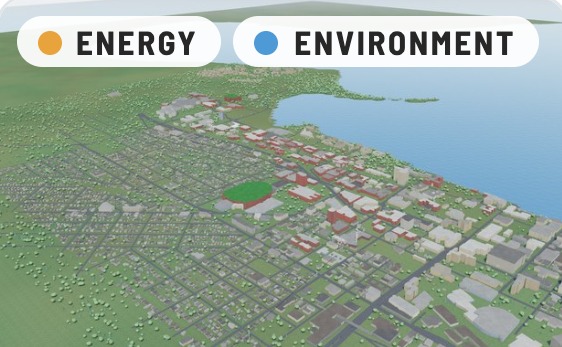}}\hspace{4pt}Campus Energy &  & \cellcolor{black!10}1 &  & \cellcolor{black!24}2 & \cellcolor{black!10}1 & \cellcolor{black!10}1 &  &  & \cellcolor{black!10}1 & \cellcolor{black!10}1 & \cellcolor{black!10}1 & \cellcolor{black!42}3 & \cellcolor{black!10}1 &  & \cellcolor{black!10}1 & \cellcolor{black!24}2 & \cellcolor{black!10}1 &  & \cellcolor{black!10}1 & \\
\raisebox{-0.28\height}{\includegraphics[height=0.46cm]{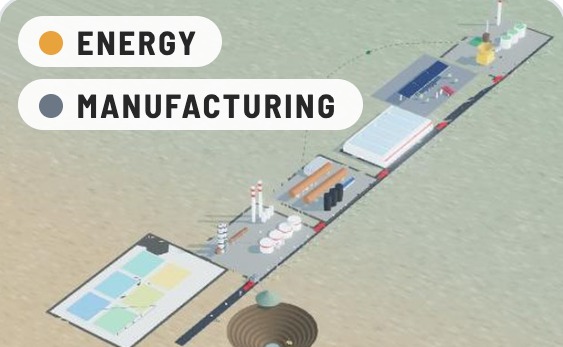}}\hspace{4pt}Lithium-Ion Battery & \cellcolor{black!10}1 & \cellcolor{black!24}2 & \cellcolor{black!10}1 & \cellcolor{black!10}1 & \cellcolor{black!10}1 & \cellcolor{black!10}1 &  &  & \cellcolor{black!10}1 & \cellcolor{black!10}1 & \cellcolor{black!24}2 & \cellcolor{black!24}2 & \cellcolor{black!10}1 &  & \cellcolor{black!24}2 & \cellcolor{black!10}1 & \cellcolor{black!10}1 &  &  & \cellcolor{black!10}1\\
\raisebox{-0.28\height}{\includegraphics[height=0.46cm]{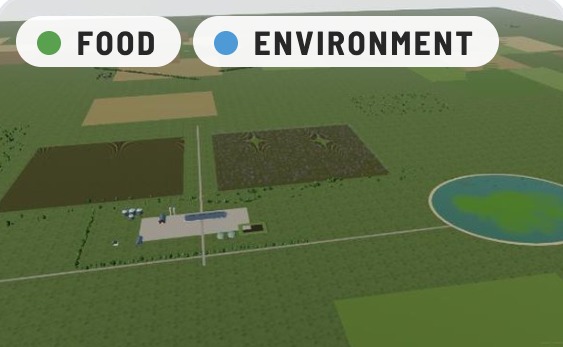}}\hspace{4pt}Modern Agriculture & \cellcolor{black!10}1 & \cellcolor{black!24}2 & \cellcolor{black!10}1 & \cellcolor{black!10}1 & \cellcolor{black!10}1 & \cellcolor{black!10}1 & \cellcolor{black!10}1 &  & \cellcolor{black!10}1 & \cellcolor{black!10}1 & \cellcolor{black!10}1 & \cellcolor{black!24}2 & \cellcolor{black!24}2 &  &  & \cellcolor{black!10}1 &  & \cellcolor{black!10}1 & \cellcolor{black!24}2 & \\
\raisebox{-0.28\height}{\includegraphics[height=0.46cm]{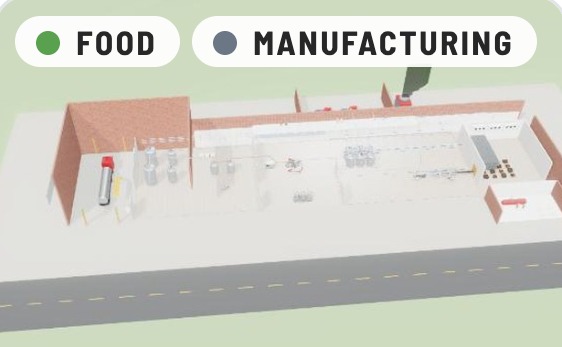}}\hspace{4pt}Ice Cream Plant &  & \cellcolor{black!10}1 & \cellcolor{black!10}1 & \cellcolor{black!10}1 & \cellcolor{black!24}2 & \cellcolor{black!24}2 &  &  & \cellcolor{black!10}1 & \cellcolor{black!10}1 & \cellcolor{black!24}2 & \cellcolor{black!24}2 & \cellcolor{black!10}1 &  &  &  & \cellcolor{black!10}1 & \cellcolor{black!10}1 & \cellcolor{black!10}1 & \\
\raisebox{-0.28\height}{\includegraphics[height=0.46cm]{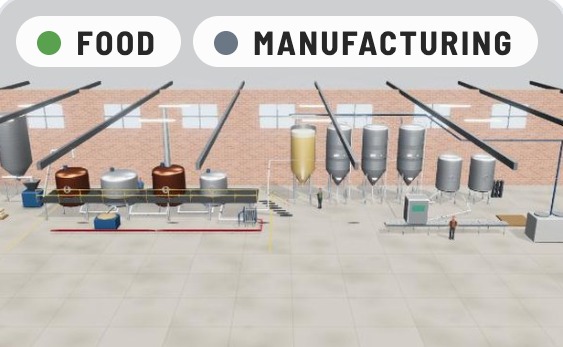}}\hspace{4pt}Brewery &  & \cellcolor{black!10}1 & \cellcolor{black!10}1 & \cellcolor{black!10}1 & \cellcolor{black!10}1 & \cellcolor{black!10}1 &  &  & \cellcolor{black!10}1 & \cellcolor{black!10}1 & \cellcolor{black!24}2 & \cellcolor{black!10}1 & \cellcolor{black!24}2 &  &  &  &  &  & \cellcolor{black!42}3 & \\
\raisebox{-0.28\height}{\includegraphics[height=0.46cm]{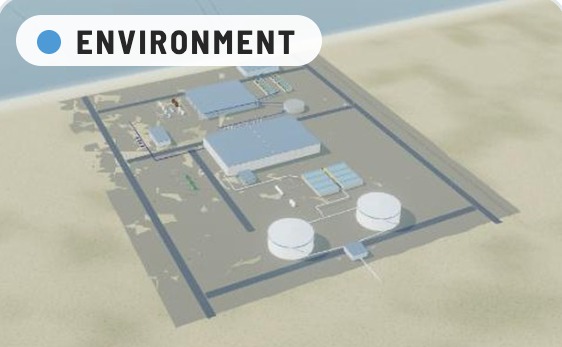}}\hspace{4pt}Seawater Reverse Osmosis & \cellcolor{black!10}1 & \cellcolor{black!10}1 & \cellcolor{black!10}1 & \cellcolor{black!10}1 & \cellcolor{black!24}2 & \cellcolor{black!10}1 &  &  & \cellcolor{black!10}1 & \cellcolor{black!24}2 & \cellcolor{black!10}1 & \cellcolor{black!24}2 & \cellcolor{black!10}1 &  & \cellcolor{black!10}1 & \cellcolor{black!10}1 & \cellcolor{black!24}2 & \cellcolor{black!10}1 &  & \\
\raisebox{-0.28\height}{\includegraphics[height=0.46cm]{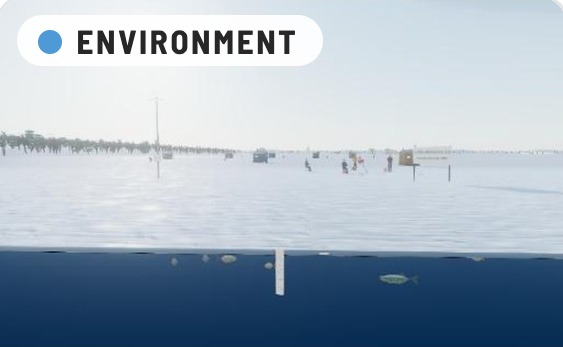}}\hspace{4pt}Lake Mendota Ice & \cellcolor{black!10}1 & \cellcolor{black!10}1 & \cellcolor{black!24}2 & \cellcolor{black!10}1 &  & \cellcolor{black!24}2 & \cellcolor{black!42}3 & \cellcolor{black!10}1 & \cellcolor{black!24}2 &  &  & \cellcolor{black!24}2 &  &  &  & \cellcolor{black!10}1 &  &  &  & \\
\raisebox{-0.28\height}{\includegraphics[height=0.46cm]{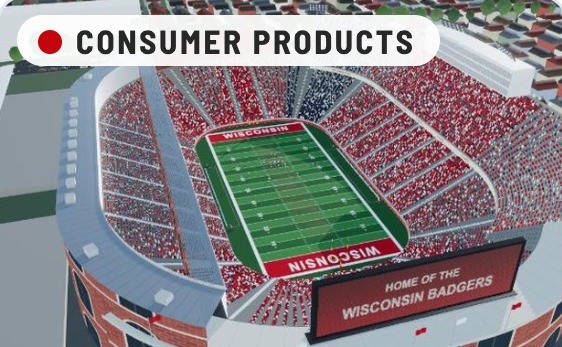}}\hspace{4pt}Gameday ChemE & \cellcolor{black!10}1 & \cellcolor{black!10}1 &  & \cellcolor{black!10}1 & \cellcolor{black!10}1 & \cellcolor{black!24}2 &  &  & \cellcolor{black!24}2 & \cellcolor{black!10}1 & \cellcolor{black!10}1 & \cellcolor{black!10}1 & \cellcolor{black!24}2 &  & \cellcolor{black!10}1 & \cellcolor{black!10}1 & \cellcolor{black!10}1 & \cellcolor{black!10}1 & \cellcolor{black!24}2 & \\
\raisebox{-0.28\height}{\includegraphics[height=0.46cm]{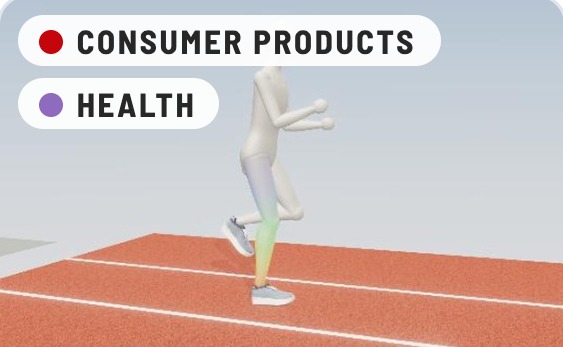}}\hspace{4pt}Running Shoe Foam & \cellcolor{black!10}1 & \cellcolor{black!10}1 & \cellcolor{black!24}2 & \cellcolor{black!10}1 & \cellcolor{black!10}1 & \cellcolor{black!10}1 &  &  &  & \cellcolor{black!10}1 &  & \cellcolor{black!24}2 & \cellcolor{black!24}2 &  & \cellcolor{black!42}3 &  & \cellcolor{black!24}2 & \cellcolor{black!10}1 &  & \\
\raisebox{-0.28\height}{\includegraphics[height=0.46cm]{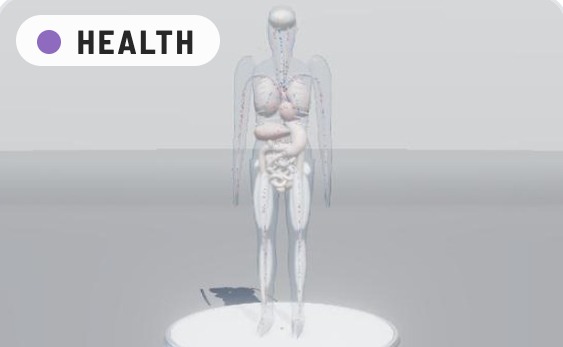}}\hspace{4pt}The Human Body & \cellcolor{black!10}1 & \cellcolor{black!10}1 & \cellcolor{black!10}1 & \cellcolor{black!10}1 & \cellcolor{black!10}1 & \cellcolor{black!24}2 &  &  & \cellcolor{black!10}1 & \cellcolor{black!10}1 & \cellcolor{black!24}2 &  & \cellcolor{black!42}3 &  &  &  &  &  & \cellcolor{black!10}1 & \\
\raisebox{-0.28\height}{\includegraphics[height=0.46cm]{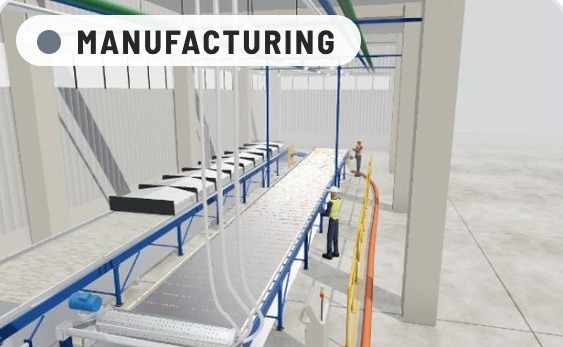}}\hspace{4pt}Pastillation Line &  & \cellcolor{black!10}1 & \cellcolor{black!24}2 & \cellcolor{black!10}1 &  & \cellcolor{black!24}2 & \cellcolor{black!10}1 &  & \cellcolor{black!10}1 &  &  & \cellcolor{black!24}2 & \cellcolor{black!24}2 &  &  &  &  &  &  & \\
\raisebox{-0.28\height}{\includegraphics[height=0.46cm]{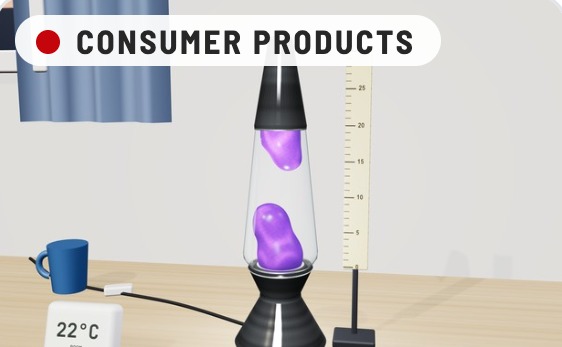}}\hspace{4pt}Lava Lamp &  &  & \cellcolor{black!10}1 &  & \cellcolor{black!24}2 & \cellcolor{black!10}1 & \cellcolor{black!10}1 &  & \cellcolor{black!24}2 &  & \cellcolor{black!10}1 &  & \cellcolor{black!24}2 &  &  &  &  & \cellcolor{black!10}1 &  & \\
\end{tabular}\hspace{1.7cm}}
}
\caption{Number of problems of each twin in each course of the curriculum (231 problems; the 14 integrative problems, which span several courses, are not shown). Twins are listed by their titles in the collection, and courses are identified by their subject and not by their catalog titles.}
\label{fig:links}
\end{figure}

Because every problem is assigned to a course and tagged with topics from the catalog of our curriculum, the links between twins and courses can be quantified (Figure \ref{fig:links}). On average a twin has problems in 12.2 courses (between 8 and 15) and is tagged with 30 topics (between 21 and 41). All fourteen core courses and six of eleven electives are reached by at least one twin; transport phenomena is reached by all fourteen twins, and process synthesis, thermodynamics, fluid flow and heat transfer, and process control by thirteen each. Two courses are linked by a twin when both have problems on it, so that their instructors can refer to the same system: of the 190 possible pairs among the twenty courses, {\em 168 (88\%) are linked by at least one twin} and 59 by seven or more. The topics that recur in the most twins are feedback control (13 twins), material balances, process modeling, and the first law of thermodynamics (12 each). This number of connections was not anticipated and led us to regard twins as integrative frameworks that foster systems thinking. These figures describe the material and not its effect on students.

The collection includes 245 problems, {\em intended to prompt discussion in different courses and not only to serve as assignments}. Analysis problems belong to one course. Integrative problems, one per twin, link five to seven courses at one operating point. Seventeen design problems begin from a need and a specification, give design variables to set, and require alternatives to be generated, evaluated, and justified; they cover product, process, and architecture design. Worked solutions are not public.

{\em The problems were also generated with the LLM}. For each twin, the LLM was given the model and the list of courses and topics of our curriculum, and it was asked to propose, for each course that the twin reaches, a problem that a student can solve with the methods of that course and compare with the twin. The LLM wrote the statement, a script that computes every numerical answer from the model, and a check that is rerun when the model changes; the first author reviewed the statements for relevance, clarity, and level. Two problems of the campus energy twin illustrate this. In a transport phenomena problem, the student computes by steady radial conduction the heat lost per meter of insulated steam and hot-water pipes, scales it to the campus network, and compares it with the value that the twin reports. In a process control problem, the student reads from the twin the peak hourly import with and without a battery, values the saving in demand charge, and explains why a rule based on the mean import of the day can miss the monthly peak. The same system is thus examined with the tools of different courses, and the twin provides the context, the data, and a result against which to test the calculation. Writing such problems by hand would not have been practical.

\FloatBarrier
\subsection{Twins for Outreach}\label{sec:case-outreach}

Several twins of the collection also serve the general public (Table \ref{tab:audit}). The lava lamp twin (Figure \ref{fig:lamp}) was developed specifically for school students, as a laboratory at home, with which they can determine the conditions under which a lamp functions and compare the twin with a real lamp. The request to the LLM was a single sentence; the LLM proposed the model (heat transfer from the bulb, thermal expansion and buoyancy of the wax, liquid--liquid phase behavior), a set of automated checks, and a rendering in which the wax is a smooth surface that merges and separates. The realism of the behavior and the number of phenomena integrated in a household object were both notable: the lamp does not function unless all of them are represented correctly together. A second version was developed for undergraduates, with phase equilibrium, a cyclic steady state, and a control problem. {\em The physical model is shared by the two audiences; the supporting material is not}.

\subsection{Literature Data and Models}\label{sec:case-audit}

To state clearly what each twin rests on, {\em the files of every twin were audited} (Table \ref{tab:audit}), which cites a principal data source for each twin (the complete list is given in the twin) and its intended audience. 
\begin{table}[!tp]
\centering
\caption{Basis and target audience of each twin. ``Generated'' indicates a scene created by the LLM from general knowledge, with no specific source.}
\label{tab:audit}
\footnotesize\renewcommand{\arraystretch}{1.05}
\begin{tabular}{L{1.25in} L{1.0in} L{1.3in} L{1.05in} L{0.95in}}
\redrule
\rowcolor{soft}\thd{Twin} & \thd{Rendering basis} & \thd{Data} & \thd{Physical model} & \thd{Target audience} \\
\specialrule{0.4pt}{0pt}{0pt}
Lab distillation & Dimensions of the laboratory column & Four laboratory runs; handbook equilibrium data \cite{perry2008} & Tray-by-tray, dynamic, calibrated & Undergraduates \\
\rowcolor{soft!45}Distillation with estimation and control & Photograph of the laboratory column & Laboratory data (calibrated version); handbook data \cite{perry2008} & Tray-by-tray dynamic; estimator; controller & Undergraduates; practitioners \\
Natural gas pipelines & Network of a published figure & Public statistics; literature \cite{zavala2014gas} & 1D dynamic network & Undergraduates \\
\rowcolor{soft!45}Campus energy & Campus map; OpenStreetMap & Course data; public energy reports \cite{lopez2024campus,osm} & Lumped hourly dispatch & Undergraduates; general public \\
Lithium-ion battery & Generated & Public statistics; published parameter sets \cite{chen2020lgm50} & Single-particle cell model; life-cycle accounting & Undergraduates \\
\rowcolor{soft!45}Agriculture & Generated & Public agricultural and emission data \cite{sampat2018,sampat2019} & Lumped by zone, daily dynamic & Undergraduates; general public \\
Ice cream plant & Public descriptions of a plant & Public property data; literature \cite{goff2013} & Steady units; small transient model & Undergraduates \\
\rowcolor{soft!45}Brewery & Generated & Fermentation literature \cite{gee1988,marc1983} & Lumped batch, dynamic & Undergraduates \\
Reverse osmosis & Generated & Membrane and seawater literature \cite{elimelech2011,sharqawy2010} & 1D steady vessel; lumped control & Undergraduates \\
\rowcolor{soft!45}Lake Mendota ice & Generated & Public ice and weather records \cite{wsco_mendota,acis} & 1D dynamic moving boundary & Undergraduates; general public \\
Football game & Public photographs & Standards and reports; literature \cite{rae2003} & Ten small lumped models & Undergraduates; general public \\
\rowcolor{soft!45}Running shoe foam & Public pages on a shoe type & Literature \cite{gibson1997}; constants assumed & Lumped dynamic & Undergraduates \\
Human body & Generated & Public health data; literature \cite{bergman1979} & Lumped multi-compartment & Undergraduates \\
\rowcolor{soft!45}Pastillation line & Published simulator & Published paper and code \cite{gonzalez2025pastillation} & 2D dynamic field with control & Undergraduates; practitioners \\
Lava lamp & Author's photographs & Literature \cite{gyure2009}; most constants assumed & Lumped two-zone; phase equilibrium & K--12; undergraduates \\
\rowcolor{soft!45}Tennessee Eastman process & Published flowsheet and equipment volumes & Published base case, properties, and constraints \cite{downs1993} & Reduced-order plant-wide dynamic; PI control; estimators & Advanced undergraduates; graduate students; practitioners \\
\specialrule{0.8pt}{0pt}{0pt}
\end{tabular}
\end{table}

The twins do not contain the five elements at the same depth, and decisions differ most. In the distillation twin, an estimator and a predictive controller decide; in the TEP twin, a plant-wide PI system whose structure and tuning the user can change; the pastillation line has feedback control but no estimator. In the campus twin, decisions are design and planning: the user selects equipment and a pathway and observes cost and emissions. The lake and lamp twins have no automated decision, only what-if scenarios. {\em The purpose of each twin determined which elements were developed}.

The models range from lumped models with a few differential equations or a closed-form solution, through 1D models (a gas pipeline, a membrane vessel, a freezing front), tray-by-tray dynamic models with non-ideal equilibrium, and a reduced-order dynamic model of a plant with recycle, to a 2D temperature field on a moving belt. None uses computational fluid dynamics. The resolution was selected so that {\em every model runs in real time in a browser} and a student can verify every equation.

Only the distillation twins rest on our own measurements. The TEP twin rests on the published statement of the problem, which provides the properties, the constraints, and the base case \cite{downs1993}. Every other twin was assembled from the literature and public records, and no single source was sufficient. The campus energy twin combines the building footprints of the campus map with public map data \cite{osm}, the annual demands of a teaching case study, public reports of energy use and emission factors, and a published study of campus technology pathways \cite{lopez2024campus}. The lake ice twin combines the freeze and thaw record of Lake Mendota \cite{wsco_mendota} with daily temperature and snow depth at Madison \cite{acis} and measured thermal properties of ice and snow \cite{sturm1997}. The distillation twin takes the ethanol--water vapor--liquid equilibrium and the tray hydraulics correlations from a handbook \cite{perry2008} and the property methods from a standard reference \cite{poling2001}. The battery twin uses a published parameter set measured on a commercial cell \cite{chen2020lgm50}, and the pastillation twin the grid, properties, and controller settings of our published simulator \cite{gonzalez2025pastillation}. The LLM makes this practical: it searches for the sources, reads them, converts units, reconciles conflicting values, and records the origin of each number. Fusing data from different sources previously took weeks for a single system, and it is {\em one of the main reasons that a twin can now be built in days}.

{\em The physical models are not inventions of the LLM}; they come from textbooks and scientific publications, and each twin lists its references beside its equations. The stage balances, Murphree efficiency, and tray hydraulics of the distillation twin follow a separations textbook \cite{seader2011}. Lake freezing is the moving-boundary conduction problem of transport phenomena \cite{bird2002}, extended with a published model of thin ice \cite{ashton1989}. The pastillation belt follows transient heat conduction \cite{bird2002} with a textbook controller \cite{seborg2016}, and the campus twin uses textbook heat transfer relations \cite{bergman2011}. The gas pipeline twin uses our published dynamic network model \cite{zavala2014gas}, the battery twin a single-particle model \cite{marquis2019}, the reverse osmosis twin the solution-diffusion model \cite{wijmans1995}, and the brewery twin a published kinetic model of starch hydrolysis \cite{marc1983}. The TEP twin uses the reactions, reaction orders, and activation energies of the original problem \cite{downs1993}, with textbook flash and stripping models \cite{seader2011}. This traceability allows students and instructors to compare every equation with its source.

The audit showed where sourcing is weakest: several constants of the consumer-product twins are assumed, some parameters come from secondary sources because the primary ones were inaccessible, and the lava lamp has not been validated against a real lamp. The twins were verified by closing balances and by comparison with an independent implementation where one was written and with published values. Twins of everyday systems engage users most and have the largest fraction of assumed parameters; {\em relatability and rigor are in tension}, which a twin must state.

\section{Lessons and Limitations}\label{sec:lessons}

The principal difficulty in developing a digital twin is not the writing of the code, which the LLM does, but {\em establishing that the twin behaves as the real system does}. Calibration requires data from the physical system, and such data are difficult to obtain: of the twins presented here, only the distillation twins could be calibrated against our own measurements (Figure \ref{fig:calibration}), the TEP twin could be calibrated only against the base case published with the problem, and for most systems of industrial or everyday interest no measurements are available to the developer at all. In the absence of data, verification rests on physics and on engineering judgment, through the checks described in Section \ref{sec:design}: balances that close, limiting cases that reproduce known solutions, and responses with the correct sign, magnitude, and timescale. These are the checks that an engineer applies to any model, and they are the checks that an LLM cannot be relied upon to apply to its own work. A twin that looks realistic invites more trust than its model may deserve, and for this reason each twin must state which of its parameters are measured, which are taken from the literature, and which are assumed.

{\em A twin must be designed for a specific audience}, because what is displayed, how it is explained, and what the user is allowed to change all depend on who the user is. An engineer requires access to the equations, the parameters, and their sources, and uses the twin to analyze and to design. An operator requires the variables that are monitored in the plant, their limits, and the consequences of an action, presented as they appear in a control room, and has little use for the derivation of the model. A member of the general public requires a narrative in plain language, a recognizable object, and one or two ideas to take away. The same model can serve several audiences, but the same interface cannot, as the two versions of the lava lamp twin show (Section \ref{sec:case-outreach}); Table \ref{tab:audit} lists the audience of each twin. Deciding on the audience is therefore part of the first step of the workflow of Section \ref{sec:design}, and it determines model fidelity, rendering detail, and the language of every label.

The experience of developing these twins can be summarized as follows. (i) Visualization engages users: people who would not use a simulator explore a twin and pose better questions after observing the system respond. (ii) {\em The model must be visible and not only correct}; a twin whose equations, parameters, and sources are accessible can be trusted, criticized, and taught from, whereas one that conceals them cannot. (iii) Very little is required to begin (Section \ref{sec:design}). (iv) An LLM produces a complete and plausible first version of almost anything, and the work of the instructor shifts from writing to reviewing; the first review of the collection found the text too verbose throughout and the problem statements too terse. (v) Decisions should be recorded in a written specification, since preferences that were not recorded had to be restated. (vi) Feedback should be sought early. Colleagues who saw the twins proposed additions: one suggested adding to the ice cream plant a reactor, drawn from research on the conversion of dairy waste, and another suggested adding thermal radiation to the lake twin to show that ice can form on a clear night with air above the freezing point. Both were incorporated within about a day; in the second case the twin gives a net loss of about 51~W/m$^2$ from a surface at $0\,^\circ$C under a clear sky with air at $3\,^\circ$C, a value that was recomputed independently.

The faults encountered were of three types. Rendering faults were detected only by inspection of the running page: in the campus twin most walls were drawn facing inward and were not visible, and low terrain appeared as water, although every automated check had passed. Integrity faults, such as a placeholder link that reached published pages, were detected by review and subsequently prevented by automated checks. {\em Sourcing faults are the most serious for a scientific product}, since an LLM can produce a plausible parameter value and citation. The safeguards of Section \ref{sec:design} (every value cited or labeled, a statement of what could not be verified, and independent recomputation) reduce this risk and do not eliminate it: several parameters remain assumed.

The fidelity of each model is that of an undergraduate treatment, and several parameters are illustrative. {\em The twins are not validated for engineering decisions and state this}. The scenes are plausible and not surveyed, and must not be interpreted as drawings of a real facility. The approach depends on commercial LLMs whose behavior changes between versions; the written specification and the verification scripts, and not the LLM, are what make the collection reproducible. Access to such models and their cost may limit adoption.

The effort required is modest. The development of each twin required approximately one to two days of closed-loop discussion with the LLM, {\em most of which was spent on verifying the fidelity of the physics, the rendering, and the messaging}, and not on producing them. Without these tools, the development of a single twin would have taken months, if not years; for instance, our original simulator of the pastillation process \cite{gonzalez2025pastillation}, developed before these tools were available, took months.

We have not assessed the effect of the twins on learning and make no claim about it. The statements in this paper about curiosity, engagement, and systems thinking reflect the experience of the authors and {\em remain to be tested}.

\section{Conclusions and Future Work}\label{sec:conclusions}

A digital twin has five interconnected elements: data, physics, decisions, visualization, and inference. {\em Visualization is what a digital twin truly enables}. A realistic 3D replica, driven by a physical model and by data and extended by inference to variables that are not measured, allows its user to see and to imagine what occurs inside a system. A twin need not be connected to the physical system to be valuable, as flight simulators have long shown. Because a twin integrates its five elements in one object that can be examined at several scales, it fosters systems thinking and multi-scale thinking, and it serves research, education, and outreach as well as operations. The creation of digital twins is naturally linked to large language models, which make it straightforward to produce the renderings that engineers could not easily produce themselves; this places the development of twins within the reach of instructors, research groups, and students. The engineer remains responsible for verifying and calibrating the twin and for designing it for its audience. The risk that deserves the most attention is unsupported data and citations. Future work includes measuring what students learn with the twins, and validating the twins for which no measurements are yet available.

\section*{Supplementary Material}
A design protocol and an audit of the data, models, and software of two twins.

\section*{Declaration on the Use of Generative AI}
The digital twins described in this article, their problem sets, and the associated tooling were developed with an LLM-based coding assistant (the Claude models Fable 5.2, Opus 5.5, and Sonnet 5.5, Anthropic) under the direction of the authors, as described in the text. The same assistant also prepared drafts of this manuscript from the project record and the authors' accounts; the authors reviewed and edited it and are responsible for its content.

\section*{Acknowledgments}
We acknowledge funding from the U.S. National Science Foundation under award 2315963 (New and Scalable Paradigms for Data-Driven Model Predictive Control). We thank the participants of the Texas-Wisconsin-California Control Consortium for their feedback, and Dr. Kate Dahlke for providing the calibration data for the distillation digital twin.

{\small
\setlength{\bibsep}{2pt}\renewcommand{\bibfont}{\small}
\bibliography{references}
}

\end{document}